\documentclass[12pt]{article}

\usepackage{newtxtext,amsmath,newtxmath}

\usepackage{graphicx}

\usepackage[letterpaper,margin=1in]{geometry}

\renewenvironment{abstract}
	{\quotation}
	{\endquotation}

\date{}

\makeatletter
\renewcommand{\fnum@figure}{\textbf{Figure \thefigure}}
\renewcommand{\fnum@table}{\textbf{Table \thetable}}
\makeatother

\usepackage{scicite}

\usepackage{url}
\usepackage[bookmarks=false,hidelinks,hypertexnames=false]{hyperref}

\def\scititle{When more trials require more information per trial}
\title{\bfseries\boldmath When more trials require\\more information per trial}
\author{Lei~You$^{1\ast}$\\[5pt]
\small$^1$The Maersk Mc-Kinney Moller Institute, University of Southern Denmark,\\
\small 5230 Odense M, Denmark.\\[3pt]
\small$^\ast$Corresponding author. Email leyo@mmmi.sdu.dk}

\newcommand{\E}{\mathbb E}

\newcommand{\PP}{\mathbb P}
\newcommand{\LL}{\mathcal L}

\newcommand{\TV}{\mathrm{TV}}

\newcommand{\lead}[1]{\textbf{#1}\ }
\newcommand{\hd}[2]{\clearpage\subsection*{#1. #2}\label{part:#1}}
\newcommand{\toprule}{\hline\noalign{\vskip 3pt}}
\newcommand{\midrule}{\noalign{\vskip 2pt}\hline\noalign{\vskip 2pt}}
\newcommand{\bottomrule}{\noalign{\vskip 3pt}\hline}
\ifdefined\XeTeXversion\else\fi
\begin{document}
\maketitle
\begin{abstract}\bfseries\boldmath
Experimental design usually asks how many trials an instrument needs. However, more trials can require more information per trial. With sensing, noise, hypotheses and false-positive limit fixed, we determine the fewest per-trial readout outcomes needed for full-reading statistical power at a planned sample size. This minimum can rise or fall as power grows. We identify when one bit always suffices, even under nulls with memory; otherwise, the straight ends of the single-trial power curve predict the first loss at almost every limit. One bit can match full power through any length yet lose nearly all later. Held-out gamma-ray data matched all eight minima; a Bell-test photon model predicts 7.68\% power for the best bit versus 99.99\% with three labels at 5\%.

\end{abstract}
\noindent
Experimental design usually asks how many trials an instrument needs. However, more trials can require more information per trial. When choosing an instrument, setting bins or designing an immediate trial-by-trial readout for a fixed preplanned experiment, we face the reverse question: how finely must the instrument distinguish each trial's outcome to reach maximum statistical power at that sample size?

To isolate readout capacity from sensor hardware, we hold the underlying sensing process, physical noise, hypotheses and false-positive limit fixed, varying only the planned sample size and readout granularity. An instrument may resolve only finitely many outcomes from the outset, without first acquiring full readings. Consider a Lund University detector that measured charge from individual gamma-ray events in cesium-137 and thorium-232 calibration runs~\cite{lund}. We group charges into eight bands, numbered 1 to 8 in increasing order, and draw events independently from either run's measured frequencies. Allowing at most 5\% false positives (mistaking cesium for thorium), the probability of identifying thorium is the statistical power of the test.

\begin{figure}[!ht]
\centering
\includegraphics[width=\linewidth]{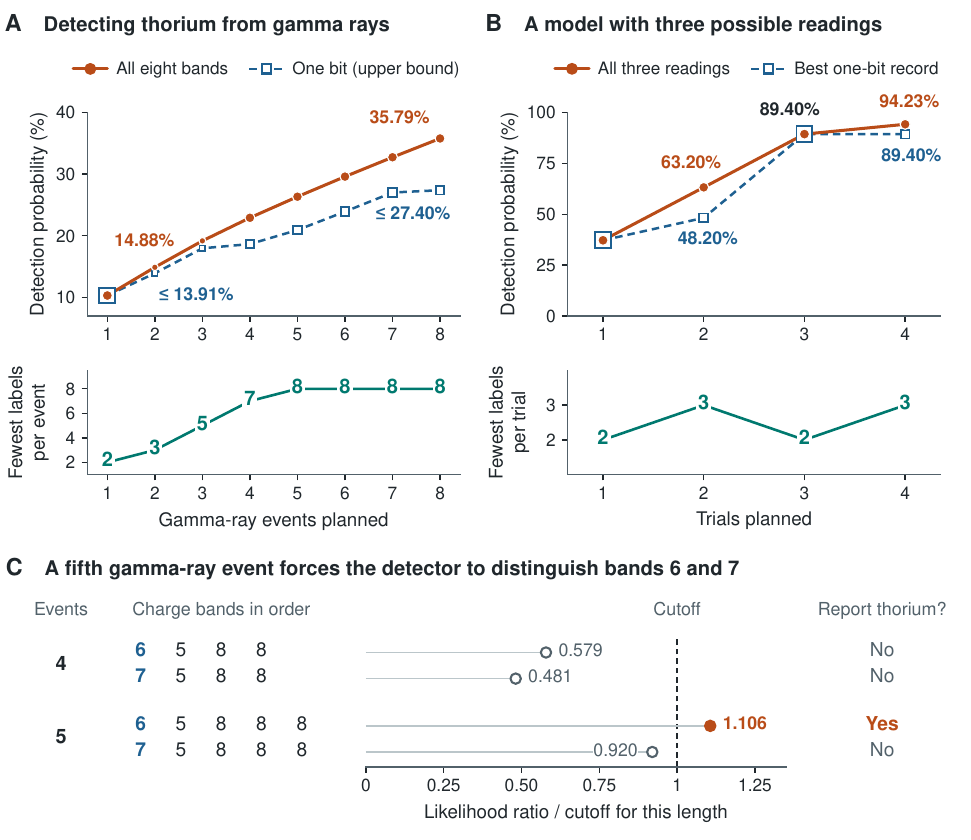}
\caption{\textbf{The required number of per-trial labels can rise or fall even as optimal power increases with sample size.}
Power is the chance of detecting a signal when present, with false positives limited to 5\%. Holding the underlying sensing distribution and noise fixed, we optimize the immediate per-trial readout rule and final test separately for each fixed planned length. Every trial applies the same non-adaptive mapping from reading to label; both readout and test can randomize. One fixed-length bit allows two labels.
\textbf{(A)} Each gamma ray gives a charge in one of eight bands. We draw events independently from measured frequencies for thorium-232 (signal) or cesium-137 (background). Squares give upper bounds for all one-bit tests. The lower plots give the fewest labels preserving full power. A dot inside a square marks equal power.
\textbf{(B)} On independent trials, three possible readings have background probabilities $(0.05,q-0.05,1-q)$ with $q=0.05^{1/3}$. For the signal, multiply these by $1,1/4,1/128$ and normalize. One bit regains full power at three trials.
\textbf{(C)} Bands 6 and 7 can share a label through four events. Divide each sequence's probability under thorium by that under cesium, then by the cutoff for its length. Values above 1 identify thorium. Equality allows randomization. The same fifth event forces opposite decisions.}
\label{fig:bands}
\end{figure}

For one event, an instrument can emit the test decision itself: two labels, or one fixed-length bit, suffice. As sample size grows, both full-reading power and the best power at any fixed label count never decrease, because any test can ignore an extra trial. Yet the fewest per-trial labels matching full power can rise, stay flat or fall. Four gamma-ray events require seven labels per event; five require all eight (Fig.~\ref{fig:bands}A).

The required count can also fall while optimal power rises. In a three-reading model at 5\%, the first four planned sample sizes require $2,3,2,3$ labels per trial (Fig.~\ref{fig:bands}B). At two trials, the best one-bit readout reaches 48.20\% power versus 63.20\% for full readings. At three trials, both reach 89.40\%. At four, full power reaches 94.23\% and the gap reopens.

Even which readings must be distinguished depends on sample size. Over four gamma-ray events, bands 6 and 7 can share a label without loss. Over five events, however, if the last four readings are $5,8,8,8$, every most powerful test must declare thorium when the first reading is 6 and withhold it when the first is 7 (Fig.~\ref{fig:bands}C). Below, we establish three results for fixed-length experimental design: when a binary readout suffices at every sample size, when it first loses power, and how much long-run power short validation runs can miss.

\subsection*{How other trials change what a reading must distinguish}

For two known sources, divide the probability of a reading under the signal by its probability under the background. The logarithm of this likelihood ratio scores how strongly the reading favors the signal. For independent readings, the scores add. A most powerful test declares a signal above a cutoff set by the false-positive limit and may randomize at the cutoff~\cite{np}.

Set one reading aside and consider two values it could take. If the other readings put both totals on the same side of the cutoff, the choice makes no difference. If the two totals straddle the cutoff, any symbol common to both values would force the analyst to make opposite decisions on the same record. Changing the number of trials changes which totals the other readings can supply.

This mechanism explains why quantizing a Gaussian measurement costs power at the second trial~\cite{gupta} and why individual qubit-readout confidence matters across readout streams~\cite{danjou}. For two finite distributions with equal priors, avoiding opposite decisions likewise preserves minimum average error~\cite{faviel}. At a fixed false-positive limit, sequences whose total lands exactly at the cutoff matter too, because an optimal test may need to reject a specific fraction of them. We characterize which readings can share a symbol while preserving that fraction, even with several distinct ties at the cutoff (section G1).

Consider a fixed-length experiment of $n$ trials with preplanned false-positive limit $\alpha$ and known signal source. Each trial is observed and recorded immediately without waiting for other trials or adapting to past outcomes: the readout applies one rule to the current reading alone, with fresh random numbers if needed. This covers instruments with limited native granularity and, as a special case, per-trial compression of acquired readings. The analyst knows the rule, sees only the ordered labels and may randomize independently.

Write $M_{\min}(n,\alpha)$ for the fewest distinct per-trial labels, or symbols, retaining maximum full-reading power when readout and test are optimized anew at each length $n$. This discrete label count (needing $\lceil\log_2 M_{\min}\rceil$ fixed-length bits; one bit for two labels) is distinct from Shannon entropy and physical sensor precision. Even a small loss counts, so we also measure practical detection gaps.

\subsection*{When a binary readout suffices at every sample size}

Under the signal hypothesis, each trial draws independently from a known distribution $P$. The background, or null hypothesis, can specify one distribution or a family of them. A quantum Bell test, for instance, must exclude a family of local explanations, including devices that adapt to past trials. The false-positive limit must hold under every allowed explanation.

For a single background $Q$, let $s$ count the distinct likelihood ratios, ignoring events of probability zero. Assume $P$ and $Q$ have the same zero-probability events and finite relative entropy $D(Q\Vert P)$, the mean log ratio of background to signal under $Q$. For $s=2$ a bit identifies the ratio and preserves the total score at every length. For any finite $s>2$, exactly $s$ symbols are necessary and sufficient at all sufficiently large lengths. If $s$ is infinite, every fixed finite number eventually fails (section G2).

The same dichotomy extends to null families. Take finitely many readings, each positive under $P$, and a closed convex null family excluding $P$ that contains a distribution positive on every reading. Every member may repeat independently, and each trial's conditional null distribution given the past must lie in the family. This covers both varying independent backgrounds and backgrounds adapting to earlier readings.

Choose the background $Q$ minimizing $D(Q\Vert P)$. This minimum sets the fastest exponential decay of the miss probability~\cite{adversarial}. Count the $s$ distinct likelihood ratios against this $Q$. Again, one bit always suffices for $s=2$. For $s>2$, fewer than $s$ symbols force strictly slower decay even with a new rule at each length. Here $s$ can underestimate the eventual minimum. In one example with $s=3$, history-dependent backgrounds force four symbols at every sufficiently large length (section G4).

\subsection*{Predicting when binary readouts first lose power}

\begin{figure}[!ht]
\centering
\includegraphics[width=\linewidth]{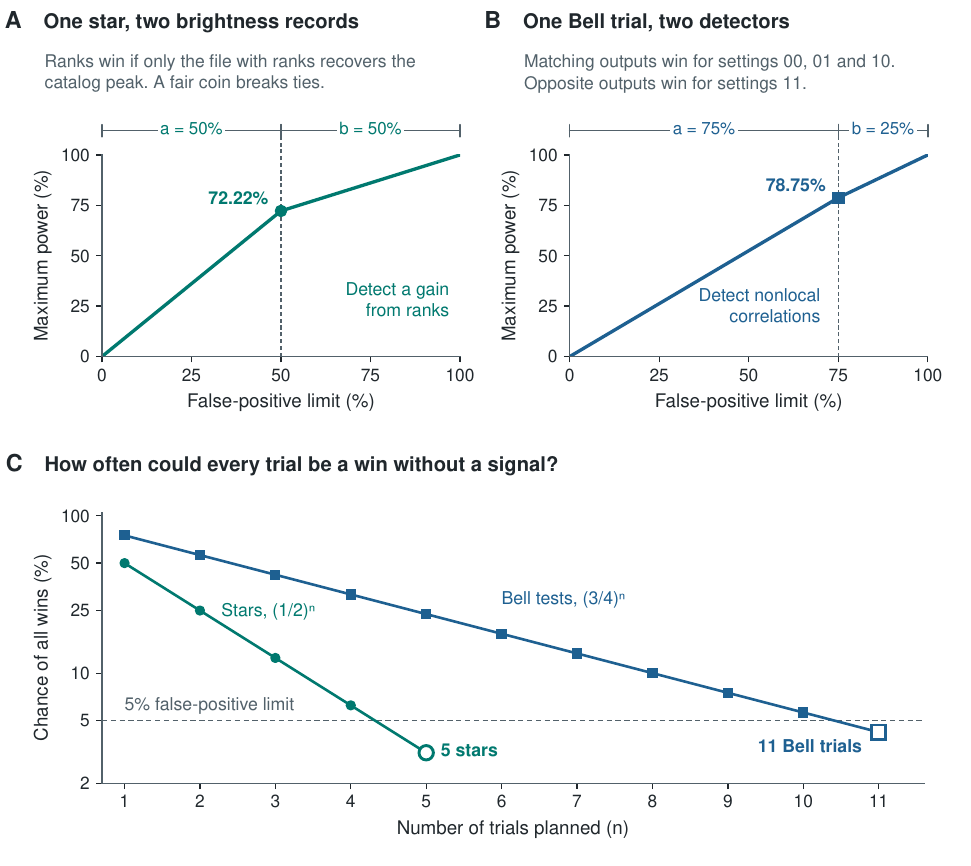}
\caption{\textbf{When does a binary win--loss readout cost power?}
\textbf{(A, B)} Power is the detection probability. At each bend a win triggers detection. Randomizing between this test and always or never declaring a signal gives segments of widths $a$ and $b$. Without a signal the maximum win probability is $a$.
\textbf{(A)} We searched two-minute brightness records with and without ranks for known oscillations under equal byte limits. Ranks locate the faintest and two brightest of six readings per interval. Among 36 stars, 17 wins, one loss and 18 ties give our independent-star model a 72.22\% win rate after tie breaking. Without an advantage wins are no likelier than losses.
\textbf{(B)} With independent fair settings, local detectors can use only shared history and their own current setting. Both quantum models win 78.75\% of trials. Only one distributes settings and outputs uniformly within wins and within losses.
\textbf{(C)} Open markers show where $a^n$, the maximum chance of all wins without a signal, first falls below 5\% (log scale). Other sequences now matter. The best one-bit record (two labels per trial) first loses power here except for the uniform quantum model.}
\label{fig:geometry}
\end{figure}

When one bit is not permanently sufficient, its first loss usually depends on just two features of the single-trial power curve (Fig.~\ref{fig:geometry}). Plot maximum single-trial power against allowed false-positive probability, and let $a$ and $b$ be the horizontal widths of the straight segments at the left and right ends (zero if the curve bends immediately). For one known background, $a$ and $b$ are the background probabilities of the strongest and weakest signal evidence.

For each experiment with $s>2$, the following criterion holds for all $n\ge2$ outside a countable set of false-positive limits (section G3).
\begin{equation}
 M_{\min}(n,\alpha)=2
 \quad\Longleftrightarrow\quad
 \alpha\le a^n\quad\text{or}\quad 1-\alpha\le b^n .
 \label{eq:first}
\end{equation}
When $\alpha\le a^n$, the recorder reports the optimal single-trial test at error limit $a$. Declaring a signal with probability $\alpha/a^n$ only when every report favors it attains full power. When $1-\alpha\le b^n$, the recorder uses the test at $1-b$, and the analyst declares a signal unless every report favors the background, withholding it with probability $(1-\alpha)/b^n$ in that case. Outside both ranges, runs with the same count of favorable reports generally require different decisions.

Why can no other bit do better? Call the more favorable report a hit. For any useful rule, hits are more frequent under the signal than under any background, so the best binary test counts hits. Earlier hits determine the conditional false-positive limit on the last trial. To match full power, the bit must attain the single-trial power curve at each such limit. Repeating the argument for earlier trials gives Eq.~\ref{eq:first}, with possible exceptions when a whole upper tail of the hit count uses the exact error allowance (section G3).

Figure~\ref{fig:bands}B illustrates such an exception. Rank its three readings by how strongly they favor the signal. With one trial, only the strongest reading triggers detection. With three, detection requires all three readings to exceed the weakest level. Each test gives exactly 5\% false positives. One bit suffices at either length, but the two lengths require different binary rules (section G5). With more than two labels, a reversal can even persist across an entire interval of false-positive limits (section G4).

Equation~\ref{eq:first} separates familiar measurements (Table~\ref{tab:symbols}). A Gaussian mean shift bends at both ends ($a=b=0$), so one bit fails at two measurements, which already require infinitely many symbols. For a Poisson counter, let $\mu_0>0$ be the mean count per trial under the background and assume the signal raises this mean. Zero events give the weakest evidence for the signal, so $a=0$ and $b=e^{-\mu_0}$. The probability $b^n$ of zero events throughout the run governs how long one bit suffices, with one discrete exception at two trials.

In paired comparisons, each trial yields a win, loss or tie. Under the null, wins are at most as likely as losses. Under the signal, all three have positive probability and wins outnumber losses. Breaking ties with a fair coin attains the best binary power, with largest null win probability $1/2$ ($a=b=1/2$). Earlier work compared specific tie rules~\cite{hemelrijk,putter,oosterhoff}. We prove that no randomized binary rule postpones a third symbol past four pairs at 5\%, since $2^{-5}<0.05<2^{-4}$ (sections S13 and S14).

Quantum Bell tests reveal that two sources can share the exact same single-trial power curve yet require different records in long runs. Two stations independently pick between two equally likely settings and each outputs a bit, yielding 16 setting--outcome combinations. Under local explanations, each station may use shared history and its own setting, but not the other's current setting. The Clauser--Horne--Shimony--Holt (CHSH) game rewards agreement on three setting pairs and disagreement on the fourth. Eight combinations are wins and eight are losses~\cite{chsh}. Local devices win with conditional probability at most $3/4$~\cite{elkouss}.

Compare two quantum sources with the same win probability above $3/4$. For both, the win bit achieves the full single-trial power curve ($a=3/4$, $b=1/4$) and remains the best bit at every length. In an isotropic source, all eight winning combinations are equally likely, as are all eight losing ones. Then $s=2$ and one bit always suffices. Any variation within either group breaks that symmetry. For such a source the first loss at 5\% occurs at trial 11, where $(3/4)^n$ drops below 0.05 (sections S16 and S17). For almost every positive-probability source of this kind, sufficiently long runs require all 16 combinations (sections S10 to S12).

\subsection*{Why short experiments cannot certify a readout}

Suppose a laboratory verifies exact maximum power and knows the full optimal decision rule through some chosen length $K$, with its one-bit recorder matching complete data throughout. How large a loss could still hide in a longer run?

\begin{figure}[!ht]
\centering
\includegraphics[width=\linewidth]{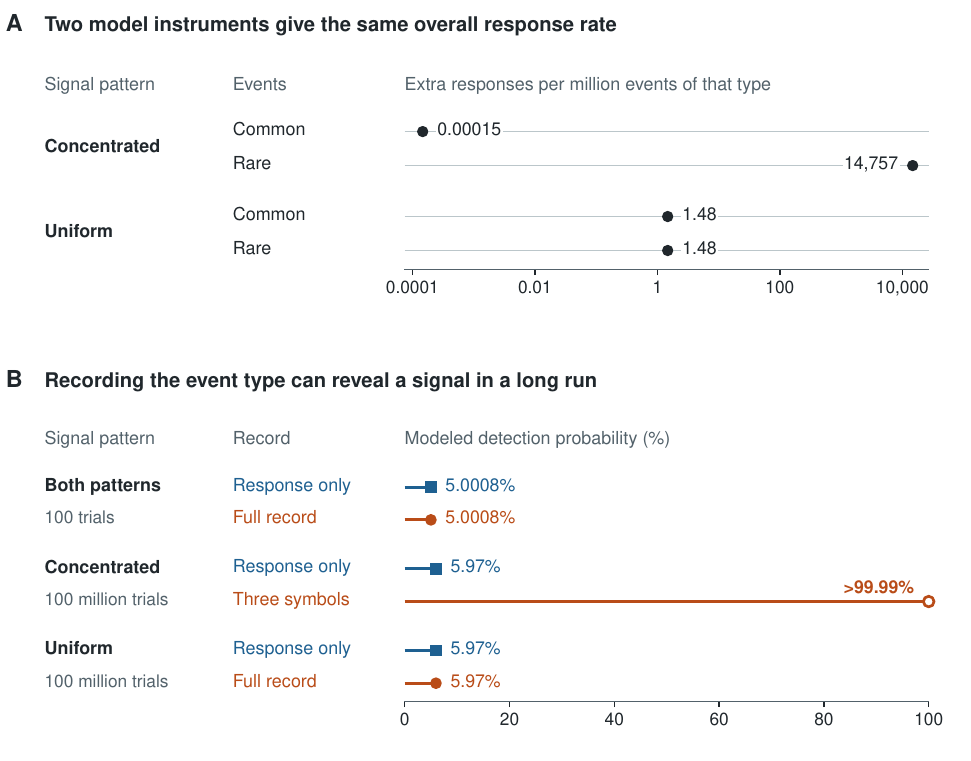}
\caption{\textbf{Equal power through 100 trials can conceal a large readout gap in long runs.}
\textbf{(A)} Each trial produces one event. The full record gives its type, common or rare, and whether the instrument responded. Without a signal the response probability for either type after any history cannot exceed $0.05^{1/100}$ (about 97.05\%). With a signal, events are independent and one in 10,000 is rare. Dots show expected responses above this limit per million events of the indicated type on a logarithmic scale.
\textbf{(B)} Each line runs from zero to the modeled chance of detecting the signal, with false positives limited to 5\%. Squares give the best power with one bit per event, which records whether the instrument responded. This matches full power (filled circles) through 100 trials for both instruments and at every length for the uniform signal. For the concentrated signal, the open circle marks a lower bound for a test distinguishing rare responses, rare nonresponses and common events. It requires at least 8,762 responses among the first 9,000 rare events.}
\label{fig:short}
\end{figure}

The loss can approach $1-\alpha$, the largest possible gap because random guessing alone can attain power $\alpha$. For any finite $K$, two model instruments have identical maximum power and identical unique optimal decisions through $K$, preserved by the same bit. Their best bits even match in power at every length. One instrument needs only that bit forever. In a longer run, the other achieves near-certain detection with three symbols while its best bit barely beats chance (Fig.~\ref{fig:short} and section G5).

Each instrument records whether an event is rare or common and whether it produced a response. Both share the same overall signal response rate and the same background cap on either group's response probability. One concentrates excess responses in rare events. The other spreads them evenly. We set the cap so that through $K$ trials only runs consisting entirely of responses can trigger detection.

Counting responses among rare events alone removes fluctuations from the much larger common group. At 100 million trials ($K=100$, $\alpha=5\%$), distinguishing rare responses, rare nonresponses and common events gives over 99.99\% power for the concentrated signal. The best bit reaches just 5.97\% on either instrument. Varying rarity and length together across examples brings the gap arbitrarily close to $1-\alpha$.

\subsection*{Measurement requirements in detectors and astronomical searches}

\begin{figure}[!ht]
\centering
\includegraphics[width=\linewidth]{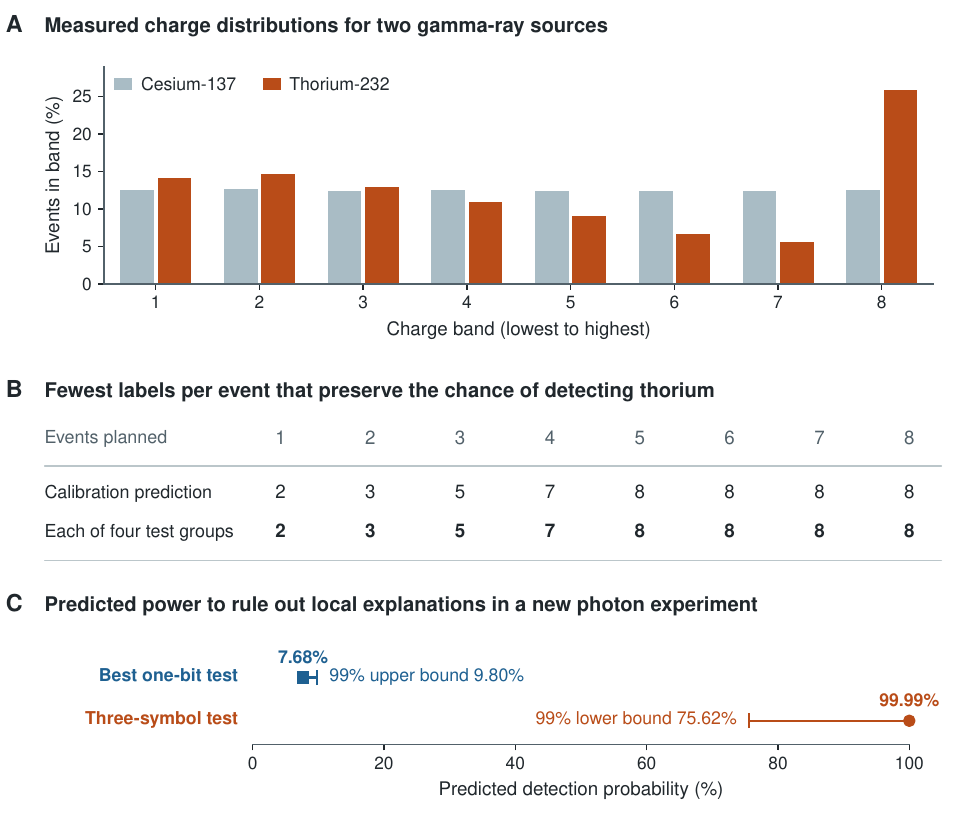}
\caption{\textbf{Readout requirements in gamma-ray measurements and a Bell-test photon forecast.}
Both comparisons limit false positives to 5\%.
\textbf{(A)} Band edges divide cesium calibration events nearly equally. Bars pool frequencies over four held-out groups per source.
\textbf{(B)} Calibration frequencies predicted the fewest labels preserving maximum power to detect thorium against cesium. We recalculated this minimum for independent draws from each held-out group's frequencies. Each length uses an optimized test and one labeling for all events.
\textbf{(C)} We use photon counts from Shalm and colleagues~\cite{shalm} to model 177,358,351 new five-pulse trials with independent fair settings and a stable independent source. Local detectors can use only shared history and their own current setting. The square estimates maximum one-bit power to reject locality. This bit records a win when outputs match for three setting pairs or differ for the fourth. The circle shows estimated three-symbol test power. Writing outcomes before settings, $00\mid00$ counts positive, $01\mid01$, $10\mid10$ and $00\mid11$ count negative, and all others count as neutral. Local models allow positives no more often than negatives. Horizontal lines connect estimates to simultaneous 99\% confidence bounds across four pulse groupings.}
\label{fig:measurements}
\end{figure}

We used one group of measurements from each Lund run for calibration. The seven octiles of the cesium calibration sample divided the charge range into eight bands. We predicted the minimum numbers of labels for one through eight events ($2,3,5,7,8,8,8,8$) before examining the remaining measurements. Keeping the bands fixed, we optimized the reporting rule and test for each of four held-out groups and for the pooled data (Fig.~\ref{fig:measurements}A). All five comparisons matched all eight predictions (Fig.~\ref{fig:measurements}B). The groups came from the same two runs. At a finer resolution of 256 bands, the two-trial prediction of 30 symbols exceeded the pooled minimum of 27 (section G6).

At two events in the pooled eight-band data, randomization lowers the required count from four deterministic symbols to three. On band 1, the randomized recorder sometimes sends band 2's symbol and otherwise joins bands favoring thorium less strongly, supplying the exact rejection probability needed at the cutoff. By five trials, every band pair has other readings forcing opposite decisions.

The cost depends on which distinctions the detector drops. Merging bands 6 and 7 costs just 0.016 percentage points at five events. At eight events, using all eight bands gives 35.79\% power, whereas no one-bit record exceeds 27.40\% (Fig.~\ref{fig:bands}A). Under independent sampling from stable sources, simultaneous 99\% confidence bounds put the gap at 5.71 percentage points or more (section G6).

Photon experiments show what happens when a standard design criterion selects a binary readout. A linear program proposed by Elkouss and Wehner~\cite{elkouss} chooses scores in $[0,1]$ to maximize the margin by which the signal's mean score exceeds the largest local mean. For fair settings in the binary Bell experiment, its unique solution is the CHSH win bit (section G7). How much power survives if a laboratory records only this score?

We used published photon counts from Shalm and colleagues~\cite{shalm} to predict power in a new fixed-length run of the same size, assuming a stable independent source and fresh fair settings. Two labels identify rare positive and negative events. Under any local model, positives are at most as likely as negatives. A third label pools all remaining events. Earlier work compared evidence-accumulation rates for this three-outcome score and CHSH~\cite{postgames}. At a 5\% limit, we compared a test of those three symbols with the best possible one-bit test under local memory.

With five pulses per trial, the original run recorded 6,378 positive and 5,749 negative events in 177,358,351 trials. Although the CHSH win bit is exact-optimal through 10 trials, the fitted model predicts only 7.68\% power for the best one-bit record at full length, versus 99.99\% for the three-symbol test. Simultaneous 99\% bounds across four pulse groupings put any one-bit record at most at 9.80\% and the three-symbol test at least at 75.62\%. The gap therefore exceeds 65.8 percentage points (Fig.~\ref{fig:measurements}C and section G8).

A similar loss appears when an experiment retains only coarse summary counts rather than per-trial distinctions, as in archived records from a later photon experiment at the US National Institute of Standards and Technology~\cite{later}. Counting agreements and disagreements per setting pair preserved the measured CHSH value exactly, yet on the 55,110,210 evaluation trials in set 5, no valid deterministic test of those eight counts can reject locality at $1/(1.5\times10^{32})$ under local memory. In stable independent models across five data sets, retaining ordered settings and agreement indicators requires over five times as many trials for 90\% power at that limit as seven counts of a per-trial score (sections M1 to M9).

The same cost of dropping ties appears in astronomical searches. Using NASA Transiting Exoplanet Survey Satellite data~\cite{spoc,cosmic}, we compared two records of two-minute brightness readings under the same storage limit. One also recorded brightness ranks within each interval. For each star we checked whether a search recovered its known pulsation frequency~\cite{south,north,extension}, scoring a win when only the rank record succeeded. Ranks won on 17 stars, lost on one and tied on 18. Modeling independent stars with those probabilities and star-specific null tie rates, reaching 90\% power at 5\% requires 41 stars with the best bit versus 17 with all three outcomes (section S15).

\subsection*{Experimental design and measurement requirements}

These results place per-trial readout granularity alongside sample size at the start of fixed-length experimental design. When choosing an instrument, setting bins or designing an immediate trial-by-trial readout---or, as a special case, compressing acquired readings---fixed sensing physics and noise do not make the required label count independent of sample size. Before letting two readings share a label, check whether the remaining planned trials can push the total near the cutoff and force opposite decisions; if so, estimate the power loss at that length. In the gamma-ray data, this separates a negligible penalty for one merger from a substantial penalty for a binary readout. In the photon experiment, a laboratory can still report the CHSH score while keeping the distinctions needed to count rare events.

Even when two labels per trial suffice, the planned sample size still determines what that bit must represent. More trials can thus change both how many outcomes an instrument must distinguish and which readings it must separate.

\section*{Acknowledgments}
We thank the experimental teams for releasing their measurements and documenting their analyses. We used data collected by the TESS mission, funded by NASA's Science Mission Directorate. Under the author's direction, OpenAI Codex (GPT-6) assisted with analysis, programming, visualization code, and manuscript drafting, and Google Gemini assisted with manuscript restructuring and editing. The supplement describes the computational assistance in detail.

\paragraph*{Author contributions}
L.Y. conceived the research question, directed the investigation, specified the comparisons with historical experiments, evaluated the analytical and numerical results, and takes responsibility for the manuscript.

\paragraph*{Data and materials availability}
The Lund calibration data are available through Zenodo~\cite{lund}. The photon forecasts use the published counts of Shalm and colleagues~\cite{shalm}. The Mikulski Archive for Space Telescopes provides TESS light curves~\cite{tessdata}. NIST and ETH Zurich provide the photon and circuit records~\cite{nistdata,circuitdata}. The two Delft releases and earlier photon measurements are public~\cite{delftdata,seconddata,guide}. Data S1 provides the Bell analyses in sections M and S. Data S2 contains the stellar analysis and paired comparisons. Data S3 provides the new calculations and figures, including the gamma-ray analysis and checks on laser and perceptual data~\cite{laserdata,visiondata}. Each archive includes code, derived records and instructions.

\subsection*{Supplementary materials}
\noindent General results and predictions (G1 to G8), Materials and Methods (M1 to M17), Supplementary Text (S1 to S18), Figs. S1 to S3, Tables S1 to S5, References (\textit{28} to \textit{53}), Data S1 to S3.

\clearpage
\clearpage

\clearpage

\clearpage

\clearpage

\clearpage
\begin{table}[!ht]
\caption{\textbf{When does one bit per trial first reduce the chance of detection?}
At a 5\% false-positive limit, power is the probability of detecting the specified signal. The first loss occurs when even the best two-label record gives less power than the full readings. The last column gives the minimum number of labels per trial that retain full power in long experiments, or its rate of growth.}\label{tab:symbols}
\medskip\centering\small
\renewcommand{\arraystretch}{1.48}
\setlength{\tabcolsep}{1.5pt}
\begin{tabular*}{\linewidth}{@{\extracolsep{\fill}}lccc@{}}
\toprule
\shortstack[l]{What the\\test detects} & \shortstack{One-trial widths\\$(a,b)$} &
\shortstack{First one-bit\\loss (trial count)} & \shortstack{Labels per trial\\for large $n$}\\
\midrule
Shift in mean (Gaussian) & $(0,0)$ & 2 & No finite number\\
Higher count rate (Poisson) & $(0,e^{-\mu_0})$ & Depends on $\mu_0$ & Grows linearly with $n$\\
Advantage in paired trials & $(1/2,1/2)$ & 5 & 3\\
\noalign{\vskip 3pt}
\multicolumn{4}{@{}l}{Correlations beyond local limits in a Bell test}\\[-3pt]
\quad Equal probabilities within each group & $(3/4,1/4)$ & Never & 2\\
\quad Unequal probabilities within a group & $(3/4,1/4)$ & 11 & 16 for almost every source\\
\bottomrule
\end{tabular*}
\par\bigskip\raggedright
\textbf{Reading the widths.} For one trial, plot the highest possible power against the allowed false-positive probability from 0 to 1. The horizontal lengths $a$ and $b$ measure the straight parts at the left and right ends. A curve that bends immediately has zero width at that end.\par\medskip
\textbf{Comparing lengths.} Holding the underlying sensing distribution and noise fixed, the $n$ trials under the signal are independent draws from the same known law. At each fixed planned length we can redesign the immediate, non-adaptive rule that labels each trial independently and the final test that reads those labels. Both can randomize. A first loss need not be permanent.\par\medskip
\textbf{Means and counts.} The two Gaussian distributions have known distinct means and equal variance. The Poisson mean increases from $\mu_0>0$ to a specified higher value. Take the first $n\ge2$ for which $1-e^{-n\mu_0}>0.05$. Skip $n=2$ if $1-[e^{-\mu_0}(1+\mu_0)]^2=0.05$ (section G3).\par\medskip
\textbf{Paired trials.} With no advantage, a win is at most as likely as a loss on each independent trial. Tie rates may vary. With an advantage, all three outcomes have positive probability and wins outnumber losses on average.\par\medskip
\textbf{Bell tests.} Each station tosses a fair coin independently to choose a setting and reports one of two readings. A win requires agreement for three setting pairs and disagreement for the fourth. The groups are the eight winning and eight losing combinations of settings and readings. A local model allows shared history but denies each station access to the other's current setting. The quantum source wins more often than the local limit of $3/4$ allows.\par\medskip
For paired trials and unequal probabilities in the Bell test, the first loss comes when $a^n$ first falls below 5\%. The count 16 applies to almost every such quantum source with positive probabilities. Exceptions occupy zero volume in the four single-station means and four correlations (sections S10 to S12).
\end{table}

\clearpage

\renewcommand{\thefigure}{S\arabic{figure}}
\renewcommand{\thetable}{S\arabic{table}}
\renewcommand{\theequation}{S\arabic{equation}}
\renewcommand{\thepage}{S\arabic{page}}
\setcounter{figure}{0}
\setcounter{table}{0}
\setcounter{equation}{0}
\setcounter{page}{1}

{\small
\begin{center}
\vspace*{-18pt}
{\large\bfseries Supplementary Materials for\\[2pt] \scititle}\\[5pt]
Lei~You$^\ast$\\[1pt]
$^\ast$Corresponding author. Email leyo@mmmi.sdu.dk
\end{center}
\vspace{-5pt}
\noindent\textbf{General results and predictions}\par\smallskip
\noindent\begin{tabular*}{\linewidth}{@{}l@{\extracolsep{\fill}}lr@{}}
G1 & Which readings an optimal test must distinguish & \pageref{part:G1}\\
G2 & When two symbols suffice at every length & \pageref{part:G2}\\
G3 & The first loss of power and the exceptional levels & \pageref{part:G3}\\
G4 & Changes of direction and what a power curve can conceal & \pageref{part:G4}\\
G5 & Why short experiments cannot certify a readout (Fig.~1B) & \pageref{part:G5}\\
G6 & Gamma-ray calibration data, laser pulses and visual judgments & \pageref{part:G6}\\
G7 & Which score maximizes the Bell violation & \pageref{part:G7}\\
G8 & Power predicted from photon counts & \pageref{part:G8}
\end{tabular*}

\medskip\noindent\textbf{Materials and methods for the photon, circuit and stellar records}\par\smallskip
\noindent\begin{tabular*}{\linewidth}{@{}l@{\extracolsep{\fill}}lr@{}}
M1 to M4 & Photon measurements, record probabilities and scores & \pageref{part:M1}\\
M5 and M6 & Calibration distribution and five-set comparison & \pageref{part:M5}\\
M7 to M9 & Confidence regions and trial requirements (Table S1) & \pageref{part:M7}\\
M10 and M11 & Circuit predictions and full circuit test (Table S2) & \pageref{part:M10}\\
M12 and M13 & Selection, first crossings and contrast bounds (Table S3) & \pageref{part:M12}\\
M14 to M17 & Stellar samples, recording and searches (Tables S4 and S5) & \pageref{part:M14}
\end{tabular*}

\medskip\noindent\textbf{Supplementary text and displays}\par\smallskip
\noindent\begin{tabular*}{\linewidth}{@{}l@{\extracolsep{\fill}}lr@{}}
S1 and S2 & Preserving decisions, power curves and sufficient counts & \pageref{part:S1}\\
S3 to S5 & A single recorder for all quantum sources (Theorem 1) & \pageref{part:S3}\\
S6 to S9 & One trial, two trials and finite power bounds (Theorem 2) & \pageref{part:S6}\\
S10 to S12 & Optimal power for a known quantum source (Theorem 3) & \pageref{part:S10}\\
S13 to S15 & Paired comparisons and the stellar model (Theorem 4) & \pageref{part:S13}\\
S16 to S18 & Optimal binary Bell score and detector loss (Theorem 5) & \pageref{part:S16}\\
Figs. S1 to S3 & Photon, circuit and stellar measurements & \pageref{fig:group}
\end{tabular*}

\medskip\noindent\textbf{Data and code.} Data S1 contains the Bell analyses for sections M and S. Data S2 covers the stellar measurements and paired comparisons. Data S3 contains calculations for sections G1 to G8, the four main figures and the code to draw Figs. S1 to S3 from Data S1 and S2.

\medskip\noindent\textbf{Computational assistance.} Under the author's direction, OpenAI Codex (GPT-6) assisted with study design, proofs, numerical checks, programming, visualization and drafting. Google Gemini assisted with restructuring and editing. Separate instances of Codex wrote independent reconstruction programs with specified inputs withheld. The experimental measurements come from the cited teams. The author takes responsibility for the analysis and text.
}

\setlength{\parindent}{0pt}
\setlength{\parskip}{4pt}
\small
\hd{G1}{What an optimal test must distinguish}

\lead{Experiment and record.} The alternative $P$ generates independent readings with the same law at each trial. Under the null, every conditional law of the next reading given the raw history belongs to a convex set $\mathcal C$. The allowed joint laws include $Q^n$ for every $Q\in\mathcal C$. They may include independent trials with different laws, or allow the choice of law to depend on all earlier readings. In the latter case we say explicitly when we need every such choice to be allowed. Write $\mathcal N_n$ for the closed convex hull of the joint null laws in the finite case.

A test $\phi$ gives the probability of rejection in $[0,1]$. Its size is the supremum of its mean under the null laws and its power is its mean under $P^n$. For $0<\alpha<1$, let $V_n(\alpha)$ be the supremum of power over tests of size at most $\alpha$. On trial $i$, the recorder reports a symbol $y_i\in\{1,\ldots,m\}$ with probability $W(y_i\mid x_i)$ given reading $x_i$. The reader sees only the ordered symbols and rejects with probability $d(y_1,\ldots,y_n)$. Thus
\[
 \phi(x_1,\ldots,x_n)=\sum_{y_1,\ldots,y_n=1}^m
       d(y_1,\ldots,y_n)\prod_{i=1}^n W(y_i\mid x_i).
\]
The product represents independent random draws from the same immediate, non-adaptive per-trial readout rule $W$ at fixed planned length $n$ (whether native to an instrument or, as a special case, applied via per-trial compression) with the underlying sensing laws $(P,\mathcal C)$ held fixed and no shared seed or state. We optimize both $W$ and $d$ anew for each $(P,\mathcal C,\mathcal N_n,n,\alpha)$, using the specified null laws. Let $V_{n,m}$ denote the resulting optimum and $M_{\min}$ the smallest $m$ for which $V_{n,m}=V_n$, or infinity if none is finite. We measure readout capacity by this discrete label count $m$ (requiring $\lceil\log_2 m\rceil$ fixed-length bits, with two labels using one bit), distinct from Shannon entropy and physical sensor precision.

Except where specified, the finite model has strictly positive $P$ and a compact $\mathcal C$ containing a full-support law, with $P\notin\mathcal C$. Our simple model allows arbitrary mutually absolutely continuous, distinct $P,Q$ with just $Q^n$ under the null. The finite optima exist by compactness. In the simple model take the columns of $W$ in the unit ball of $L^\infty(Q)$ with its weak star topology. Positivity and the row sums are closed constraints. Each one-symbol probability under either law is a continuous integral, and the probability of a sequence of reports (a word) is a finite product. Compactness of this set and of the reader's cube gives attainment for fixed $m$. Full-data optima exist by the likelihood-ratio test~\cite{np}.

\lead{Why the other readings matter.} In the simple model set $Z=\log(dP/dQ)$ and choose $c$ with
$Q^n\{\sum Z_i>c\}\le\alpha\le Q^n\{\sum Z_i\ge c\}$.
Every optimal test rejects strictly above $c$, accepts strictly below and uses the remaining size at equality. Fix the other $n-1$ readings. If replacing just one reading can move the total strictly across $c$, the two values cannot share any report of positive probability. Conditional on that report the same reader would have to reject with probability both zero and one. For continuous laws this statement applies to sets of positive conditional probability. The need to allocate size at equality distinguishes this calculation from preserving equal-prior Bayes error~\cite{faviel}.

\lead{Reduction to finitely many distinct decisions.} Under $Q$, let $\nu$ be the law of the sum $Y$ of the other $n-1$ scores, using zero for an empty sum. For each score $z$ form
\[
 g(z)=\big(\nu\{Y<c-z\},\,\nu\{Y\le c-z\}\big).
\]
Let $D$ count the essential values of $g(Z)$, with $D=\infty$ for an infinite range. Then $M_{\min}$ is finite exactly when $D$ is finite. In that case
$\lceil D/3\rceil\le M_{\min}\le D$, with equality to $D$ if the sum has no mass at $c$.

To prove the lower bound, take the essential infimum $u$ and supremum $v$ of $Z$ conditional on one reported symbol under $Q$. For $u<v$, the interval $(c-v,c-u)$ has zero $\nu$ mass. Otherwise that symbol would have positive conditional probability of coming from each side of a strict decision for a positive set of other readings. Thus all scores strictly between $u$ and $v$ have one common $g$. The endpoints can add at most two values. An endpoint of positive mass can change $g$ only by creating a tie with positive probability. Counting symbols proves both lower bounds.

Equal $g$ means the same comparison with the threshold almost surely, because the two families of half-lines are nested. Resample each position independently under $Q$ given its $g$, one position at a time. At each replacement the other scores have their original product law, so the comparison does not change almost surely. The two words are conditionally independent given their $g$ values. Thus these values determine the comparison. Replace each row of an exact recorder by its conditional average given $g$ under $Q$. This averages the test within each class of words. It preserves size and both strict decisions. On the boundary the likelihood ratio is constant, so power is unchanged. Conversely the recorder can always compute $g$. This proves that solving the finite experiment on these $D$ values gives the exact answer.

\lead{A formula when multiple words tie.} Pool equal one-trial likelihood ratios in a finite simple experiment. Given a ratio, the distribution within that level agrees under both hypotheses, so a private draw restores it. Order the distinct ratios $r_1<\cdots<r_d$. Let $\ell_j$ index the ratio of reading $x_j$, so $r_{\ell_j}=P(x_j)/Q(x_j)$. Choose a threshold $C$ for the level-$\alpha$ product test. The null probability available for rejection at equality is
\[
 \beta=\alpha-Q^n\{\textstyle\prod_j r_{\ell_j}>C\}.
\]
If size uses all or none of the mass at $C$, move the threshold into the adjacent gap and reset $\beta$ to zero. Group tied words by multiset of levels and sum their null probabilities. Force a cut in gap $i$ if a product $z$ of $n-1$ other ratios has $r_i z<C<r_{i+1}z$. Collect all such gaps in $F$.

\begin{center}
\begin{minipage}{\linewidth}\small
\raggedright\textbf{Which readings can share a label?} Order levels by signal probability divided by background probability. When the product of these ratios equals the test threshold, choose one row per level in the sequence. Cuts keep groups distinct. Ignore missing neighbors at either end.\par\smallskip
\centering
\begin{tabular}{cll}
\toprule
State & Label for this level & Where to cut\\
\midrule
$I$ & Own label & Both adjacent gaps\\
$U$ & With higher levels only & Gap below\\
$D$ & With lower levels only & Gap above\\
$B$ & Split between lower and higher groups & Within the level at random\\
\bottomrule
\end{tabular}
\end{minipage}
\end{center}
Only interior levels can split. In each tied multiset omit the $I$ positions. An empty remainder or a single $B$ leaves the decision free. A nonempty string of $U$ states requires rejection, a string of $D$ states acceptance. All other combinations are forbidden. Count repeated positions separately. Let $L$ be the total weight requiring rejection, $H$ the total weight that permits rejection, $G$ the union of required gaps with $F$, and $j$ the number of split levels. Then
\[
 M_{\min}=1+\min_{L\le\beta\le H}\{|G|+j\},
\]
where the minimum ranges over allowed assignments. For deterministic reporting on these levels omit $B$.

\lead{Necessity.} Sort the output symbols by their likelihood ratios. At fixed null mass per symbol, allocate the raw readings in increasing order of likelihood ratio to consecutive intervals of null mass, splitting atoms if needed. This maximizes the alternative probability of every upper set of symbols, by the one-trial likelihood-ratio test. For the old recorder the reader can use the product of the output ratios with common randomization at equality. Its rejection probability is nondecreasing in each coordinate. Changing the allocations one coordinate at a time therefore preserves size and cannot decrease power. Starting with an exact recorder gives an exact interval recorder.

Whenever a level has a private symbol, send that symbol always and have the reader simulate the former output in those positions. Keep the order, delete unused symbols and repeat until no further levels become private. A remaining tied level cannot share a single symbol with levels on both sides. Fixing its partners in the tie would give a strict conflict. Its possible reports therefore share upwards, downwards or separately in both directions. An upward sharing report at a tie forces rejection, since the higher input would require rejection. A downward sharing report forces acceptance. Opposite directions at different positions would occur together with positive probability by independence. This proves the multiset restrictions, including the rule against two split positions, and the bounds on $\beta$. Consecutive groups need a boundary in each required gap and inside each split level. For deterministic encoders the reordering could split an atom. Instead take the original classes. No class can span a forced gap. Spanning a required gap next to a tied level either puts its endpoints in forbidden contact or straddles the tied level itself and creates a strict conflict. Thus distinct consecutive segments require distinct symbols also in this case.

\lead{Attainment.} Make the specified cuts. Send each split level to the upper group with probability $\theta=(\beta-L)/(H-L)$ when $H>L$, and take any $\theta$ when $H=L$. The raw words consistent with a reported word lie in a product of consecutive intervals. If they included both strict decisions, increasing coordinates one level at a time from the minimum to the maximum would either cross a forced gap or pass through a tie allowing both directions. The cuts within levels and the multiset restrictions exclude the latter. Two distinct tied words in one such product would also require an increase and a decrease in different positions. Follow any forced decision. At a tie with only private symbols reject with probability $\theta$. At a split tie reject on the upper report. Follow the prescribed decision for the other ties. Extra cuts can separate more levels than required and leave these decisions feasible. The size spent on ties is $L+\theta(H-L)=\beta$. This constructs the optimum and allows exact enumeration even when several distinct counts tie.

\hd{G2}{When two symbols suffice at every length}

\lead{The long-run criterion.} Let $R$ minimize $D(Q\Vert P)$ over $\mathcal C$, write $L=dR/dP$, and let $s$ count the essential values of $L$ under $P$. Reciprocation does not change this count. We assume $R$ and $P$ have the same null sets and $d=D(R\Vert P)<\infty$. These conditions hold in the finite composite model of G1. Mixing a minimizer that has a zero entry with a full-support null law would have derivative $-\infty$ at zero mixture weight. For a simple null, $R=Q$.

If $s=2$, one bit preserves maximum power at every length and every interior size. If $s>2$, fix any $0<\alpha<1$. For every finite $m<s$, all sufficiently long experiments have $V_{n,m}(\alpha)<V_n(\alpha)$. For a simple null the likelihood ratio itself always suffices, so the eventual minimum is $s$ if finite, and the minimum diverges otherwise. In a composite experiment the same lower bound can be strict (G4). The result allows a fresh optimization for every $n$.

The proof also covers a weakly compact convex null family on a Polish space with $P\notin\mathcal C$, subject to the same assumptions on $R$ and $d$. For sufficiency at two levels in this extension we require $Q\ll P$ for every $Q\in\mathcal C$ and density of the finite-divergence members in total variation. The simple model on an arbitrary measurable space only needs the stated assumptions on $R$ and $d$.

\lead{Two levels.} At two levels $\log L$ is bounded. Differentiating $D((1-t)R+tQ\Vert P)$ at $0+$ gives
$\mathbb E_Q\log L\ge \mathbb E_R\log L$.
Indeed, for $R_t=(1-t)R+tQ$ subtract $\mathbb E_{R_t}\log L$ to leave $D(R_t\Vert R)$. For finite-divergence $Q$ this remainder divided by $t$ tends to zero by domination with $u\log u-u+1$ at $u=dQ/dR$, using convexity. Boundedness extends the inequality by density. Thus the set $S$ of the smaller $L$ value has
\[
 q=R(S)=\max_{Q\in\mathcal C} Q(S)<P(S)=p,\qquad
 R=qP(\cdot\mid S)+(1-q)P(\cdot\mid S^c).                         \tag{G2.1}
\]
Given any history, the conditional probability of $S$ under the null is at most $q$. Counting hits and using the upper tail of $\mathrm{Bin}(n,q)$ with boundary randomization is valid by successive conditioning. This is the most powerful full-data test against $R^n$, an allowed null. Conversely, if (G2.1) holds for a member $R$ and $0<q<p<1$, the same argument applies. In the finite model this $R$ minimizes divergence since $\mathbb E_Q\log L\ge \mathbb E_R\log L$ and $D(Q\Vert P)=D(Q\Vert R)+\mathbb E_Q\log L$. In the simple model (G2.1) says exactly that the ratio has two values. In either case one constant symbol cannot suffice. A bounded test separates $P$ from the compact convex null family, or distinguishes the two simple laws. Scaling and shifting gives a single-trial test with power greater than $\alpha$ at level $\alpha$, which can ignore all later readings.

\lead{A uniform cost of using too few symbols.} For $m<s$, choose $m+1$ closed intervals separated by more than $2h>0$, each of positive probability for $\sqrt L$ under $P$. Let $\delta$ be $h^2$ times the smallest such probability. Given a reading $X$, draw a report $U$ from $W(\cdot\mid X)$ with at most $m$ possible values. For any input law $F$, the report has probabilities $(FW)(u)=\int W(u\mid x)\,dF(x)$. On reports of positive probability, put $L_U=(RW)(U)/(PW)(U)=\mathbb E_P[L\mid U]$. At least one of the intervals has distance at least $h$ from every possible $\sqrt{L_U}$. Therefore
\[
 \begin{split}
 d-D(RW\Vert PW)
 &=\mathbb E_{P,W}\{L\log(L/L_U)-L+L_U\}\\
 &\ge\mathbb E_{P,W}(\sqrt L-\sqrt{L_U})^2\ge\delta .
 \end{split}
\]
The scalar inequality follows from $u\log u-u+1\ge0$ at $u=\sqrt{L/L_U}$. This gap holds uniformly over randomized recorders.

\lead{Power with all readings.} Choose bounded $f$ with $\mathbb E_P e^f=1$ and $\inf_Q\mathbb E_Qf\ge d-\delta/8$. In the finite model take $f=\log L$ by the same directional derivative, valid for any finite number of levels. In the simple model truncate $\log L$ above and below and subtract its log normalizer. For the Polish extension the variational representation of relative entropy and the minimax theorem~\cite{sion} give
\[
 d=\inf_{Q\in\mathcal C}\sup_{g\in C_b}
 (\mathbb E_Qg-\log\mathbb E_P e^g)
 =\sup_{g\in C_b}\inf_{Q\in\mathcal C}
 (\mathbb E_Qg-\log\mathbb E_P e^g).
\]
Here $C_b$ denotes bounded continuous functions. The expression is weakly continuous affine in $Q$ and continuous concave in $g$ in the uniform norm. The variational identity follows by Jensen's inequality and truncated log densities, approximated at fixed truncation in $L^1(P+Q)$ by continuous functions with the same bound. A singular part gives an unbounded supremum by increasing the function on a $P$-null set before approximation.

Write $B=\sup f-\inf f$. Reject if $\sum_i f(X_i)<n(d-\delta/4)$. Applying the bounded exponential moment inequality conditionally at every trial gives size at most $\exp[-n\delta^2/(32B^2)]$. In detail, centering each increment by its conditional mean bounds its conditional moment generating function by $\exp(u^2B^2/8)$ at argument $u$, by convexity on an interval of width $B$. Iterate and optimize at $u=-\delta/(2B^2)$. Under $P^n$, Markov's inequality for $\exp(\sum_i f(X_i))$ bounds the miss probability by $\exp[-n(d-\delta/4)]$.

\lead{Power with $m$ symbols.} To handle unbounded ratios and recorders that change with $n$, take $T>0$ such that
\[
 e^{-T-1}\le\delta/8,\qquad
 \mathbb E_R[(\log L-T)_+]\le(1-\alpha)\delta/16.
\]
The positive part is integrable since $d<\infty$ and $-x\log x\le 1/e$ on $(0,1]$. Clip $H=\log L_U$ to $[-T,T]$. Under $RW$ the clipped mean is at most $d-\delta+e^{-T-1}$, since $\sup_{x>0}x(-T-\log x)_+=e^{-T-1}$. Convexity of $x(\log x-T)_+$ gives
$\mathbb E_{RW}(H-T)_+\le \mathbb E_R(\log L-T)_+$.
Under $R^n$ the upper truncation thus discards more than $n\delta/4$ with probability at most $(1-\alpha)/4$. The clipped sum exceeds its mean by $n\delta/8$ with probability at most $\exp[-n\delta^2/(128T^2)]$. Once this is at most $(1-\alpha)/4$, at least $(1-\alpha)/2$ of the null mass is accepted with $\sum_i H_i\le n(d-\delta/2)$. Changing measure gives the uniform lower bound on miss probability
\[
 \frac{1-\alpha}{2}\exp[-n(d-\delta/2)].
\]
For large $n$ it exceeds the full-data bound and the full-data test has size at most $\alpha$. This proves the claimed separation. The same proof applies to any sequence of recorders whose divergence deficit stays above a positive constant. The exponent argument complements the fixed-recorder results for distributed and adversarial testing~\cite{tsitsiklis,adversarial}.

\lead{Which finite readings must remain distinguishable?} For a simple finite positive experiment, order the distinct log likelihood ratios $z_1<\cdots<z_s$, let $b_0=z_s-z_1$ and let $a_0$ be the smallest gap. Choose an integer $k>b_0/a_0$. The level-$\alpha$ threshold satisfies $c_n/n\to\mathbb E_Q Z$ by the law of large numbers. This mean is strictly between the extremes. For every $i<j$, eventually the interval $(c_n-kz_j,c_n-kz_i)$ lies between $(n-k)z_1$ and $(n-k)z_s$ and has width greater than $b_0$. It contains a sum of $n-k$ scores using only those two extreme values. Prepending $k$ copies of either level $i$ or level $j$ forces opposite decisions. Even one shared symbol of positive probability would then violate G1's strict decision requirement. This argument concerns recovery of distinctions, which can be a stronger demand than counting symbols at a short length.

\hd{G3}{The first loss of power}

\lead{Statement.} Work in either G1 model, without a finite-entropy requirement for the simple case. Set $v(t)=V_1(t)$ and take the horizontal lengths $a,b$ of its longest straight segments from 0 and 1, respectively. A curved end has width zero. For simple hypotheses these widths are the null masses at the essential maximum and minimum of $Z$ respectively, with zero for an unattained endpoint. This follows by accumulating the largest likelihood ratios first.

First check (G2.1). If it holds, the bit recording $S$ always suffices. Otherwise there is an at most countable set of levels, determined by the experiment, outside which, simultaneously for every $n\ge2$,
\[
 M_{\min}(n,\alpha)=2
   \quad\Longleftrightarrow\quad
 \alpha\le a^n\quad\text{or}\quad 1-\alpha\le b^n.                 \tag{G3.1}
\]
The right side always suffices. Below we give the exact extra check at exceptional levels, including cases in which an extra trial restores optimality. A single trial always needs just two symbols since the recorder may report the optimal randomized decision itself.

\lead{Reduction to a count.} The curve $v$ is concave by randomization, with endpoints 0 and 1. Full support and compactness in the finite case, or equivalence in the simple case, give continuity at the endpoints and $v(t)<1$ for $t<1$. Separation as in G2 gives $v(t)>t$ in the interior. Concavity now gives strict increase. Write $w(x)$ for the probability of reporting 1. If $p=\mathbb E_P w$ lies in the interval of attainable null means, a repeated null law reproduces the bit sequence and power is at most $\alpha$. Otherwise relabel so that $p>q=\max_Q\mathbb E_Q w$. The independent null attaining $q$ bounds power by the randomized upper-tail test of $\mathrm{Bin}(n,q)$ against $\mathrm{Bin}(n,p)$. This test is valid under every permitted null because each conditional success probability is at most $q$. Its power increases strictly with $p$ for fixed $q$. Hence an exact bit must have $p=v(q)$, and every bit realizing the same point would also be exact.

At any prefix of this count test, its conditional size under independent null bits with parameter $q$ bounds its remaining size under all allowed null histories. A full-data test can simulate the prefix and change the continuation. If the replacement respects the old conditional bound for every allowed history and gains power under $P$ at a prefix of positive probability, the bit was suboptimal. This follows by backwards conditioning, since the null success bound still holds after averaging over hidden raw histories. In the simple case, size-dependent tests used below can be chosen measurably by the likelihood-ratio quantile and boundary randomization.

\lead{Why the two ends suffice.} If $a>0$, write $A$ for the initial slope. There is a null law $Q_+$ with $P\le A Q_+$. For finite readings, $\mathbb E_P f\le A\max_Q\mathbb E_Q f$ for every $0\le f\le1$ and minimax interchanges $f$ and $Q$. For a simple null use the upper bound on the likelihood ratio. At $\alpha\le a^n$, use a bit realizing $(a,v(a))$ and reject on all hits with probability $\alpha/a^n$. This attains the upper bound $\alpha A^n$ from $Q_+^n$. Similarly for $b>0$ the final slope $B$ gives $P\ge BQ_-$ by using acceptance probabilities $f$ and $\mathbb E_P f\ge B\min_Q\mathbb E_Q f$. Use the bit at $1-b$ and accept on all misses with probability $(1-\alpha)/b^n$. At $1-\alpha\le b^n$ this attains $1-(1-\alpha)B^n$.

\lead{A partially used count.} Suppose an exact count test rejects above $j$ hits and rejects at $j$ with probability $0<\gamma<1$. If $j=n$, after $n-1$ hits optimality forces $v(\gamma q)=\gamma p$. Equality on the chord from zero forces linearity to $q$, so $\alpha=\gamma q^n\le a^n$. With $j=0$ the symmetric argument gives $1-\alpha\le b^n$.

For $1\le j<n$, after $j-1$ or $j$ hits in the first $n-1$ trials, the last trial has respective size limits
\[
 t_-=\gamma q,\qquad t_+=q+(1-q)\gamma .
\]
The corresponding powers $\gamma p$ and $p+(1-p)\gamma$ must both lie on $v$. Equality at these two interior chord points makes $v$ linear on either side of $(q,p)$, with distinct slopes $A=p/q$ and $B=(1-p)/(1-q)$. Now take $j-1$ hits in the first $n-2$ trials. Given the penultimate reading $x$, use a most powerful last test of size
$t(x)=w(x)t_++(1-w(x))t_-$.
Its expected size respects the previous bound because $\mathbb E_Q w\le q$. Where $0<w(x)<1$, the chord between $t_-$ and $t_+$ lies strictly below $v(t(x))$. Thus $w=1_S$ almost surely.

Form $R$ by the mixture in (G2.1). If $R\notin\mathcal C$, strict separation gives bounded $h$ with $\sup_Q\mathbb E_Q h\le0<\mathbb E_R h$ (for one null take a centered indicator with the appropriate sign). Use last-trial size $t(x)+\eta h(x)$ for small $\eta>0$. Both sizes stay in the interiors of their respective segments. Conditional size remains controlled, and power increases by
\[
 \eta\,\mathbb E_P[(B1_S+A1_{S^c})h]=\eta AB\,\mathbb E_R h>0 .
\]
Thus an interior partially used count forces (G2.1), even for a null with memory.

\lead{A whole upper tail.} The remaining case rejects at $k$ or more hits, where $T_{n,k}(q)=\Pr\{\mathrm{Bin}(n,q)\ge k\}=\alpha$. Assume neither endpoint condition nor (G2.1) holds. Suppose a bit at $(q,p)$ randomizes on a set of positive $P$ probability. For $k\ge2$, take $k-2$ hits in the first $n-2$ trials. Both remaining bits must hit. Given the penultimate $x$, a final test of size $qw(x)$ gives $v(qw(x))\ge p w(x)$. Equality at an interior $w$ forces linearity on $[0,q]$. For $k\le n-1$, take $k-1$ hits instead. A final size $q+(1-q)w(x)$ forces linearity on $[q,1]$ in the same way. Thus $k=n$ or $k=1$ would already satisfy the corresponding endpoint condition.

For $2\le k\le n-1$, take $k-2$ hits before the last three trials. Conditional on the next raw reading $x$, the last two have size $q^2+2q(1-q)w(x)$. At a fractional $w(x)$ this uses an interior count partially, with probability $w(x)$ at one hit. The preceding argument for two trials strictly improves power unless (G2.1) holds. For a finite space there are only finitely many $x$. For a simple null use the measurable most powerful two-trial test. Thus any surviving bit must be deterministic. Two distinct optimal single-trial events would give a randomized optimum by mixing them. The surviving event is consequently unique up to null sets.

\lead{Exactly which tails qualify?} For each $1\le k\le n$ there is just one solution $0<q<1$ of $T_{n,k}(q)=\alpha$. Keep it only if a single-trial event $S$ has $P(S)=v(q)$ and $\max_Q Q(S)=q$. For simple hypotheses let $[l_i,u_i]$ bound the essential range of $Z$ for $1_S=i$, taking its exact extrema. Since $l_1\ge u_0$, the largest accepted sum and smallest rejected sum occur at $k-1$ and $k$ hits respectively. Comparing them gives the necessary and sufficient condition
\[
 (k-1)(u_1-l_1)+(n-k)(u_0-l_0)\le l_1-u_0,                    \tag{G3.2}
\]
with zero times an infinite width read as zero. Independent draws approach these extrema. A zero gap forces an endpoint condition or (G2.1). All remaining gaps are disjoint open gaps of the score support and hence countable. The union of their upper-side probabilities mapped by all $T_{n,k}$ is countable.

For finite composite nulls only finitely many $S$ exist at one trial. Taking their tails over all $n,k$ again gives a countable candidate set. For a full sequence of readings $z=(x_1,\ldots,x_n)$, let $f(z)$ indicate at least $k$ hits. Check whether a single $N\in\mathcal N_n$ and a single $\lambda\ge0$ satisfy the following conditions for every $z$
\[
 \mathbb E_N f=\alpha,\quad
 \lambda N(z)\le P^n(z)\ \text{if }f(z)=1,\qquad
 \lambda N(z)\ge P^n(z)\ \text{if }f(z)=0.                       \tag{G3.3}
\]
Indeed a supporting slope at $\alpha$, minimax and coordinatewise maximization over tests give
\[
 V_n(\alpha)=\min_{\lambda\ge0,N\in\mathcal N_n}
 \left\{\lambda\alpha+\sum_z [P^n(z)-\lambda N(z)]_+\right\}.
\]
An optimum has $0<\lambda\le1/\alpha$ since $V_n<1$. Equality for $f$ is exactly (G3.3). This proves the criterion for every level.

\lead{Continuous and count measurements.} With equal known variance and unequal Gaussian means, $Z$ has full real support. For $n\ge2$ the other scores have an everywhere positive sum density. The function $g$ of G1 takes infinitely many values, so no finite alphabet suffices~\cite{gupta}. For Poisson means $0<\mu_0<\mu_1$ the score increases in equal steps. Thus $a=0$, $b=\exp(-\mu_0)$. At a gap with hit event $X\ge j$ the upper range is unbounded, forcing $k=1$ in (G3.2), then $(n-1)(j-1)\le1$. Beyond the right endpoint rule the sole extra case is $n=j=2$ and $\alpha=1-[e^{-\mu_0}(1+\mu_0)]^2$. If the critical total count is $t$, pool all readings above $t$ for an upper bound $t+2$. Two values in $0,\ldots,t+1$ separated by at least two cannot share a symbol, since another count can place the smaller total at $t-1$ and the larger above $t$. This gives at least $\lceil(t+2)/2\rceil$ symbols. Since $t/n\to\mu_0$, the minimum grows linearly in order.

\lead{Paired and Bell measurements.} For positive win, loss and tie probabilities $(u,v_0,c)$ with $u>v_0$, sending a fair bit on ties gives the corner $(1/2,u+c/2)$. The two supporting null laws are $(u,u,c)/(1+u-v_0)$ and $(v_0,v_0,c)/(1-u+v_0)$, as one verifies entrywise. Randomization on ties attains the corner. This excludes (G2.1), whose corner forces a unique deterministic decision against $R$, and excludes extra whole tails by the argument above. Hence for $0<\alpha\le1/2$ one bit suffices exactly up to $\alpha\le 2^{-n}$. Sections S13 and S14 give a direct proof. A need for three symbols by itself does not imply perfect recovery of every tie.

For fair binary Bell measurements the winning event has null bound $3/4$ and gives the single corner (G7). At that corner (G2.1) would require the hit event to coincide with winning, by uniqueness against $R$. The conditional laws on wins and losses would each be linear combinations of $P$ and $R$. They would inherit fair settings and no signaling. With fixed parity, the two local sign means obey $m_i=\pm(-1)^{ij}n_j$ for all four pairs of settings. Those equations force the means to vanish. Thus each group is uniform, precisely the isotropic case. Conversely the uniform local law within each group witnesses (G2.1) for an isotropic source. A binary report at the corner dominates other bits at every length by the simulation in G5. At $5\%$ its size cannot equal a whole upper tail at $3/4$ because all such probabilities have denominator a power of two. This yields the first loss at eleven for the non-isotropic case. Sections S16 and S17 also cover sources with zero cells.

\hd{G4}{Changes of direction and what a power curve can conceal}

\lead{Two experiments with the same curve.} Consider four readings with $P=(30,30,20,20)/100$. Given any history the null can choose a point on the segment with endpoints
\[
 Q_+=(25,25,25+d,25-d)/100,\qquad
 Q_-=(25+d,25-d,25,25)/100,\qquad 0\le d\le5.
\]
Fix $d$ for each experiment. A hit is one of the first two readings, with $p=3/5$ and $q=1/2$. Since $P\le(6/5)Q_+$ and $P\ge(4/5)Q_-$, all these experiments have the same two straight segments, attainable by randomizing the decision based on this bit. Every candidate bit can be simulated for the relevant pair of probabilities by this bit (G5). At $d=0$ the uniform null satisfies (G2.1). For $d>0$ the only optimal event at the corner is the hit event, and its required uniform null lies outside the segment. At $5\%$ the common bit remains exact through four trials and loses power thereafter for every $d>0$, since fair binomial tails are dyadic.

\lead{Repeated changes of direction.} At $\alpha=1/2$ an even number of trials always partially uses the central count. For $d>0$ this precludes exactness by G3. At each odd length majority voting is optimal at $d=0$ and has a strictly positive likelihood-ratio gap between rejected and accepted words. For any finite collection of odd lengths, continuity preserves all these strict inequalities under the independent midpoint null $(Q_++Q_-)/2$ for the same sufficiently small positive $d$. Majority voting has size $1/2$ throughout the null family, so still achieves the full optimum at those lengths. This gives arbitrarily many returns to two symbols at a fixed level. Related reversals occur for equal-prior decision error~\cite{faviel}.

Even the full set of single-trial optimal tests can agree. Let $w_i$ be the probability of rejecting the null on reading $i$ in a single trial. For $d=1$ and $3$, at size $t\le1/2$ the equality conditions against $Q_+$ give $w_3=w_4=0$, $w_1+w_2=4t$ and the other endpoint requires $w_1\le w_2$. At $t\ge1/2$ the conditions are $w_1=w_2=1$, $w_3+w_4=4t-2$, $w_3\le w_4$. These conditions on $w\in[0,1]^4$ are sufficient. At five trials and size $1/2$, the majority rule for $d=1$ separates the two sets of words under the midpoint null by a ratio at least $(3/2)(49/51)^5>1$. For $d=3$ a full test strictly beats the best bit, whose power is $2133/3125$. We construct the test by maximizing power over the $4^5$ leaf probabilities. Each parent bounds both endpoint-weighted means of its child values, and the root is at most $1/2$. We convert the leaf probabilities to rational numbers and compute the worst size backwards by taking the larger endpoint mean at each node. After rescaling to enforce the size limit, we verify the strict inequality by integer arithmetic. We also checked the dual condition (G3.3) by independent elimination on the same tree (Data S3).

\lead{Why the long-run bound can be strict.} We give a separate example with three distinct projected ratios and an eventual minimum of four symbols at every fixed interior level. Take uniform $P$ on four readings. At each history allow any
\[
 Q_x=(1+x,2-3x,2+x,4+x)/9,\qquad -1/2\le x\le1/4 .
\]
At $R=Q_0$, the log ratio $\log(R/P)$ is a constant plus $(\log2)(0,1,1,2)$. Its expectation is constant on the segment, so $D(Q_x\Vert P)=D(Q_x\Vert R)+D(R\Vert P)$. The projection thus groups readings 2 and 3.

For multiplier $t\ge0$ let $F_m(t)$ be the maximum over tests of power minus $t$ times worst null size in $m$ trials. Write $G_m$ for the same maximum after pooling readings 2 and 3. Both are continuous convex functions with $F_0=G_0=(1-t)_+$. With $y_i=4t Q_x(i)$ the recursions are
\[
\begin{split}
 F_m(t)&=\min_x \tfrac14\sum_i F_{m-1}(y_i),\\
 G_m(t)&=\min_x \tfrac14\{G_{m-1}(y_1)+2G_{m-1}((y_2+y_3)/2)+G_{m-1}(y_4)\}.
\end{split}
\]
Indeed, after fixing the first null law each continuation can be optimized separately. Minimax permits this order because the objective is concave in the tests and affine in that law. For the grouped record, conditional mixtures remain on the segment, and every strategy based on grouped histories is permitted.

Put $b=9/14$ and $a=9/5$ in this example. For $t\le b^m$ both functions equal $1-t$ and for $t\ge a^m$ both vanish. To see the upper bounds repeat $Q_{-1/2}$ and $Q_{1/4}$, respectively, and use their largest and smallest ratios to $P$. The constant decisions attain the bounds. We need the strict inequality
\[
 F_2(t)>G_2(t)\qquad(b^2<t<a^2).
\]
Here is a finite rational check specifying every interpolation interval. Write $u=tx$ and use the four child arguments $4(c_it+d_iu)/9$, with $c=(1,2,2,4)$ and $d=(1,-3,1,1)$ for $F$, $(1,-1,-1,1)$ for $G$. On $-t/2\le u\le t/4$, minimizers occur at an endpoint or where a child argument meets a knot of the previous function. Draw the two endpoint lines and the lines $u=(9k/4-c_it)/d_i$ for each child and knot $k$. Between consecutive positive intersections the feasible candidates are fixed and each objective at a candidate is affine. Their minimum is concave there and also convex by definition, hence affine. Starting with $k=1$ gives knots $b,9/8,a$ for $F_1$ and $b,9/10,9/7,a$ for $G_1$. Repeat with these knots. At the union of intersections inside $(b^2,a^2)$ every difference is positive, and at the two endpoints it is zero. Data S3 gives the exact difference at each intersection.

For $m\ge3$, equality at an interior $t$ would require every $y_i$ at a minimizing $x$ for $F_m$ to be at most $b^{m-1}$ or at least $a^{m-1}$, by induction and convexity of $G_{m-1}$. They cannot all be low or all high, since $\max_i 4Q_x(i)\ge1/b$ and $\min_i4Q_x(i)\le1/a$. They cannot straddle the two ranges either, since $\max_i y_i/\min_i y_i\le7<(a/b)^2$. In particular $F_4>G_4$ throughout $[2/9,17/9]$.

\lead{Why reoptimizing three symbols cannot help.} Suppose along unbounded lengths exact three-symbol recorders $W_n$ exist. Take a convergent subsequence. Its limit preserves $D(R\Vert P)$, since otherwise continuity and the uniform argument of G2 exclude exactness. Continuity here follows from the uniform positive upper and lower bounds on nonempty output ratios. Equality in the divergence inequality forces every output to come from only one ratio level. With exactly three outputs the limit must therefore be the grouping above, up to relabeling.

Take an optimal multiplier $t_n$ so $V_n(\alpha)=\alpha t_n+F_n(t_n)$ as in G3. The induced test attains $F_n(t_n)$. At a minimizing first law in the recursion, every raw continuation must attain its own $F_{n-1}(y_i)$, since the four upper bounds are averaged with positive weights. Iterate down the tree. Conditional on a raw prefix, the reader can simulate its earlier reports privately, leaving the same $W_n$ on the remaining trials.

We have $t_n\le1/\alpha$ and $t_n\ge(1-V_n)/(1-\alpha)$ from $F_n(t_n)\ge1-t_n$. Under $R^n$ at least $1-\alpha$ of the mass is accepted. Intersect with $\log(dR^n/dP^n)\le n(d+\epsilon)$, where $d=D(R\Vert P)$. By the law of large numbers and change of measure, eventually $t_n\ge e^{-n(d+\epsilon)}/2$. Here $d=\log(8/9)+(\log2)/3<\log(14/9)$, so take $\epsilon$ small enough to preserve this inequality. Below multiplier one choose reading 4, multiplying it by a factor in $[14/9,17/9]$. At or above one choose reading 1, with factor in $[2/9,5/9]$. These bounds ensure entry into $[2/9,17/9]$ by trial $n-4$ for large $n$ and keep it there. Along a further subsequence the remaining multiplier and four-trial reader converge. Power and worst size are continuous on this finite tree. The limiting grouped record would attain $F_4$ inside the strict interval, a contradiction. Four symbols suffice by direct reporting.

\lead{A reversal over an interval.} Take $Q=(10,5,3,1,1)/20$ and $P=(2,2,7,4,5)/20$. Throughout $4.778125\%<\alpha<5.078125\%$, the product cutoffs at three, four and five trials are $56/15$, $343/135$ and $98/45$, respectively. At three and five trials each adjacent pair admits a strict crossing (G1). For readings 4 and 5, the remaining readings can be $(1,4)$ and $(1,1,3,5)$, respectively. At four trials only the first three gaps force a cut. Substituting 4 for 5 preserves every comparison, including equality. Thus the minima are $5,4,5$ symbols, or $3,2,3$ fixed-length bits per reading. We checked every product and cutoff probability by rational arithmetic (Data S3).

\hd{G5}{Why short experiments cannot certify a readout}

\lead{The claim at a fixed false-positive limit.} Given any finite $K$, $0<\alpha<1$ and $\epsilon>0$, there are two experiments with the same null family for which every length from 1 to $K$ has the same maximum power, the same unique optimal rejection probabilities on raw words and the same exact bit. At some $H>K$ this bit is still optimal among all binary reports for both, yet the gap to full power exceeds $1-\alpha-\epsilon$ in one experiment and is zero in the other. The gap cannot exceed $1-\alpha$ because a test ignoring the data can attain $\alpha$.

\lead{A common upper bound for bits.} Suppose an event $Y$ has null probability at most $q\in(0,1)$ and
\[
 P=(1-\rho)L_0+\rho J,\quad
 L_0,U\in\mathcal C,\quad L_0(Y)=q,\quad J(Y)=1,\quad U\ge qJ
\]
for $0<\rho<1$. Then $p=P(Y)=q+\rho(1-q)$. For any competing bit $w$ orient it as in G3 so $u=\mathbb E_P w>r=\max_Q\mathbb E_Q w$, omitting bits reproducible by the null. The inequality $U\ge qJ$ gives
\[
 u\le(1-\rho)r+\rho\min(1,r/q).
\]
With $d=(u-r)/(p-q)$, emit 1 with probabilities $r+(1-q)d$ on hits and $r-qd$ on misses. The displayed bound places both probabilities in $[0,1]$. They transform $q,p$ into $r,u$, respectively. Applying this independently simulates the competing report under its maximizing independent null and under the signal. Thus the best bit at every length is $Y$, tested by its count (G3). This simulation uses only the two straight upper bounds on $u$ and also applies in G4.

\lead{Two instruments.} Each event has a type $X$ (common or rare) and a binary response $Y$. Under the null any type probability is allowed, but conditional on type and history the response probability is at most $q=\alpha^{1/K}$. Choose a rarity $0<e<1$ and set
\[
 v=(1+q)/2,\qquad c=q+(v-q)e^2,\qquad p=(1-e)c+ev .
\]
Under either signal the rare type has probability $e$. In instrument A the common and rare response probabilities are $c$ and $v$. In B both equal $p$. For either instrument let $w_x$ be the type weights and $s_x$ the response probabilities. Put $\rho_x=(s_x-q)/(1-q)$ and $\rho=\sum_x w_x\rho_x$. In the preceding decomposition $L_0$ has weights $w_x(1-\rho_x)/(1-\rho)$ and response probability $q$. The law $J$ has weights $w_x\rho_x/\rho$ and always responds. The null $U$ uses the weights of $J$ and responds with probability $q$. Thus even the optimized binary powers agree at every length.

Use the null with type weights $w_xs_x/p$ and response probability $q$. The likelihood ratio is $p/q$ on responses and strictly smaller on nonresponses. For $n\le K$ the maximum power is therefore $\alpha(p/q)^n$, attained by rejecting only on all responses with probability $\alpha/q^n$. Equality requires rejecting only on that event. Since the null can prescribe any type sequence, rejection on each all-response sequence is at most $\alpha/q^n$. Positive type weights force equality on every sequence. This proves uniqueness. At $K$ the test must recognize all responses without error.

For B the null with the signal type weights and response probability $q$ yields a likelihood ratio depending only on the count. Hence the bit remains exact. For A choose $H=\lceil e^{-3/2}\rceil$. By Cauchy--Schwarz applied to the product likelihood ratio of the two Bernoulli laws,
\[
 0\le V_{H,2}-\alpha\le\frac12
 \sqrt{\left(1+\frac{(p-q)^2}{q(1-q)}\right)^H-1}\ \longrightarrow\ 0
 \qquad(e\downarrow0).
\]
Indeed $H(p-q)^2\to0$. Use three symbols for rare responses, rare nonresponses and common events. Require at least $\lfloor He/2\rfloor$ rare events and a response fraction above $(q+v)/2$ among the first that many. The null tail is bounded by the binomial tail with parameter $q$, by the completion argument in G8. Since $He\to\infty$, size eventually falls below $\alpha$ and power tends to one. Each tolerance thus gives a fixed pair of instruments and a longer length.

Figure 3 takes $\alpha=0.05$, $K=100$, $e=10^{-4}$ and $H=10^8$. Require at least 8,762 responses among the first 9,000 rare events. Size is at most $0.04381$. Under A the sum of the probabilities of too few rare events and too few responses is below $10^{-4}$. The optimum over bits is $0.0596565$ to seven decimal places. Data S3 gives the binomial tails and the bound on missed detections.

\lead{Different symbol counts at every later length, even with a simple null.} For readings $i=0,1,2$, put $q=\alpha^{1/K}$ and take the null probabilities $Q=(q,(1-q)/2,(1-q)/2)$. Assign costs $c=(0,2,5)$ and define the signal probabilities by $P_A(i)\propto Q(i)2^{-c_i}$. Low total cost favors the signal. Keep $P_B(0)=P_A(0)$ and split the rest equally. In B the indicator of zero is always exact. Through $K$ trials both optimal tests use only the all-zero word and have the same power. At $H>K$ both endpoint conditions fail for A. By G3 only deterministic upper tails on $S=\{0\}$ or $\{0,1\}$ remain. For $\{0\}$ the required number $k$ of hits is less than $H$. A rejected word with $k$ zeros and the rest twos costs $5(H-k)$, more than the $2(H-k+1)$ for an accepted word with $k-1$ zeros and the rest ones. For $\{0,1\}$, $k\le2$ already costs size at least $((1+q)/2)^2>q$. At $k\ge3$, a rejected word with $k$ ones and the rest twos costs $2k-5$ more than an accepted word with $k-1$ zeros and the rest twos. Both reversals violate optimality. Thus A requires three symbols at every later length.

\lead{What can be inferred from just one length?} Fix $K\ge2$ and keep $q=\alpha^{1/K}$. For model A use the same formula for $P_A$ with $Q=(\alpha,q-\alpha,1-q)$ and $c=(0,2,2K+1)$. Keep the mass of $\{0,1\}$ in B as in A and split it in proportion to $Q$. At $K$, rejecting exactly when all readings are in $\{0,1\}$ has size $\alpha$ and uniquely maximizes power in both. At every other $H\ge2$ the endpoint conditions fail for A. For hits on zero alone, $k=H$ spends too little size. For $k<H$ the first comparison above reverses by $(2K-1)(H-k)-2>0$. For hits on $\{0,1\}$, even all hits are too frequent if $H<K$. If $H>K$ and $k\le K$ the upper tail strictly includes hits in all first $K$ positions. For $k>K$ the second comparison reverses by $2k-(2K+1)>0$. Thus the minimum is three in A and two in B. For finite examples we enumerated the supports of every binary rule (Data S3).

\lead{Two different one-bit records in Fig.~1B.} Use model A of the preceding paragraph with $K=3$ and $\alpha=1/20$. With one trial the unique optimum rejects on reading 0 alone. With three trials it rejects precisely when all readings lie in $\{0,1\}$. This event has null probability $q^3=\alpha$. Its largest total cost is 6, whereas any word containing 2 costs at least 7. A recorder serving both lengths must separate 0 from 1 and 2 for the first test, and 2 from 0 and 1 for the second. All three report supports must therefore be disjoint, even if the reader knows the length and both parties can randomize.

Data S3 gives the separations and the power bounds for Fig.~1B. We bracket $q$ by rationals and bound each corner of the single-trial power curve. Moving the corners left and up gives an upper curve, and moving them right and down gives a lower curve. These bound full power at each length by conditioning on the other readings and replacing one trial at a time. For a bit with null hit probability in $[l,r]$, the binomial test at null probability $l$ and signal probability given by the upper curve at $r$ bounds power from above. Evaluating the lower curve at individual hit probabilities gives lower bounds. Subdivision separates the best bit from full power at lengths two and four.

For simple positive finite laws, knowing the entire power curve at length $K$ is more informative. Its slopes and horizontal widths recover the null law of the product of the $K$ likelihood ratios. The $j$th moment of one ratio is the positive $K$th root of the corresponding product moment. All moments determine a finite law by polynomial interpolation on the union of any two candidate supports. Weighting by the ratio recovers the alternative law, and G1 then determines every length. G4 shows why this argument need not extend to a family of null laws.

\hd{G6}{Predicting how many bands the detector needs}

\lead{What counts as a trial.} Each event in the EJ305 cesium-137 and thorium-232 runs of Mauritzson and colleagues~\cite{lund} yields a charge measurement integrated over the long gate of channel 1. We distinguish the cesium run ($Q$) from the thorium run ($P$). Differences can include background and operating conditions. We draw independently with replacement from either run. Only the planned length changes, with a fixed $5\%$ false-positive limit.

\lead{Predicting the number of labels.} We grouped the numbered parts of each run by the remainder after division of the part number by five. We used remainder zero for calibration and held out the other four groups. The calibration sample contained 201,220 cesium and 146,918 thorium events. The seven nearest-rank octiles of the cesium charges defined eight bands. A reading on a boundary went into the lower band. We recorded the split, the choice of measurement and the predictions for all eight lengths before examining the held-out charges (Data S3). As planned, we excluded one nonfinite cesium charge.
\begin{center}
\begin{minipage}{\linewidth}\small
\raggedright\textbf{Gamma detector events by charge, lowest to highest.} We pooled four held-out groups per run. The eight bands split the cesium calibration events nearly equally. Compare proportions within each row.\par\smallskip
\centering
\begin{tabular}{lrrrrrrrr}
\toprule
Run &1&2&3&4&5&6&7&8\\
\midrule
Cesium &97,732&98,483&96,152&97,497&96,097&96,191&96,477&97,687\\
Thorium &80,186&83,940&73,660&62,230&51,967&37,935&31,643&147,511\\
\bottomrule
\end{tabular}
\end{minipage}
\end{center}
Figure~4A gives proportions. For each group and length we optimized the recorder and test at the fixed edges. G1 gives $2,3,5,7,8,8,8,8$ for calibration, each held-out group (Fig.~4B) and the pool. The four groups partition the remaining measurements from the same two runs.

\lead{An exact recorder for two events.} In the pooled laws, report high on band 8, middle on band 2 and low on bands 3 through 7. On band 1 report middle with probability $6747794909/95471458840$, otherwise low. Declare thorium for two highs or one high and one middle, in either order. The size is exactly $1/20$ and the power is $164332502442183871731/1104205643924028459520$. We verified the rule by enumerating the ordered pairs. The calculation in G1 gives minima of three symbols with randomization and four without (Data S3).

\lead{Sequences in Fig.~1C.} We chose the examples after comparing every sequence with the likelihood-ratio cutoff at its length. Merging bands 6 and 7 preserves maximum power exactly through four events. At five events the other bands $5,8,8,8$ in any order force opposite decisions for those two first readings. Dividing by the respective cutoffs gives about $0.579$ and $0.481$ for the four-event words and $1.106$ and $0.920$ for the five-event words. These are possible records under the empirical laws. The tests use separately planned lengths. Optimizing the likelihood-ratio test after this one merger costs about $0.016$ percentage points at length five. We enumerated all orders through length five (Data S3). At lengths five to eight every neighboring pair in likelihood-ratio order has a strict conflict, so even random sharing of a symbol loses power.

\lead{Power at fixed resolution in Fig.~1A.} We use the pooled frequencies in Fig.~4A. We enumerate count vectors, multiply by their multinomial multiplicities and spend the remaining size at the threshold. For the best bit, G3 reduces the search to $q$ on the single-trial curve $v(q)$. On any interval $[l,r]$, the binomial test at null probability $l$ and signal probability $v(r)$ gives an upper bound by monotonicity. Evaluations on the curve give lower bounds. We subdivide until the bounds meet the numerical tolerance and check the pooled results independently with rational bounds (Data S3). At eight events full power is $0.35791863$ to eight decimal places, and the best bit has power between $0.27396568$ and $0.27396571$. The difference rounds to $8.40$ percentage points before rounding the two powers separately.

\lead{Uncertainty under a sampling model.} Suppose the calibration split is independent of the held-out events, which are independent draws from a stable distribution within each run. Conditional on the edges we form exact binomial intervals for the 16 probabilities by inverting each tail at $0.01/32$, rounding endpoints outwards to multiples of $10^{-6}$. The boxes, intersected with the two probability simplexes, have simultaneous coverage at least $99\%$. For each subset of bands we minimize its null mass and maximize its signal mass in the boxes. Random bits are mixtures of such subsets, so their upper boundary is bounded by the upper concave envelope of these points. We use the interval argument above on a grid of 20,000 cells with outward rounding and integer tail sums.

For a lower bound with all bands, order them by decreasing empirical likelihood ratio. At each prefix take the largest allowed cumulative null probability and the smallest allowed cumulative alternative probability. Differencing gives a pair of distributions conservative for every rejection probability decreasing along that order. This stochastic ordering holds coordinate by coordinate under independent sampling. Pool adjacent groups whose ratios violate the order, then use a product likelihood-ratio test of the grouped data. It is monotone, so its power gives a lower bound at valid size. At two events these calculations put full power above $0.144005$ and binary power below $0.143570$. At eight events the corresponding bounds are $0.340921$ and $0.283766$. Thus the intervals certify a loss at two and a loss above 5.71 percentage points at eight. The exact integers in Fig.~4B describe the empirical laws.

\lead{Changing the input.} At 256 bands, the calibration prediction at length two was 30 symbols. The pooled result was 27. With access to native charge a bit attained about $37.39\%$ power at length two, above the $21.64\%$ available from all 256 bands. Thus the planned comparison across resolutions favored the bit based on the finer measurement. Full native charge gave $39.92\%$. Many native values occurred in only one run. Data S3 reports the resulting counts separately from the eight-band analysis.

\lead{Arrival times and perceptual decisions.} Two additional calculations use the same $5\%$ level and independent draws from observed histograms. For the arrival times of photons recorded by a superconducting detector~\cite{laserdata}, we compare mean incident photon numbers 6 and 9. We include the remainder of each set of 570,000 pulses as an extra outcome. At two draws full power is $50.71\%$ and the best bit gives $42.86\%$ to two decimal places. The minimum is 71 symbols. To handle bins present under just one law, use the common positive likelihood levels first. There is one tied unordered pair at the cutoff. Symmetrizing the reader over the two positions fixes the fractional decision on that pair and leaves both size and power unchanged. Let $W_{iy}$ be the probability of reporting $y$ at level $i$ and $d_{yz}$ the probability of rejection on reports $y,z$. For pairs of common levels the rejection probabilities form the matrix $W d W^\mathsf{T}$. Appending the all-ones vector to its columns still gives rank at most the number of symbols, since $W\mathbf1=\mathbf1$. Conversely, if one row interpolates between two others, the corresponding column has the same interpolation, so the recorder can mix the two endpoint reports. The remaining number of rows equals the rank bound (Data S3). The smallest and largest common ratios have product below the cutoff. Thus the null-only bin can join the lowest common level. The signal-only bin needs its own report. Paired with the lowest common level it forces rejection whereas every common level and the null-only bin force acceptance. A pair containing both has probability zero under both laws.

For a visual judgment task~\cite{visiondata}, the reading is a binary response and one of four confidence ratings. We tabulate the joint responses separately for each stimulus in task one of the first study and in the second study. At lengths one to three the first group gave $2,6,8$ symbols and the second $2,5,8$. At three draws in the second group, power was $60.44\%$ with all levels and $54.33\%$ with the best bit. Pooling responses within stimulus defines the empirical comparison. It does not impose independence on repeated responses by the same participant in the original study.

\hd{G7}{What the Bell score optimizes}

\lead{The unique score maximizing normalized violation.} Use two settings per station, chosen independently and uniformly on each trial, and binary outcomes. In G7 and G8, $x,y$ denote settings and $a,b$ denote outcomes. Section M1 uses the reverse convention. Choose the violated CHSH orientation~\cite{chsh} and label the cells so that a win means $a\mathbin{\oplus}b=xy$. A local deterministic strategy specifies each station's outcome for each setting. A local law is a mixture of these strategies, with the settings still fair and fresh. At each trial the mixture can depend on the entire past. Denote the one-trial local family by $\mathcal L$.

For a score $0\le w\le1$ on the 16 cells, the objective in equations 34 and 35 of Elkouss and Wehner~\cite{elkouss}, divided by four for the settings, is
\[
 \mathbb E_P w-\max_{D\in\mathcal L}\mathbb E_D w .
\]
The decomposition of binary no-signaling distributions~\cite{bier} writes the nonlocal source as $P=(1-\rho)L_0+\rho J$. Here $L_0$ is local with win probability $q=3/4$ and $J$ is uniform over the eight winning cells. Averaging the eight deterministic local strategies winning at three settings gives $U$, with probability $3/32$ at each win and $1/32$ at each loss. Thus $U\ge qJ$. The signal win probability is $p=q+\rho(1-q)$. With $r=\max_{D\in\mathcal L}\mathbb E_Dw$, the bound of G5 yields
\[
 \mathbb E_P w-r\le \rho\{\min(1,r/q)-r\}\le\rho(1-q)=p-q .
\]
The win indicator attains equality. Equality requires $r=q$ and $\mathbb E_J w=1$, so every winning cell scores one. This uses all the allowed mean under $U$, forcing every losing cell to score zero. Hence the maximizer is unique even among real-valued scores. This optimization and maximum power answer different design questions. The same indicator is optimal among all binary reports at every length (G5), yet it can lose power against a more detailed record.

\lead{A three-symbol alternative.} Write a cell as $ab\mid xy$. Label $00\mid00$ positive, $01\mid01$, $10\mid10$ and $00\mid11$ negative, and the rest neutral. Let $A,D$ denote the unconditional positive and negative probabilities. Any deterministic local assignment that realizes the positive event must also realize at least one of the negative events at the other settings. Consequently $A\le D$ under any local mixture. Expanding the four setting probabilities and canceling the one-station marginals by no signaling gives $p=3/4+2(A-D)$. This is the event comparison used for the photon data~\cite{shalm,postgames}.

Even for a quantum source, at fixed $5\%$ the one-bit loss can approach $0.95$. With probability $48t$, for $0<t<1/48$, measure the state
$(|00\rangle-|01\rangle-|10\rangle)/\sqrt3$.
At each station use the projector onto $(|0\rangle+|1\rangle)/\sqrt2$ for outcome zero at setting zero and onto $|1\rangle$ for outcome zero at setting one. The state yields $A=1/48$, $D=0$, including setting probabilities. Otherwise have both stations return one. The mixture gives $A=t$, $D=0$. At $H=\lceil t^{-3/2}\rceil$, the binary bound in G5 tends to $0.05$ as $t\downarrow0$. Requiring at least five nonneutral events with the first five all positive has size at most $2^{-5}$ by G8 and power tending to one. The source and length are common to both recorders in each comparison.

\hd{G8}{Predicting power from photon counts}

\lead{Historical measurements and a fixed-length prediction.} Shalm and colleagues~\cite{shalm} specify in table I a target of $m$ nonneutral events before analysis. The waiting time $T$ ends at the $m$th such event. Write $a$ for the number of positive events among these $m$. The four pulse groupings summarize overlapping data. For the five-pulse grouping we also checked the cell counts in equation 36 of Calleja Rodr\'iguez and colleagues~\cite{postgames}, who compared evidence accumulation for the two games.

Consider a new run of fixed length $H=T$ with a stable independent quantum source, fair independent settings and no signaling. We fit the two probabilities $r=A+D$ and $v=A/r$ by $m/T$ and $a/m$. Under the model $p=3/4+2r(2v-1)$. Fitting this identity differs from using the empirical win frequency, since the finite sample can have unequal setting frequencies and fluctuating marginals. Each fitted pair is physically attainable. Mix the state and measurements of G7, a strategy always returning zero on both sides and one always returning one, with weights $48(A-D),4D,1-48(A-D)-4D$, respectively. These weights are nonnegative for each fitted pair. For the positive orientation the win count $X$ in the new run gives the best binary power against a local null with memory (G5, S16). Reject if $X>k$ and reject with probability $\gamma$ if $X=k$. Choose the integer $k$ and the probability $\gamma$ to satisfy
\[
 \Pr_q\{X>k\}+\gamma\Pr_q\{X=k\}=0.05,\qquad
 X\sim\mathrm{Bin}(H,q),\quad q=3/4 .
\]
To obtain the power at this length, replace $q$ by $p$ in the two probabilities while keeping $k,\gamma$ fixed.

\lead{A test using three symbols.} Set $L=\lfloor0.9m\rfloor$. Use the first $L$ nonneutral events, and accept if there are too few. Reject if their positive count reaches the smallest integer $h$ with $\Pr\{\mathrm{Bin}(L,1/2)\ge h\}\le0.05$. After $j$ nonneutral events including $i$ positives, the probability of reaching the target with fair remaining signs is
$\Pr\{\mathrm{Bin}(L-j,1/2)\ge h-i\}$.
Neutral events leave this value unchanged. The two possible next signs average to the present value under equal probabilities, and the positive sign gives the higher value. Conditional on every local history, a positive is at most as likely as a negative. The conditional mean therefore cannot increase. Freeze at $j=L$ and count an unfinished run as zero. The initial value bounds size. This proof also works for the response bound $q$ in G5 by using that probability in the completion law. Under the signal, the nonneutral count and the ordered signs of nonneutral events can be generated independently, giving power
\[
 \Pr\{\mathrm{Bin}(H,r)\ge L\}\Pr\{\mathrm{Bin}(L,v)\ge h\}.
\]
For the five-pulse row $L=10{,}914$ and $h=5{,}544$. This calculation concerns the achievable power of the specified three-symbol test.

\newpage
\begin{center}
\begin{minipage}{\linewidth}\small
\raggedright\textbf{Detection in a repeat of the photon Bell experiment.} Rows group different numbers of laser pulses per trial using overlapping observations. We write the two readings before the settings. The event $00\mid00$ is positive, $01\mid01$, $10\mid10$ and $00\mid11$ are negative, and the rest neutral. Count positive and negative trials as signed. The run stopped after $m$ signed trials. Of $T$ total trials, $a$ were positive. A local station can use past data and its own current setting. Local models give at most as many positives as negatives in expectation.\par We predict power (detection probability) at a 5\% false-positive limit in $T$ new independent trials with the same source and fair independent settings. The best one-bit test counts wins (agreement at settings $00,01,10$ and disagreement at $11$). The three-label test counts positives among the first $\lfloor0.9m\rfloor$ signed trials. The final columns give simultaneous upper and lower bounds on these powers, rounded outward.\par\smallskip
\centering
\begin{tabular}{rrrrrrrr}
\toprule
&\multicolumn{3}{c}{Observed counts}&\multicolumn{2}{c}{Predicted power}&\multicolumn{2}{c}{99\% bounds}\\[2pt]
\cline{2-4}\cline{5-6}\cline{7-8}\noalign{\vskip 2pt}
Pulses & $a$ & $m$ & $T$ & One bit & Three labels & One bit, upper & Three, lower\\
\midrule
1 & 1,257 & 2,376 & 175,654,992 & 5.52\% & 84.66\% & 6.24\% & 1.89\%\\
3 & 3,800 & 7,211 & 175,744,824 & 6.56\% & 99.64\% & 8.01\% & 34.85\%\\
5 & 6,378 & 12,127 & 177,358,351 & 7.68\% & 99.99\% & 9.80\% & 75.62\%\\
7 & 8,820 & 16,979 & 177,797,650 & 7.84\% & 99.92\% & 10.37\% & 53.74\%\\
\bottomrule
\end{tabular}
\end{minipage}
\end{center}
Invert the waiting-time distribution of $T$ and the binomial distribution of $a$ given the fixed $m$. With $\eta=0.01/16$ and $B_u(i,j)$ the $u$ quantile of a beta distribution with parameters $i,j$, use
\[
\begin{aligned}
 r_-&=B_\eta(m,T-m+1),& r_+&=B_{1-\eta}(m,T-m),\\
 v_-&=B_\eta(a,m-a+1),& v_+&=B_{1-\eta}(a+1,m-a).
\end{aligned}
\]
The waiting-time endpoints follow by counting whether the $m$th event has arrived by $T$ or by $T-1$. The union bound gives simultaneous coverage of at least $99\%$ across all groupings without assuming independence between them. The inequalities in $r,v$ hold for every fixed future length, hence also for the length chosen from the historical duration. Use $r_+,v_+$ for the upper bound and $r_-,v_-$ for the lower bound. In the last three rows $v_->1/2$, so the win upper bound covers all binary recorders. The first row leaves the direction uncertain. At five pulses the lower bound on the power difference exceeds 65.8 percentage points. We independently checked the local constraints, the compatible quantum mixture and the tail probabilities (Data S3).

\hd{M1}{From physical measurements to the reported crossing}
The photon comparison in Table~\ref{tab:limits} uses data set 5 of Bierhorst et al. \cite{later}. We use the notation $(a,b,x,y)$ for the two settings and two binary outcomes. Bierhorst et al. reverse these letter assignments. Our counts in M1 to M4 cover the period after calibration. We condition both hypotheses on the calibration record alone, irrespective of subsequent success.

\lead{Trial order and calibration.} We reconstructed five photon sequences from the NIST data~\cite{nistdata}. We analyzed the four longer series separately and combined the ten later segments in their published order, retaining repeated observations. We identified settings and detector readings from their ranges and checked the assignment against published counts. At each station we subtracted one from the recorded setting and counted any nonzero detector reading as a click. The first 5,000,000 trials of each sequence served for calibration. The remaining lengths were 24,865,320, 24,809,970, 24,818,959, 24,846,822 and 55,110,210 trials. An independent reconstruction covered all 179,451,281 trials (Data S1). The final calibration table agrees in every cell with Supplementary Table S2 of ref.~\cite{later}. All twenty published marginal checks agree to the reported precision.

The 2017 experiment used a pseudorandom setting generator \cite{later}. We assume that the settings remain fair and independent conditional on the device history. This assumption excludes devices that can access the generator or predict its next output.

\lead{Physical analysis.} The columns in the following table give the published factors for the fifth data set (journal supplement, Table S4, also Table 1 of the authors' manuscript). The design table is the same for all readers.
\begin{center}
\begin{minipage}{\linewidth}\small
\raggedright\textbf{How each photon trial changes the evidence against a local explanation.} For NIST set 5, read across the row for the two settings $ab$ to the detector readings $xy$ (1 for a click, 0 for silence). Start at one and multiply by the entry on each trial. Two silent detectors leave the product unchanged.\par\smallskip
\centering
\begin{tabular}{crrrr}
\toprule
Settings $ab$ & Readings $xy=11$ & $10$ & $01$ & $00$\\\midrule
00&1.0243556353&0.9704647804&0.9735507658&1\\
01&1.0256127409&0.9491951243&0.9960775334&1\\
10&1.0227274988&0.9962782754&0.9461091383&1\\
11&0.9273040563&1.0037217225&1.0039224645&1\\
\bottomrule
\end{tabular}
\end{minipage}
\end{center}
We multiply the entries $T$ in chronological order. Each deterministic assignment $(x_0,x_1,y_0,y_1)$ averages at most one over the four equally probable settings. Hence the product is a nonnegative supermartingale under local memory and yields an e-value at any fixed length~\cite{evalue}. Its first passage above $H=1.5\times10^{32}$ occurs at trial 41,243,976. The untruncated product is $2.0181857\times10^{41}$. The investigators also describe relabeling the suffix to extract random bits \cite{later}. We use the product over all trials after calibration.

\lead{Independent reconstruction.} We repeated the analysis with the expected results withheld. The first calculation used the detector readings, the published factors and the test specification. Three further calculations each used only one ordered sequence of summaries. These gave the increments of the rounded log product (M4), the seven possible trial scores (M4) or the settings and agreement status. All four reconstructions agreed (Data S1).

\hd{M2}{What can a valid test say about one observed record?}
\lead{Pointwise optimum.} Let $\mathcal L$ be any family of distributions of the report under the null and $c(y)=\sup_{Q\in\mathcal L}Q\{y\}$ for one possible finite report. If $c(y)=0$, take both ratios below to be infinite. At level $\alpha$, the largest rejection probability on this report is $\min(1,\alpha/c(y))$. For a nonnegative evidence value with null expectation at most one, the corresponding supremum is $1/c(y)$. To verify both identities, bound the expectation from below by the term at $y$, then take a function supported at $y$. Each report has its own optimizer. Its error guarantee requires choosing the target before observing the report.

For a specified terminal count $h$, a local strategy can fix this target in advance and pursue it using only past and current information. Its success probability bounds $c(h)$ from below. This lower bound limits every valid test at once.

\lead{The observed counts.} We compare two summaries of the same trials after calibration. Each occupies 32 bytes. Assign signs $+1,-1$ to the outcomes. Their product indicates agreement ($+1$) or disagreement ($-1$). The first summary gives counts of agreement and disagreement, in that order, for each setting pair $00,01,10,11$. The second gives counts in order of increasing score. We store each count as an unsigned 32-bit integer and pad the seven score counts with one zero.
\begin{center}
\begin{minipage}{\linewidth}\small
\raggedright\textbf{Two summaries of the same 55,110,210 NIST photon trials after calibration.} Each table counts each trial once. The first separates agreement from disagreement for each pair of settings at the two stations. The second counts scores assigned to settings and readings. At settings $00$ two clicks score $+6$ and two silent detectors score 0, though both pairs agree. Positive scores strengthen evidence against local responses, negative scores weaken it. Neither table keeps trial order.\par\smallskip
\centering
\begin{tabular}{lrrrr}
\toprule
Detector readings & Settings 00&01&10&11\\\midrule
Agreement&13,736,776&13,612,580&13,612,433&13,397,060\\
Disagreement&42,810&163,849&166,188&378,514\\
\bottomrule
\end{tabular}
\par\medskip
\begin{tabular}{crrrrrrr}
\toprule
Trial score&$-18$&$-13$&$-7$&$-1$&0&1&6\\\midrule
Trials&3,643&28,663&42,810&301,374&54,236,698&378,514&118,508\\
\bottomrule
\end{tabular}
\end{minipage}
\end{center}
M3 gives $c(h)\ge\exp(-63.3129)$ for the product counts. At level $1/H$ this bounds even randomized rejection by 0.00002091 on the observed table. A separate construction that adapts the responses only in the last twelve trials also excludes deterministic rejection (Data S1). Throughout, only the responses can adapt. The settings are fresh and fair.

\lead{Why a sequence is different.} Every exact ordered sequence of settings has probability $4^{-n}$. A test chosen to reject on one such sequence has very small size for large $n$. The argument for a final table therefore gives little information about a particular ordered sequence. M5 bounds power across repetitions for all tests of the sequence under a specified model.

\hd{M3}{A local process that hits a prescribed table}
For each target histogram at length $n$, index the setting pairs $00,01,10,11$ by $i=0,1,2,3$, respectively. Let $s_i$ be their totals. The mismatch counts are $\ell_0,\ell_1,\ell_2,D$, where the last setting is 11. Put $L=\sum_i\ell_i$ over the first three, $M=L+D$. A deterministic local assignment can disagree on any even subset of setting pairs. To see this, fix one local output. Three prescribed parities then determine the other three local outputs, and the even condition gives the last parity.

\lead{First phase.} Assume $D,L>0$. Use a strategy that disagrees at 11 and at setting $i$ until setting $i$ has occurred $\ell_i$ times in that phase. Switch to the next $i$ in order, skipping zeros. Imagine continuing beyond $n$ if necessary. At a disagreement the two possible settings are equiprobable. The probability of exactly $D$ occurrences of 11 by the time the $L$ other disagreements have accumulated is
\[
             \binom{M-1}D 2^{-M}
              =\frac{L}{M}\binom MD2^{-M}.
\]
Condition on this event. The $D$ occurrences distribute uniformly among the $L$ gaps before the required successes, allowing empty gaps. With $\rho_i=\ell_i/L$, the total $D_i$ in the $\ell_i$ gaps for setting $i$ has mean $D\rho_i$ and variance $DM\rho_i(1-\rho_i)/(L+1)$. Indeed differentiate $(1-uz)^{-\ell_i}(1-z)^{-(L-\ell_i)}$ once and twice in $u$ at one. Take the coefficient of $z^D$ and divide by $\binom{M-1}D$ to obtain the first two factorial moments.

\lead{Waiting trials.} Let $K_i$ count all occurrences of setting $i$ used in the first phase. Before each disagreement the number of skipped trials has geometric failure count of mean one and variance two. Each skipped setting is uniform on the other two pairs. Its count for either one has mean $1/2$ and variance $3/4$ per waiting period. The periods are independent conditional on the disagreement sequence. Thus $K_3=D$. The mean formula holds for $i=0,1,2$, and the variance bound includes all four counts.
\[
  \E K_i=\ell_i+(M-\ell_i-D\rho_i)/2,\qquad
  \sum_{i=0}^3 {\rm Var}(K_i)\le 3M/2+DM/\{4(L+1)\}.
\]
The conditional means add to $2M$. For $D\le2(L+1)$ the variance sum is at most $2M$. With conditional probability at least $1/2$, $\|K-\E K\|_2\le2\sqrt M$. On this event at least $R=n-2M-4\sqrt M$ trials remain. We use this calculation only when the checks below ensure $R>0$.

\lead{Second phase.} Return identical outcomes for all remaining trials. Put $A=\|(s-n{\bf1}/4)-(\E K-M{\bf1}/2)\|_2$. With $r=n-\sum_iK_i$, the deviation of $s-K$ from $r{\bf1}/4$ has norm at most $A+2\sqrt M$. Subtracting the coordinate mean is an orthogonal projection. The condition $R>4(A+2\sqrt M)$ ensures all remaining target counts are positive.

\hd{M3 continued}{A certificate for every trial prefix}
The probability of completing the table in the second phase is a multinomial point probability. Write $J=A+2\sqrt M$. Stirling's bounds give a negative log probability at most
\[
                 4J^2/R+\tfrac32\log n+1.
\]
Indeed the relative entropy from the uniform setting law is at most the Pearson divergence. The factorial term is bounded by $\tfrac32\log(2\pi)+\tfrac12\sum\log(s_i-K_i)-\tfrac12\log r+4/12$. The product of the four counts is at most $(r/4)^4$.

\lead{Combining the phases.} For $g=|D-L|$ the first binomial large-deviation term is at most $g^2M/[2(M^2-g^2)]$ by integrating the second derivative of the Bernoulli divergence from $1/2$. Half the logarithm of $2M$ and a Stirling remainder at most $1/6$ cover the prefactor. When $M/L\le4$, the negative log probability of reaching the target table over both phases is at most
\[
 \frac{g^2M}{2(M^2-g^2)}
       +\frac{4J^2}{R}+\tfrac12\log(2M)+\tfrac32\log n+3.3 .
\]
The last constant includes the factors $L/M$ and $1/2$. We use integer ceilings for upper bounds and $\log 2<0.694$. At the terminal histogram this gives 63.3129 after outward rounding.

\lead{Independent comparison.} For some intervals a simpler strategy suffices. Use independent draws from a full-support local product-record law $Q$. Write $D(p\Vert Q)=\sum_i p_i\log(p_i/Q_i)$ for relative entropy, omitting zero terms. For histogram $h$ the negative log probability is at most
\[
 nD(h/n\Vert Q)+7.11+
       \tfrac12\left(\sum_i\log\max(1,h_i)-\log n\right).
\]
Here $7.11$ bounds $(7/2)\log(2\pi)+8/12$. For each cell with count $x$ and expectation $y>0$ we use
\[
 x\log(x/y)-x+y\le (x-y)^2/\max(y,2\min(x,y)).
\]
The first bound in the maximum follows from $\log u\le u-1$, the second from Taylor's formula. Use continuity at zero. For each chosen local law we checked the eight inequalities defining the even-parity hull. An independent calculation confirmed admissibility and the numerical bounds.

\lead{Coverage.} Counts are nondecreasing. Their endpoint values enclose every intermediate count, and interval arithmetic gives a common upper bound on the cost. We bisect until one of the two arguments applies. The 600 independent intervals and 6,328 memory intervals cover 55,110,210 prefixes. The largest certified upper bound is 69.9999. Data S1 lists the intervals and their bounds. A rule that rejects whenever a specified current table occurs would reject every path reaching that table or have rejected earlier. Its overall error already exceeds $1/H$. We allow repeated looks until rejection or a fixed horizon. A decision to stop earlier without rejecting, a data-dependent handoff time or any stored state from earlier looks could tell the reader about the path. Such information changes the distribution of the record and the bound.

\hd{M4}{What the seven counters measure}
Let $d=(2ab-1)\mathbf 1\{x\ne y\}$ and $c_0=3$, $c_1=9$. Define
\[
 s=10d+(-1)^b c_a x+(-1)^a c_b y .
\]
Under uniform independent settings and no signaling, $E(x\mid a,b)$ is independent of $b$, and likewise at the other station. Both added terms have expectation zero. For every deterministic local response the set of setting pairs with $x\ne y$ has even cardinality, so $E d\le0$. Hence $1+s/250$ has conditional expectation at most one for every local strategy. It is positive even at $s=-18$.
\begin{center}
\begin{minipage}{\linewidth}\small
\raggedright\textbf{Seven scores for the photon Bell test.} Find the two settings $ab$ and read across to the two detector readings $xy$ (1 for a click, 0 for silence). A score $s$ multiplies the evidence against a local explanation by $1+s/250$. Positive scores raise the product, negative scores lower it and zero leaves it unchanged.\par\smallskip
\centering
\begin{tabular}{crrrr}
\toprule
Settings $ab$ & Readings $xy=00$ & $01$ & $10$ & $11$\\
\midrule
00&0&$-7$&$-7$&6\\
01&0&$-1$&$-13$&6\\
10&0&$-13$&$-1$&6\\
11&0&1&1&$-18$\\
\bottomrule
\end{tabular}
\end{minipage}
\end{center}
The calibration probabilities in Supplementary Table S3 of ref.~\cite{later}, reproduced in M5, give means $0.00097870$ and $0.00097879$ for $10d$ and $s$. Rounding accounts for the distinction between the identity and the printed table. Variances are $1.36419$ and $0.23813$. We use the identity for the linear scores, before taking logarithms.

\lead{How we selected the counters.} After viewing the historical comparison we explored groupings of the twelve nonempty patterns, sorted by $T$. We searched the 462 partitions into seven consecutive groups with an additional group for silent trials. For each grouping we fitted factors to the published calibration distribution subject to the sixteen local inequalities. In the selected partition the adjacent groups containing patterns $1001$ and $0110$ in $(a,b,x,y)$ order had equal fitted factors. We merged these two groups. The six remaining groups and silence give the seven scores above. We assess this choice against the alternatives in M12.

For a reproducible check, replace the seven scores, in increasing order of the original labels, by
\[
             (-3A,-2A-B,-A-B,-B,0,B,A).
\]
For integers $0\le A,B\le250$ the same grouping supports all these choices. Retain strictly positive factors satisfying the local conditions. Directed interval arithmetic gives a unique maximum of expected log factor at $(6,1)$ among 14,028 choices on the printed distribution. The lower bound there exceeds $1.97977\times10^{-6}$ and the next largest upper bound is below $1.93577\times10^{-6}$. The grid comparison uses the printed distribution alone. We chose the family retrospectively.

\hd{M4 continued}{Selection and reconstruction of the crossing}
\lead{A finite selection allowance.} The 64 labelings consist of a swap or no swap of each station's settings and optional output flips at each of the four local settings. For each assignment and each grid pair from M4, use the product if the factors are nonnegative and locally valid. Give invalid choices value zero. The maximum divided by $64\cdot251^2$ is bounded above by the uniform mean of all these nonnegative evidence values. For the final counts, the single displayed component divided by that same divisor exceeds $4.93\times10^{34}$. A reader using the fixed seven counters needs only that component to obtain the lower bound. It cannot reconstruct arbitrary relabelings. This first divisor fixes the grouping. M12 extends the calculation to the search over partitions.

\lead{A continuous choice.} Alternatively replace $A/250,B/250$ by $u,v$ and integrate valid products over the unit square with density one. Give invalid products value zero. For the rectangle $[0.023,0.025]\times[0.003,0.005]$, all local and positivity inequalities hold at all four corners. By linearity they hold throughout. The sum of log factors is concave in the pair. Its minimum is bounded below by the least corner value. The area times the least product exceeds $2.56\times10^{35}$. Even a further division by 64 gives more than $4.00\times10^{33}$. These allowances cover selection within the specified families. A new experiment can fix a family in advance and use its corresponding allowance.

\lead{A different seven-symbol construction.} Let $L_j$ be the sum through trial $j$ of $\log T$, $h=0.02$ and $U_j=\lfloor L_j/h\rfloor$. The differences $U_j-U_{j-1}$ are integers from $-4$ through 2 by the bounds on $T$ in M1. Summing them gives $0\le L_j-hU_j<h$ at every step. The writer must keep the original running sum accurately enough to compute these differences. A reader can reject if $hU_j\ge\log H$ because this event implies $L_j\ge\log H$. This rule can cross later than the original.

In set 5 the original product and its rounded version both cross at trial 41,243,976. The unadjusted product of $1+s/250$ for the seven integer scores first crosses at trial 41,112,174. M12 gives the later crossings after adjustment. Each ordered record includes an eight-byte header and the 2,500,000-byte common calibration record. We recovered the same crossing times from the stored sequences (Data S1).

\hd{M5}{Power at the published calibration distribution}
Here $P$ is a planning law for independent trials. The four rows are the printed joint probabilities from Supplementary Table S3 of ref.~\cite{later}. We use all four setting masses $1/4$. The calculations allow per-cell perturbations up to $\eta$ subject to these masses.
\begin{center}
\begin{minipage}{\linewidth}\small
\raggedright\textbf{Chance of each setting and reading combination in the NIST photon model.} Rows give the two station settings $ab$. Columns give the detector readings $xy$ (1 for a click, 0 for silence). Each entry is a joint probability per trial. Each equally likely setting pair accounts for one quarter of all trials.\par\smallskip
\centering
\begin{tabular}{crrrr}
\toprule
Settings $ab$ & Readings $xy=11$ & $10$ & $01$ & $00$\\\midrule
00&0.00063301&0.00036794&0.00041085&0.24858820\\
01&0.00073159&0.00026936&0.00270824&0.24629081\\
10&0.00080002&0.00277179&0.00024384&0.24618435\\
11&0.00007087&0.00350093&0.00336896&0.24305924\\
\bottomrule
\end{tabular}
\end{minipage}
\end{center}
Let $B$ be the record of settings and agreement status in order. Write $d_i$ for the joint disagreement mass at setting pair $i$, $j=11$, $r=\sum_{i\ne j}d_i$, $g=r+d_j$ and $D=d_j-r$. A local comparison has disagreement masses $q_j=g/2$ and $q_i=d_i g/(2r)$ otherwise. With probability $4q_i$ for each $i\ne j$ use a parity pattern with just $i,j$ odd. Otherwise use all even parity. These patterns are local, and the total mixture weight is $2g$. Write $P_B,Q$ for the two laws on this alphabet. Then
\[
 \chi^2(P_B\Vert Q)=\frac{D^2}{g}+\frac{D^2}4
 \left(\frac1{1/4-g/2}+\sum_{i\ne j}
 \frac{(d_i/r)^2}{1/4-gd_i/(2r)}\right).
\]
For any rejection probability $\phi$ on the whole sequence with $\E_{Q^n}\phi\le1/H$, Cauchy--Schwarz gives $\E_{P_B^n}\phi\le[(1+\chi^2)^n/H]^{1/2}$. The changes in $d_i,r,g,D$ are at most $2\eta,6\eta,8\eta,8\eta$. The code enlarges the numerators and reduces the denominators accordingly.

Set $L=\log(1+s/250)$ or $L=\log T$ for M1. Let $m,V,b_3$ be its mean, variance and third absolute central moment. Write $\Phi$ for the standard normal distribution function. By Berry--Esseen \cite{shev} the power at $n=55,110,210$ is at least
\[
 \Phi\left((nm-\log H-c)/\sqrt{nV}\right)
                 -0.56 b_3/(\sqrt n V^{3/2}),
\]
where $c=0$ except for the rounded path, for which $c=0.02$. We enclose each raw moment by interval sums and bound the absolute third moment with the larger distance to the two endpoints of the mean interval. At $\eta=5\times10^{-9}$ the upper bound for $B$ is below $3.07\times10^{-8}$ and the lower bounds for the scores, $T$ and its rounded path exceed $0.98986$, $0.98996$ and $0.98993$. At $\eta=5\times10^{-7}$ the rounded path bound exceeds $0.9607$. At $10^{-6}$ it falls to $0.8764$ rounded down. These are sensitivity calculations, with no sampling coverage.

\hd{M6}{The calibrated comparison in the five collections}
Fix the calibration information and length. Let $\LL$ be a compact convex set of probability distributions for the report on one trial under the null. Assume some member gives every report positive probability. Conditional on the past, the next distribution may be any member of $\LL$. Consider a nonnegative function $e$ of the final counts with expectation at most one under all such processes. Require its logarithm to extend to a convex function of real counts on the simplex, using the multiplicative Jensen inequality when zeros occur. Write $h$ for a fixed integer histogram of total $n$, $p=h/n$ and $D$ for relative entropy. Then
\[
           \sup_e e(h)=\exp\left[n\min_{Q\in\LL}D(p\Vert Q)\right].
\]
Under $p^n$, the random count vector $J$ has mean $h$. For each $Q$ covering the support of $p$,
\[
 \log e(h)\le \E_{p^n}\log e(J)
 \le nD(p\Vert Q)+\log \E_{Q^n}e(J)\le nD(p\Vert Q).
\]
The middle step applies Jensen to $e(J)Q^n/p^n$. At a minimizer $Q^*$, differentiation towards every $R\in\LL$ gives $\sum_{p_i>0} R_i p_i/Q_i^*\le1$. Use $p_i/Q_i^*$ as factor and zero outside the support. Its product achieves equality \cite{pbr,reverse}. The product is valid for a planning law fixed in advance. The upper bound covers all positive fixed products and their mixtures.

\lead{Prediction.} Before retrieving the measurements we specified the following score (Data S1). For each of 64 relabelings, write the settings and readings in the order $(a,b,x,y)$. Let $h=+1$ for $0011$, $h=-1$ for $0110$, $1001$ or $1111$, and $h=0$ otherwise. Divide the sum of $h$ over the calibration trials by the number with $h\ne0$ and truncate the result to $[0,1/2]$ to obtain $f$. The factor for a trial is $1+fh$. Select the relabeling with the largest calibration log product, taking the first in case of ties. Keep the labeling and $f$ fixed thereafter. A local assignment producing a positive must also produce a negative on some setting, so the factor has conditional mean at most one under fair choices. The two outcomes together with $h$ take at most eight values.
\begin{center}
\begin{minipage}{\linewidth}\small
\raggedright\textbf{Can a test using three signs beat eight agreement counts?} For NIST photons, write the two settings then the two readings after relabeling. Multiply by $1+f$ for $0011$, by $1-f$ for $0110,1001,1111$ and by 1 otherwise. Compare the natural log product with the maximum for agreement and disagreement by setting, over valid fixed products and their mixtures. We subtract before rounding.\par\smallskip
\centering
\begin{tabular}{crrrr}
\toprule
Set & Fitted $f$ & Sign test & Eight-count limit & Test minus limit\\\midrule
1&$134/3493$&31.378&6.227&25.151\\
2&$7/135$&29.498&15.355&14.142\\
3&$52/1021$&32.692&18.075&14.617\\
4&$75/1636$&7.318&8.802&$-1.485$\\
5&$245/6087$&49.035&22.631&26.404\\
\bottomrule
\end{tabular}
\end{minipage}
\end{center}
For each row we bracketed the optimum using a feasible local law and a valid factor. The sign of each difference is constant across the resulting intervals. After exponentiation each sign product and each upper limit exceeded 20. The predicted advantage held in set 5 and in a majority of sets. Only set 4 reversed the order.

At the planned setting allowance $e=0.003$, keep the same positive increment and multiply the magnitude of the negative increment by $q/(1-q)$ with $q=1/2+e/(1+e^2)$. The fair-setting upper limit still applies because the enlarged null contains the fair laws. Sets 1, 2, 3 and 5 still exceed their respective upper limits. In set 4 the adjusted log product fell to $-2.037$.

\hd{M7}{Uncertainty in a forecast for a new experiment}
We now use the empirical distribution of the sixteen raw cells. Each historical sample has an external length $m$, with independent observations from one distribution $P$. The five data sets may have different laws. We consider the first five million trials of each, the remainder and the pooled sample. Use pooled conclusions only under stability across the split. For the sample distribution $p$ retain all fair no-signaling laws with $D(p\Vert P)\le\rho=39/m$. By Agrawal \cite{agg}, the total probability that any such region misses its target is at most
\[
                        15e^{-24}(39/15)^{15}<0.001.
\]
Overlap between the regions does not affect the union bound. The five regions for the assessment segments suffice for the main claims. For each of these we exhibit a fair no-signaling distribution inside the region by pooling the single-station rates over the remote settings and keeping the observed conditional coincidences. This verifies nonemptiness in the set of laws obeying no signaling. Membership in that set alone does not establish quantum realizability.

\lead{Simultaneous bounds on every contrast.} For any function $f$ of the sixteen symbols let $\bar f=\E_p f$, $V_f=\operatorname{var}_p f$. Then
\[
             \E_P f\le\bar f+\sqrt{2\rho V_f}+\rho(\max f-\bar f).
             \tag{M7}
\]
Apply Jensen's inequality to $G=1-u(f-\bar f)>0$. For $a=\max f-\bar f$,
\[
 \rho\ge \E_p\log G-\log\E_PG
 \ge -\frac{u^2 V_f}{2(1-ua)}+u(\E_P f-\bar f).
\]
The lower bound on the log uses its series on the positive side of $u(f-\bar f)$ and a quadratic bound on the negative side. Set $u=(a+\sqrt{V_f/(2\rho)})^{-1}$ and use continuity in degenerate cases. Negate $f$ for the lower bound. Bound ratios by applying (M7) to the numerator minus a candidate multiple of the denominator, after checking positivity of the latter. The event covers the entire law, so it remains valid for scores selected from that law's observed sample.

Write $G_0=\mathbf 1\{x\ne y\}$, $g=\E G_0$, $\mu=\E s=10D$ by M4 and $v=\E s^2$, with $D$ from M5. Over all five assessment regions the checks give $\mu>0$, $g<1/4$, $v>\mu^2$ and $\E s^3<0$. Subscripts $-,+$ denote lower and upper bounds. The forecasts assume that new observations are independent draws from a law in the stated region.

\lead{Stability checks.} We divided each assessment segment into ten consecutive portions. Pearson tests comparing all sixteen cell frequencies across portions gave $p$ values from 0.0677 to 0.551. Pooling over settings and comparing the four outcome frequencies gave 0.0444 in the fifth collection before adjustment for multiple tests. Such checks can reveal some forms of drift but cannot establish independence. The reconstruction in M1 and exclusions in M2 and M3 do not require a stable alternative.

\hd{M8}{Expected trials to rejection without a known source}
Let $I_B$ be the minimum relative entropy of the setting and product law from a local law on that alphabet. It is positive because $D>0$. It is also the best expected log evidence per trial for a reader who knows $P$. Jensen's inequality as in M6 gives the upper bound even without convexity when bounding the expectation, and the minimizing-law ratio attains it \cite{pbr,zhang}.

\lead{Upper bound.} Write $r=D/g$, $R=r_+$ and $\sigma_i=1$ for $i=11$, $-1$ otherwise. A local law can set its joint odd masses to $q_i=d_i(1-\sigma_i r)$. These differ from the choice in M5. They satisfy $q_{11}=\sum_{i\ne11}q_i\le d_{11}$, so the two-odd-pattern construction applies. Set $d_{\rm L}^+=\max_{i\ne11}d_i^+$. Then
\[
 I_B\le\frac{\psi\mu^2}{200g},\qquad
 \psi=1+R^2\left(\frac23+\frac{1}{2(1-R)}\right)
           +\frac{d_{11}^+(1+R)+d_{\rm L}^+}{2(1/4-d_{11}^+)} .
\]
For disagreement terms, sum $d_i[-\log(1-\sigma_i r)-\sigma_i r]$, retaining the cubic term and bounding the series remainder by $r^4/[4(1-r)]$. For agreements, bound $p\log(p/q)-p+q$ by $(p-q)^2/[2\min(p,q)]$. Use $\sum d_i^2/g\le[d_{11}^+(1+R)+d_{\rm L}^+]/2$.

\lead{Attainment on the seven counts.} Put $T_0=\mu_+/v_-$, which satisfies $18T_0<1$. Define
\[
 W(s)=s^2-2T_0s^3/3+T_0^2s^4/[2(1-18T_0)],\qquad w=\E_P W(s).
\]
For $0\le t\le T_0$, the same log series and $\E s^3<0$ give $\E_P\log(1+ts)\ge t\mu-t^2w/2$. Also $w\ge v$ and $t_*=\mu/w\le T_0$. We seek a lower bound $c$ on the ratio of the score test's expected log increment per trial at $t_*$ to $I_B$. To verify it we check that the lower bound in (M7) for $100G_0-c\psi W$ is positive. Consequently $\mu^2/(2w)>cI_B$. This step uses a common distribution for numerator and denominator.

\hd{M8 continued}{A finite mixture known before a repeat}
Let $t_{\min}=\mu_-/w_+$ and let $\eta\in(0,1)$ denote an allowed relative error. With $b=(1-\eta)/(1+\eta)$ take the smallest $K$ satisfying $T_0b^K\le t_{\min}$. Fix $t_j=(1-\eta)T_0b^j$ for $0\le j<K$ before any new measurements. The product mixture at trial $k$ is
\[
        E_k=K^{-1}\sum_{j=0}^{K-1}\prod_{i=1}^{k}(1+t_j s_i).
\]
It requires only the seven running counts and is a nonnegative supermartingale under the local null. One component has $|t_j/t_*-1|\le\eta$. Completing the square gives an expected log increment greater than $(1-\eta^2)c I_B$ for that component. No source parameter is needed to evaluate the mixture.

Let $h=\log(1/\alpha)$ and $\tau_S$ be the first time $E_k$ reaches $1/\alpha$. By the time the specified component reaches $K/\alpha$ the mixture has crossed. Its last log increment is at most $\log(1+6T_0)$. Stopping at that passage or any fixed horizon, independence gives an expected log product equal to the drift times the expected truncated time. The log product is bounded above by $h+\log K+\log(1+6T_0)$. Use monotone convergence for the times.

For any reader of the ordered products and settings controlling the probability of ever rejecting at $\alpha$, let $\tau_B$ be its rejection time. It may know the source. If $\E_P\tau_B$ is finite, apply the chain rule for relative entropy against repeated draws from the minimizing local law up to $\min(\tau_B,N)$. Data processing for rejection by $N$ gives $I_B\E_P\min(\tau_B,N)$ at least the binary relative entropy for that event. As $N$ grows the latter has limit inferior at least $h$. Infinite expectation gives the same conclusion. Thus
\[
 \frac{\E_P\tau_B}{\E_P\tau_S}\ge
 \frac{(1-\eta^2)c\,h}{h+\log K+\log(1+6T_0)} .
\]
\begin{center}
\begin{minipage}{\linewidth}\small
\raggedright\textbf{How much longer does the ordered record take to rule out a local explanation?} Local detectors can share history but cannot see the other setting. The last two columns bound mean trial ratios from below at two false-positive limits, with $H=1.5\times10^{32}$. Divide the mean wait with ordered settings and agreement by the mean wait with seven counts of scores assigned to settings and readings. The constant $c$ bounds the ratio of expected log evidence per trial from below in the opposite order (scores over agreement). At limit $1/H$ the test averages $K$ score products fixed in advance.\par Bounds hold jointly with at least 99.9\% confidence for independent repeats of the NIST photon experiments with stable sources and fair independent settings. Neither detector's outcome probabilities depend on the distant setting.\par\smallskip
\centering
\begin{tabular}{crrrr}
\toprule
Set & $c$ & $K$ at $1/H$ & Ratio at $1/H$ & Ratio at 5\%\\\midrule
1&5.60333&19&5.35130&3.27087\\
2&5.23803&17&5.00734&3.04120\\
3&5.24982&12&5.04335&3.44005\\
4&5.54559&28&5.26978&3.01903\\
5&5.33869&11&5.13566&3.50812\\
\bottomrule
\end{tabular}
\end{minipage}
\end{center}
We use $\eta=0.08$ at $H$. At 5\% we use $\eta=0.31$ and the tighter last increment $\log(1+6(1-\eta)T_0)$. We checked both designs independently by rational arithmetic (Data S1).

\hd{M9}{Minimum fixed length for 90 percent power}
Let $N_B,N_S$ be the minimum numbers of trials at which some randomized test of size $1/H$ under every local strategy with memory has power at least 0.9 for $P$. Here both readers may know $P$. The first has every ordered setting and product. The second has only the final seven counts. The following calculations apply to each assessment region in M7.

\lead{A lower bound on $N_B$.} Use the local $Q$ from M5. Write $\delta=D/g$, $\eta=2D/(1-2g)$, $\omega_i=d_i/\sum_{j\ne11}d_j$ for $i\ne11$ and $\psi=g(1+\max\omega_i)/(1-2g)$. Under $Q$ the odd likelihood ratios $1\pm\delta$ each have mass $g/2$. Their total divergence contribution is at most $g\delta^2/[2(1-\delta^2)]$ by the second derivative of symmetric binary divergence. The even ratios lie within $\eta\le\delta$ of one. Their contribution to $\chi^2$ is at most $g\delta^2\psi$ by M5, so the even divergence is at most this divided by $2(1-\eta)$. Conditional on a disagreement, the variance of log likelihood ratio under $P$ is $(1-\delta^2)\operatorname{atanh}^2\delta$.

For the length multiplier $C$ of the ordered record (table below), put $X=C/100$ and $n=\lfloor Cg/\mu^2\rfloor$. For the log likelihood ratio $L$ through trial $n$ we therefore have
\[
 \E_P L\le M=\frac X2\left(\frac1{1-\delta_+^2}+
     \frac{\psi_+}{1-\eta_+}\right),\quad
 \operatorname{sd}_P L\ge \sigma=\sqrt{(X-\mu_+\delta_+/10)(1-\delta_+^2)}.
\]
Bound the single-trial third absolute central moment by its range times its variance. The Berry--Esseen error is at most $\varepsilon_{\rm BE}=0.56\cdot 2\delta_+/[(1-\delta_+^2)\sigma]$. Put $b=69.48<\log(H/100)$. Every valid rejection probability $\phi$ satisfies
\[
 \E_P\phi\le0.01+\E_P\max\{1-\exp(b-L),0\}
       =0.01+\int_0^\infty e^{-u}P(L>b+u)\,du.
\]
Choose $z_B\ge(M-b)/\sigma$. Since $M>b+10$, the tail at $0\le u\le10$ is at most $\Phi(z_B-u/\sigma)+\varepsilon_{\rm BE}$. For larger $u$ use the bound at 10. Concavity on the positive half-line gives the tangent bound, hence $\E_P\phi\le0.01+\Phi(z_B)+\varepsilon_{\rm BE}-0.99995\,\varphi(z_B)/\sigma$ since $1-e^{-10}>0.99995$. Here $\varphi$ is the standard normal density. All five bounds are below 0.9. A longer sequence can emulate any shorter one.

\hd{M9 continued}{An upper bound on the number of score measurements}
The table below gives the length multiplier $K_S$ for the test based on seven counts. Set $\kappa=17/20$, $t=\kappa\mu/v$, $n=\lceil K_S g/\mu^2\rceil$ and $c=v/g$. Multiply $1+ts$ on each trial, using the seven terminal counts. Positivity holds because $18t_+<1$. Define the convex functions
\[
 R_s(t)=\frac{ts-\log(1+ts)}{t^2}=s^2\int_0^1\frac{u\,du}{1+uts},
 \quad U_s(t)=\frac{\log^2(1+ts)}{t^2}=s^2\left(\int_0^1\frac{du}{1+uts}\right)^2 .
\]
For the log product to exceed $\log H$ in mean by $z_S$ standard deviations it suffices that
\[
 K_S c-\kappa K_S\E_P R_s/g-(74.09/\kappa)c^2
       \ge z_S c\sqrt{K_S\E_P U_s/g}.
\]
This uses second moment as an upper bound for variance. It ensures positive drift and continues to hold on rounding the trial number up. With $h=1/4$ use $2c\sqrt u\le hc^2+u/h$ and $c^2\le(c_-+c_+)c-c_-c_+$. Put $A=74.09/\kappa+z_S\sqrt{K_S}\,h/2$, $J=z_S\sqrt{K_S}/(2h)$. By convexity it suffices to check a positive lower bound by (M7) at both $t=0$ and $t=t_+$ on
\[
        K_S s^2-\kappa K_S R_s(t)-J U_s(t)-A[(c_-+c_+)s^2-c_-c_+G_0].
\]

For $Z=\log(1+ts)$, convexity gives $U_s(t)\ge s^2-ts^3$. Since $0<\E Z\le t\mu$, $\operatorname{var} Z\ge t^2(v-\mu^2)$. Choose $\tau$ with $\E_P\max\{|s|^3,U_s(t_+)^{3/2}\}\le\tau v$. For $r=1-18t_+$, expanding $(|Z|+t\mu)^3$ bounds the third absolute central moment by $t^3v F$ where $F=\tau+3\mu_+/r^2+(54\mu_+^2/r+\mu_+^3)/v_-$. Write $\overline{\mu/v}$ for an upper bound on the ratio $\mu/v$ from M7. The power is at least
$\Phi(z_S)-0.56 F\,\overline{\mu/v}\,\sqrt{c_+/K_S}(1-\mu_+^2/v_-)^{-3/2}$. The upper bound for $B$ uses $\lfloor Cg/\mu^2\rfloor$ trials and the lower bound for $S$ uses $\lceil K_S g/\mu^2\rceil$. Thus $N_B/N_S>C/(K_S+\mu_+^2/g_-)$.

\begin{center}
\begin{minipage}{\linewidth}\small
\raggedright\textbf{Trials needed for 90\% probability of rejecting a local explanation.} A local detector sees shared history and its own setting. At false-positive limit $1/(1.5\times10^{32})$, $B$ keeps settings and agreement in order. $S$ counts seven scores assigned to settings and readings. Compare the power ceiling for $B$ at $\lfloor Cg/\mu^2\rfloor$ trials with the power floor for $S$ at $\lceil K_S g/\mu^2\rceil$ trials. The length multipliers $C,K_S$ scale the disagreement probability $g$ divided by the squared mean score $\mu^2$. The $z$ values give distances from thresholds in standard deviations in the normal bounds. Only $S$ reaches 90\% at its stated length. The last column bounds the required length ratio $B/S$ from below.\par Bounds hold jointly with at least 99.9\% confidence for independent repeats of the NIST photon experiments with stable sources and fair independent settings. Neither detector's outcome probabilities depend on the distant setting.\par\smallskip
\centering
\begin{tabular}{crrrrrrr}
\toprule
Set &$C$&$z_B$&Power ceiling, $B$&$K_S$&$z_S$&Power floor, $S$&Ratio bound\\\midrule
1&16868&1.29350&0.899882&3158&1.304&0.900127&5.34135\\
2&17120&1.28860&0.899888&3408&1.322&0.900038&5.02347\\
3&16893&1.29248&0.899926&3374&1.307&0.900111&5.00681\\
4&16881&1.29370&0.899894&3194&1.303&0.900115&5.28522\\
5&16910&1.29440&0.899910&3327&1.298&0.900058&5.08265\\
\bottomrule
\end{tabular}
\end{minipage}
\end{center}
We round bounds outwards for display. Independent checks use the unrounded rational endpoints (Data S1).

\begin{table}[!ht]
\caption{\small\textbf{Seven score counts can reduce the required number of photon trials.}
We test whether each station could respond using shared history and its own setting alone. The ordered record keeps both settings and whether the detectors agree on every trial. The seven counts group trials by a score for settings and readings that distinguishes two clicks from two silent detectors.
Each ratio divides the trials needed with the ordered record by those needed with seven counts. At 90\% detection probability even the best ordered test needs at least 5.006 times as many trials for NIST set 3. Fixed-length tests may know the source. For mean waiting times we fix a mixture of score tests in advance.
We project independent repeats from each of five NIST photon samples with a stable source, fair independent settings and no effect of the distant setting on a detector's outcome probabilities. Bounds hold jointly with at least 99.9\% confidence. Bold marks column minima. The stricter false-positive limit is $1/H$, where $H=1.5\times10^{32}$.}\label{tab:cost}
\medskip\centering\small
\renewcommand{\arraystretch}{1.24}
\begin{tabular*}{\linewidth}{@{\extracolsep{\fill}}lrrr@{}}
\toprule
&\multicolumn{3}{c}{Lower bounds on trial ratios (ordered record / seven counts)}\\
\cline{2-4}\noalign{\vskip 3pt}
&\multicolumn{1}{c}{Fixed length for 90\% power}&\multicolumn{2}{c}{Mean trials to rejection}\\[2pt]
\cline{2-2}\cline{3-4}\noalign{\vskip 3pt}
Photon sample & Limit $1/H$ & Limit $1/H$ & Limit 5\%\\
\midrule
NIST 1 & 5.341 & 5.351 & 3.270\\
NIST 2 & 5.023 & \textbf{5.007} & 3.041\\
NIST 3 & \textbf{5.006} & 5.043 & 3.440\\
NIST 4 & 5.285 & 5.269 & \textbf{3.019}\\
NIST 5 & 5.082 & 5.135 & 3.508\\
\bottomrule
\end{tabular*}
\end{table}

\hd{M10}{A reversal on another physical platform}
\lead{Prediction.} Under an ideal source $P$ let the probability of winning a fixed CHSH game be $p>3/4$ at every setting, with equal conditional probability for the two outcomes within each parity. Assume fair settings. For $p=3/4$ the corresponding $Q$ is local. Choose a uniformly random losing setting pair, a deterministic strategy winning on the remaining three pairs, and a fair simultaneous flip of both outputs. The likelihood ratio for $P$ against $Q$ is $p/(3/4)$ on a win and $(1-p)/(1/4)$ on a loss. Its product has expectation at most one under every local strategy with memory. For independent repetitions it attains the full expected log limit $nD(P\Vert Q)$, by Jensen's inequality applied under $P$ to any evidence value divided by the likelihood ratio. The record $B$ suffices. Under any of the 64 local relabelings the silent class in $S$ contains a local deterministic pattern over the four settings. That pattern wins on one or three settings, so the class merges two different likelihood ratios. Strict data processing gives a lower expected log limit for $S$. We used this symmetry to predict which test would accumulate more evidence and checked that prediction on the circuit measurements.

\lead{Information available.} Before retrieving the ETH Zurich circuit measurements~\cite{storz,circuitdata}, we recorded the proposed direction of the comparison, the sample split, the tests and a stronger conjecture (Data S1). We knew the published result. Table SV gives all counts, so the initial counts determine the remaining totals. We fitted the tests on the first fifth alone and recorded the forecasts before examining the later trials. We planned a chronological comparison only if the trial times could be verified. The release gives no trial times, so we used the order of the observations in the release. The plan had no external registration.

For each of the $2^{20}$ trials we paired each station's setting with its outcome and encoded $+1$ as 0 and $-1$ as 1. We matched all sixteen Table SV counts, found 796,228 wins and recovered the four-correlation sum 2.07472447. Our check of the four marginal tests differed from Table SVI. A decimal-place discrepancy in rows two and four has already been reported \cite{errata}. None of our tests uses these marginal $p$ values.

\lead{Selection.} A four-bit pattern gives the required outcome parity in setting order $00,01,10,11$, with 1 for disagreement. Among patterns with an odd number of ones choose the one with the most training wins. Use the training fraction clipped to $[0.75,0.999]$ in the two factors above. For $S$ search the 64 relabelings and valid integer pairs of M4 by training log product. A six-bit code specifies flips, with 1 for a flip. The first two bits act on settings $a,b$. The next two act on $x$ for original settings $a=0,1$, respectively, and the last two on $y$ for original settings $b=0,1$. Use lexical order for ties. The first 209,715 records selected game $0100$, $p=52813/69905$, relabeling $110111$ and pair $(2,4)$. Here the seven classes include tied factor values. Multiply each training log mean by the remaining length 838,861 for the two forecasts.

\begin{table}[!ht]
\caption{\small\textbf{The win test gives more evidence for circuits and the seven classes for photons.}
Each station chooses one of two settings independently with equal probability. A local model lets them share history but hides each current setting from the other station. A win means the two readings agree or disagree as prescribed for that setting pair. The other test sorts settings and readings into seven classes. It can distinguish two clicks from two silent detectors in the photon experiments.
We fitted both tests on the first fifth of each data set and evaluated them on the rest. We planned the split before retrieving the ETH Zurich circuit data and used it retrospectively for the NIST photon data.
For each test, multiply the fitted factors for the observed trials. Under a local model this product has mean at most one. A larger natural log gives stronger evidence against locality (bold). A negative value means the product fell below one. At zero here every factor was one. Neither establishes locality.}\label{tab:forecast}
\medskip\centering\small
\renewcommand{\arraystretch}{1.24}
\begin{tabular*}{\linewidth}{@{\extracolsep{\fill}}lrrrr@{}}
\toprule
&\multicolumn{2}{c}{Number of trials}&\multicolumn{2}{c}{Log evidence on test trials}\\[2pt]
\cline{2-3}\cline{4-5}\noalign{\vskip 3pt}
Source & For fitting & For testing & Win or loss & Seven classes\\
\midrule
ETH circuits & 209,715 & 838,861 & \textbf{187.01} & 160.72\\
NIST 1 & 5,973,064 & 23,892,256 & 0.00 & \textbf{44.88}\\
NIST 2 & 5,961,994 & 23,847,976 & $-1.12$ & \textbf{48.06}\\
NIST 3 & 5,963,791 & 23,855,168 & 0.00 & \textbf{71.82}\\
NIST 4 & 5,969,364 & 23,877,458 & $-0.19$ & \textbf{42.76}\\
NIST 5 & 12,022,042 & 48,088,168 & $-1.77$ & \textbf{87.46}\\
\bottomrule
\end{tabular*}
\end{table}

\hd{M10 continued}{Tests, counterexample and record sizes}
The held-out trials gave 637,789 wins. The two fixed log values were 187.01318 and 160.72112, compared with forecasts 67.92259 and 65.42621. Under the idealized setting assumptions both observed values exceed $\log H$, contrary to the point forecasts. Both the forecast and the observations rank the win test first. These are descriptive comparisons of the two log values.

\lead{A failed prediction.} We additionally predicted a value for $B$ above the maximum M6 limit across all 64 choices for $S$. A local witness for the training orientation bounds its log-convex value by 183.536. However, under orientation $010101$ a valid product can attain more than 191.898. Data S1 gives the factors. For lower bounds we use positive rational factors and check their four-setting averages at all deterministic vertices. For upper bounds use rational local mixtures in M6 and bound logarithms as in M5. This disproves the prediction. Choosing the most favorable grouping after observing the outcomes gives no valid test without a correction. The M2 upper bound maximized over orientations was also inconclusive (230.30 on the log scale).

\lead{Conditional setting probabilities.} For joint probabilities in $[(1-e)^2/4,(1+e)^2/4]$ use $q=1-(1-e)^2/4$ for the maximum local win rate. Replace $3/4$ by $q$ and $p$ by $\max(p,q)$. For $S$ divide positive increments above one by $(1+e)^2$ and negative increments by $(1-e)^2$. This gives the following observed log values.

\begin{center}
\begin{minipage}{\linewidth}\small
\raggedright\textbf{Allowing for unequal setting probabilities in the ETH Zurich circuit test.} Each entry is the natural log of the evidence product against local responses on 838,861 test trials. Larger values give stronger evidence. Local stations use only shared history and their own settings. The win test counts disagreement at $01$ and agreement elsewhere. The other test groups settings and readings into seven classes. Given the past, each setting pair can have probability from $(1-e)^2/4$ to $(1+e)^2/4$. We vary this allowance, holding the data fixed.\par\smallskip
\centering
\begin{tabular}{@{}lrrrr@{}}
\toprule
Assumed allowance $e$&0&0.00024&0.003&0.0065\\\midrule
Win test&187.01&181.51&122.86&60.64\\
Seven classes&160.72&156.58&108.94&48.53\\
\bottomrule
\end{tabular}
\end{minipage}
\end{center}
As a separate sensitivity calculation use the larger of the two published setting allowances, $e=5.243\times10^{-6}$ on both arms, the above joint interval and the more conservative $q=3(1+e)^2/4$ from the sum of three winning probabilities. The corresponding values are 186.65 and 160.63. None of these calculations estimates the setting bias.

\lead{Keeping both tests.} We repeated the fitting procedure on the five previously analyzed photon data sets (Table~\ref{tab:forecast}). We used the first fifth instead of the original calibration lengths. Independent reconstructions recovered both sets of counts using only the record and design for each experiment. Averaging the two tests' e-values loses at most $\log 2$ in log evidence relative to the larger one. For the circuit segment even the entire sixteen-cell histogram needs only $\lceil\log_2\binom{838861+15}{15}\rceil=255$ bits. We recovered all sixteen counts exactly from this representation. The sixteen-cell final histogram for all 1,048,576 trials requires 260 bits. These counts do not preserve order.

\hd{M11}{The published bound for the full circuit experiment}
We compared summaries of all $n=2^{20}$ trials in the published orientation \cite{storz}. Each reader receives one summary with its design, length and recording map. We use no calibration subset. Our retrospective benchmark is the probability bound reported in Supplementary Section X of Storz et al. Their original decision threshold could have differed.

\lead{Recovery.} Record $B$ retains the setting pair and agreement indicator. A win requires disagreement at $01$ and agreement elsewhere. Let $W_n$ be the number of wins in $n$ trials and $w$ the observed count. Suppose the conditional win probability is bounded by $q$. By sequential coupling, for devices with memory, $\Pr(W_n\ge w)\le \Pr(\mathrm{Bin}(n,q)\ge w)$. Use the bound in their equation (26), $q=3(1+e)^2/4$, with $e=5.24\times10^{-6}$. The observed $w=796{,}228$ gives an inclusive tail of $3.62343\times10^{-109}$ or less. With $e=5.243\times10^{-6}$ the tail remains below $3.64\times10^{-109}$. A direct bound divides the first probability mass by $1-q(n-w)/[(1-q)(w+1)]$, since the successive ratios decrease. The fixed level $\alpha=10^{-108}$ test is valid. Its rejection indicator divided by $\alpha$ is a valid evidence value. The reciprocal of an observed $p$ value need not be one.

\lead{An upper bound for any fixed seven-class summary.} Fix any of the 64 local relabelings before this experiment. For its seven counts $c$ we provide integer weights on deterministic local vertices with fair settings. Normalizing gives a positive local probability vector $r$. Independent trials from that law produce this table with probability
\[
  \pi_r(c)=\frac{n!}{\prod_i c_i!}\prod_i r_i^{c_i}.
\]
It suffices to find one such law for each table. We may choose the witness after observing $c$ because every valid test must control its size under every one of these laws. We verify $-\log\pi_r(c)<232.284$ for all 64 choices. By M2 any level $\alpha$ test rejects on its table with probability at most $\alpha\exp(232.284)<7.6\times10^{-8}$. This holds under the larger null allowing the stated setting biases because it contains the fair laws. The maximum over the 64 upper bounds is safe for any single choice fixed independently of these outcomes. A reader who sees a selection based on these same outcomes, several orientations or order information has additional information.

\lead{Joint record.} The 32-byte record contains seven product counts and the three additional score splits in ten 24-bit words, with two padding bytes. From this record alone we recovered the game wins and the seven score counts. An independent calculation reconstructed all local laws from the public experiment (Data S1).

\hd{M11 continued}{Verification and a test without a fitted effect size}
\lead{Numerical bounds.} Using the rational local weights in Data S1, we reconstructed each setting and outcome map, checked each weight and computed the probability vector after normalization. For integer $k\ge1$ we bound $\log(k!)$ between
\[
 (k+\tfrac12)\log k-k+\tfrac12\log(2\pi)+\frac{1}{12k+1}
 \quad\text{and}\quad
 (k+\tfrac12)\log k-k+\tfrac12\log(2\pi)+\frac{1}{12k}.
\]
These are Robbins' bounds \cite{robbins}. We enclose $\pi$ between 3.14159 and 3.14160 and use rational logarithm bounds. The measured cells are positive. For M10 we also verify the probabilities for each of the 64 held-out tables by the same calculation.

\lead{What failed in M10?} The trained test used a single estimate of the win probability. After observing the failure of the stronger prediction, we asked whether another reader of the product counts might do better. The following test uses neither the fitted win fraction nor an estimated game orientation. It requires the public conditional win bound $q$ to apply to all eight odd games. Under fair settings $q=3/4$. An upper bound of $(1+e)^2/4$ on each joint setting probability also suffices with the larger $q$ above.

For game $j$ and count $w_j$, write $L_j(p)=(p/q)^{w_j}[(1-p)/(1-q)]^{n-w_j}$. For a fixed $p\ge q$ the next factor has local conditional expectation at most one. Hence the following average is valid, including with memory.
\[
  E_B=\frac1{8(1-q)}\sum_{j=1}^8\int_q^1 L_j(p)\,dp .
\]
For a single term write $w=w_j$. Integration by parts gives
\[
 \int_q^1 L_j(p)\,dp =
 \frac{\Pr(\mathrm{Bin}(n+1,q)\le w)}
 {(n+1)\Pr(\mathrm{Bin}(n,q)=w)}.
\]
We lower-bound the numerator by $1-(n+1)q(1-q)/[w+1-(n+1)q]^2$ when the gap is positive. Retaining just one term for this lower bound, with the full divisor eight, gives $\log E_B>232.26$ on the M10 held-out trials. Every valid evidence value for any fixed seven-class histogram there has log value below 230.30. At $e=5.243\times10^{-6}$ the mixture still exceeds 231.90 on the log scale (Data S1). This existence result leaves the failed advance prediction for the trained factor unchanged.

\hd{M12}{Allowing for the choice of grouping}
\lead{The selection question.} The adjustment in M4 fixes the partition of the outcomes. Would the same seven counts suffice if we also allowed a choice of partition? We answer this for a larger, explicitly bounded family. The construction is retrospective. It specifies what a device programmed with this family before the evaluation trials could establish.

Order the twelve nonsilent patterns by the printed factors $T$ in M1. Give silent trials a factor of one. For each of the $\binom{11}{6}=462$ ways to divide the ordered patterns into seven nonempty consecutive groups, fit one set of factors to the calibration distribution alone as in M4. Round the factors down and check all local inequalities. The two adjacent groups with identical fitted factors in the selected partition contain patterns 1001 and 0110.

\begin{figure}[!ht]
\centering
\includegraphics[width=\linewidth]{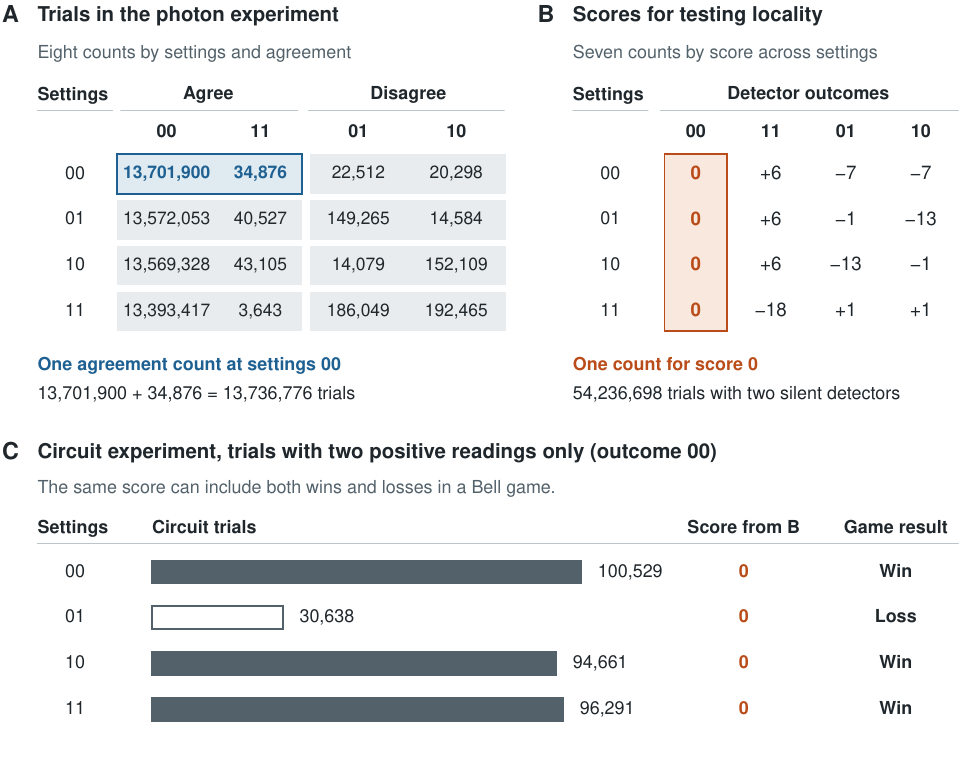}
\caption{\textbf{Two ways of counting the same trials preserve different information.}
Each of two stations chooses setting 0 or 1 and reports outcome 0 or 1. In each pair of digits, the first digit belongs to the first station.
\textbf{(A)} The entries count trials after calibration in photon set 5 from the US National Institute of Standards and Technology. Outcome 1 means a click. For each setting pair we add the two agreement counts and separately add the two disagreement counts. The blue outline marks one such sum.
\textbf{(B)} A second record groups trials by a score for testing whether each station could respond using only shared history and its own setting. Positive scores increase evidence against that explanation, negative scores decrease it and zero leaves it unchanged. The orange outline groups all trials with two silent detectors.
\textbf{(C)} In the ETH Zurich circuit experiment, outcome 00 means two positive readings. All trials shown would score zero in (B). Agreement wins the game at three setting pairs (filled bars). At settings 01 it loses (open bar).}
\label{fig:group}
\end{figure}

In a second family, divide the same ordered patterns into six nonempty groups. This includes every possible joining of adjacent groups from the first family. There are $\binom{11}{5}=462$ such divisions. Each arises six times because six unused cuts can restore a seventh group. The scores depend only on the final division and the weight pair. Assign the scores
\[
             (-3A,-2A-B,-A-B,-B,B,A)
\]
in group order, with the factor $1+s/250$. Retain the grid of M4. Because the first group is nonempty, $A>83$ would give it a negative factor. Thus at most $84\cdot251$ choices per partition need consideration. For each choice check nonnegativity and the sixteen local inequalities. Replace any invalid product by zero. The selected grouping of Fig.~\ref{fig:group}B appears with $A=6$ and $B=1$.

Allow all 64 local relabelings of both families. The number of products is bounded by
\[
             K=64\left[462+462(84\cdot251)\right]=623{,}441{,}280.
\]
At every time the largest product divided by $K$ is at most the sum divided by $K$. The sum divided by $K$ is a nonnegative supermartingale under every local explanation, conditional on calibration. Its initial value is at most one. Hence the probability that any such product ever reaches $KH$ is at most $1/H$. The reader needs to compute only the selected product to show one crossing. Evaluating the remaining candidates would require more than the selected counts.

On the final NIST table the selected product divided by $K$ exceeds $3.19\times10^{32}$. This allowance covers changes of grouping, weights and labeling within a family with fixed ordering, factor formula and calibration procedure.

\hd{M12 continued}{First crossings on the measured sequences}
\lead{Photon trials.} The original product crossed $H$ after 41,243,976 evaluation trials. The selected score product crossed after 41,112,174 trials with no adjustment, 49,174,675 with the M4 divisor, and 54,957,442 with the larger divisor above. These times require access to the sequence during recording. A final table establishes a terminal inequality but does not usually recover a first crossing.

\lead{Circuit trials.} The two fitted products in M10 were fixed by the initial 209,715 rows. The comparison of first crossing times came later. We retain the planned thresholds 20 and $H$. Here $H$ comes from the photon experiment. The circuit benchmark in M11 is a separate calculation on the entire release.

\begin{center}
\begin{minipage}{\linewidth}\small
\raggedright\textbf{When did each circuit test first reach the evidence threshold?} After 209,715 calibration trials at ETH Zurich, start each product at one and multiply by a factor per trial. With fair independent settings, a threshold $T$ limits the chance of ever rejecting a local explanation in error to $1/T$ per test. The win test counts disagreement at settings $01$ and agreement elsewhere. The other test groups settings and readings into seven classes. Counts start after calibration. Savings divide the extra trials for seven classes by its total including calibration.\par\smallskip
\centering
\begin{tabular}{@{}lrrrr@{}}
\toprule
Threshold & Win test & Seven classes & Extra trials & Savings with calibration\\
\midrule
20 & 8,269 & 8,848 & 579 & 0.26\%\\
$1.5\times10^{32}$ & 364,488 & 438,453 & 73,965 & 11.41\%\\
\bottomrule
\end{tabular}
\end{minipage}
\end{center}
At $H$ the two totals including calibration were 574,203 and 648,168. With $e=5.243\times10^{-6}$ and the M10 upper and lower bounds on each conditional setting-pair probability, the corresponding postcalibration counts were 364,583 and 438,460. This calculation uses $q=1-(1-e)^2/4$, whereas M11 uses the published bound on three winning pairs.

\lead{Sensitivity to order.} We shuffled the same 838,861 evaluation rows 1,000 times and gave both tests each permutation. At 20 the win test crossed first in 682 orderings, the seven-class test in 314, with four ties. At $H$ the win test crossed first in all 1,000 orderings. The permutations measure sensitivity to order within a single experiment.

\lead{Checking the crossing times.} We checked the conditional factor bounds and accumulated the log factors with bounds on rounding error. An independent calculation from the original observations gave the same circuit counts and the same first three photon crossing times. For the larger family, integer upper and lower bounds on the cumulative log product gave the same first crossing. Data S1 gives the individual permutation results and all comparisons across sample splits.

\hd{M12 continued, joint test}{One decision procedure for both experiments}
\lead{Design.} A laboratory need not know which of the two tables will carry the stronger evidence. Here we fix both tests, including their orientations, across the two experiments. The benchmark $\alpha$, trial count $n$, and bound $u/4$ on each conditional setting-pair probability are design inputs. We use $u=1$ for NIST and $u=(1+5.243\times10^{-6})^2$ for ETH, as in M11. For the latter, the bound is conditional on the past and on the local hidden variables. The fixed-length calculation gives the reader only the joint counts and the design. Neither reader receives the source's outcome frequencies in any other form.

Let $w$ count wins for the game requiring disagreement at $01$ and agreement elsewhere in both experiments. Write $a_s$ for the number of occurrences of score $s$ from Fig.~\ref{fig:group}B without relabeling. Define
\[
  p_B=\Pr\{\operatorname{Bin}(n,3u/4)\ge w\},\qquad
  E_S=\frac{1}{K}\prod_s\left(\frac{1+s/250}{u}\right)^{a_s},
\]
where $K$ is the divisor for the larger family above. Reject if $p_B\le\alpha/2$ or $E_S\ge2/\alpha$.

\lead{False-positive control.} No deterministic local assignment can win on more than three setting pairs. The conditional win probability is at most $3u/4$, so the binomial tail is valid as in M11. Each unadjusted score factor is nonnegative and its sum over the four equally weighted choices of settings is at most four for every assignment. Its conditional expectation is therefore at most $u$. Dividing by $u$ gives a valid factor. The same argument applies to every locally valid component in the family. For the fixed score alone the divisor $K$ is conservative. The union bound controls the rejection probability at $\alpha$ even though both tests use the same outcomes.

\lead{Joint records.} Including padding, the joint record occupies 30 bytes for the photons and 32 bytes for the circuits. For photons the adjusted product exceeds $3.19\times10^{32}>2H$. For circuits the tail is below $3.64\times10^{-109}<10^{-108}/2$. Thus the same procedure reaches both benchmarks without choosing between the tests after seeing their values. We developed the procedure retrospectively (Data S1).

\hd{M13}{The same CHSH contrast before and after pooling}

\lead{The measured value.} Let $A_{ab}$ and $D_{ab}$ count agreements and disagreements for settings $ab$. At the fixed endpoint after calibration all four denominators are positive. With $w_{ab}=(-1)^{ab}$, the measured value from the 16 original cells and the value computed separately from the eight stored integers in M2 both equal
\[
  \widehat S=\sum_{ab} w_{ab}\,\frac{A_{ab}-D_{ab}}{A_{ab}+D_{ab}}
  =\frac{2002609519121711434913248676}{1000888699000489125904693691}.
\]
This pairing of settings requires disagreement at $11$ to win. In this direction the win count $W$ is 41,340,303. The four setting totals differ, so $8W/n-4$ and $\widehat S$ differ. The game used for the joint test in M12 requires disagreement at $01$.

\lead{The target of inference.} Condition on the common calibration. Write $\mathcal F_{t-1}$ for the trial history before the next settings are drawn. Let $p_{ab,t}$ denote the conditional probability of disagreement at setting pair $ab$. Put $S_t=\sum_{ab}w_{ab}(1-2p_{ab,t})$ and $\overline S_n=n^{-1}\sum_{t=1}^n S_t$. Each setting pair has conditional probability $1/4$. We assume no signaling for the conditional outcome distribution on every trial. We allow memory, so $\overline S_n$ can depend on the realized history. For a stationary independent source this target is its CHSH contrast. With the score $d$ from M4,
\[
 \E(d_t\mid\mathcal F_{t-1})
 =\tfrac14(p_{11,t}-p_{00,t}-p_{01,t}-p_{10,t})=(S_t-2)/8.
\]
The two single-station terms in M4 have conditional mean zero, so $\E(s_t\mid\mathcal F_{t-1})=10(S_t-2)/8$. These are statements about expectations. The measured contrast uses the observed setting totals. To see why it estimates this target even with memory, let $N_{ab}=A_{ab}+D_{ab}$. The differences $N_{ab}-n/4$ and $D_{ab}-\sum_{t=1}^n p_{ab,t}/4$ are sums of bounded martingale differences. Dividing by $n$ gives quantities tending to zero almost surely. Hence $D_{ab}/N_{ab}-n^{-1}\sum_{t=1}^n p_{ab,t}$ tends to zero, as does $\widehat S-\overline S_n$. The finite-sample confidence calculation below does not use this limit.

\lead{A bound from the published factors.} We derived a bound for this target from the printed $T$ in M1. For each of the 16 possible trials,
\[
 T(a,b,x,y) \le 1+\lambda d + (-1)^b u_a x+(-1)^a v_b y,
\]
\[
 10^{10}(\lambda,u_0,u_1,v_0,v_1)=(401700310,106348256,364483085,137208097,362475665).
\]
To obtain the coefficients, impose equality for $abxy=0011,0111,1011,1110,1101$. Adding these five equations gives $2\lambda$ as the sum of the five values of $T-1$. Substitution gives $u$ and $v$. In binary order of $abxy$, the 16 slacks in units of $10^{-10}$ are
\[
 (0,129,142,0,\;0,21,191,0,\;0,210,21,0,\;0,0,0,687).
\]
The coefficients use only the factors fixed in M1. The conditional expectation of the right side is $1+\lambda(S_t-2)/8$. Using $1+z\le\exp(z)$, we obtain the nonnegative supermartingale
\[
  M_n=P_n\exp\!\left\{-\frac{\lambda}{8}\sum_{t=1}^n(S_t-2)\right\},
  \qquad P_n=\prod_{t=1}^n T_t,\qquad M_0=1.
\]
Thus $\PP\{\exists n\ge1\,:\,M_n\ge H\}\le 1/H$. With probability at least $1-1/H$, inversion gives a lower bound at every length $n$~\cite{howard},
\begin{equation}
  \overline S_n\ge 2+\frac{8}{\lambda n}\ln(P_n/H).
\label{eq:contrast}
\end{equation} At the fixed endpoint, $\ln P_n>95.10818$ and the lower limit rounded down is $2.00007596$. The analysis uses the published product to bound a contrast. Randomness extraction is a separate calculation in the original experiment~\cite{later}.

\hd{M13 continued}{What each final record can establish}

\lead{An upper limit on all lower confidence bounds.} Consider a deterministic function $L$ of the eight final counts with
$\PP\{L>\overline S_n\}\leq1/H$ under every process just specified. The local construction of M3 obeys these assumptions. In the first phase its assignments disagree at $11$ and one other setting pair. In the second they agree everywhere. Both give $S_t=2$ on every history. Under this single process the observed final table $h$ has probability at least $\exp(-63.3129)>1/H$. If $L(h)>2$, coverage fails whenever that table occurs. Thus every such $L$ satisfies $L(h)\le2$. The full data and the eight counts are compared at the same endpoint, with the same target, model and error allowance.

\lead{Restoring a lower limit above 2.} The joint photon record of M12 also preserves $\widehat S$. For a trial law $Q$ with fair independent settings, write $S(Q)=\sum_{a,b}(-1)^{ab}\{1-2Q(x\ne y\mid a,b)\}$ in the same orientation as $\widehat S$. For the confidence calculation we use its seven counts to form $V_n=\prod_t(1+s_t/250)$. By M4 this factor satisfies the same conditional mean relation as above with slope $\lambda_s=10/250$. To allow selection, take the family in M12 and retain only factors $F$ for which
\[
 \E_Q F\ \leq\ 1+\lambda_s\{S(Q)-2\}/8
\]
for every no-signaling trial law $Q$ with fair independent settings. This is a restriction on the factor and the design alone. The displayed score satisfies it with equality. There are at most $K=623{,}441{,}280$ candidates. For each, the supermartingale argument gives error at most $1/(2KH)$ at threshold $2KH$. A union bound gives simultaneous error at most $1/(2H)$. With the same half allowance for the score as in M12, the joint counts give
\[
  2+\frac{200}{n}\ln\{V_n/(2KH)\}\ \geq\ 2.00000022 .
\]
This smaller lower limit also exceeds 2. The restriction to a single direction applies to this confidence calculation. The test of locality in M12 allows the larger family. Both calculations describe procedures a reader could specify before observing a new run.

\lead{Changing the confidence level.} To see what the eight counts retain, consider each of the 64 local relabelings $g$ of M4 and each $j=1,\ldots,250$. Let $d_t^g$ be the disagreement score in those labels and $S_t^g$ the corresponding trial contrast. Apply the same exponential bound separately to each product of $1+(j/250)d_t^g$. Give each choice error allowance $10^{-5}/(64\cdot251)$, reserving one unused share per labeling for $j=0$. This gives simultaneous lower bounds on the corresponding mean contrasts. For the original labels and $j=2$ the eight counts give
\[
  B=\frac{(1.008)^{378514}(0.992)^{372847}}{64\cdot251}
     >110008.15,\qquad
  2+\frac{1000}{n}\ln(B/10^5)\ \geq\ 2.00000173 .
\]
Thus at this less stringent error limit, the same counts support a bound above 2 on the same $\overline S_n$. We inverted the single product with its own share of the error allowance. Other labelings can refer to different contrasts.

\hd{M13 continued, independent trials}{Why allowing memory matters}

\lead{A narrower model.} Suppose the trials are independent draws from a common distribution with fair independent settings. The target now has a fixed value $S$. We show that the impossibility for the eight counts on this particular table no longer holds. Let $h=(h_1,\ldots,h_8)$ be the eight NIST counts in M2, and let $P$ denote the one-trial law of the setting pair and agreement indicator. Consider the function that returns $2.00001$ at $h$ and $-4$ at every other table. To check coverage we need only bound the probability of $h$ for $S<2.00001$, since every contrast is at least $-4$.

\lead{Changing the probabilities of the eight outcomes.} Put $f=1+0.008d$ and $m=\E_P f$. For $S\le 2.00001$,
\[
   m=1+0.001(S-2)\le 1+10^{-8}.
\]
Define an auxiliary probability vector $Q_i=f_iP_i/m$ on the eight outcomes. The probabilities of the table under independent repetitions satisfy
\[
 \PP_P\{h\}=\PP_Q\{h\}\frac{m^n}{\prod_i f_i^{h_i}},
 \qquad
 \ln\prod_i f_i^{h_i}=378514\ln(1.008)+372847\ln(0.992)>21.292645 .
\]
Here $Q$ need not obey the physical constraints. The unrestricted multinomial probability of $h$ is largest at the empirical vector $h/n$. To see this, the difference between the maximum and any other log probability is $n$ times the relative entropy of $h/n$ with respect to the proposed vector.

\lead{An upper bound on the probability of this table.} All entries are positive. Applying the factorial bounds of Robbins~\cite{robbins} at the empirical vector gives
\[
 -\ln \PP_Q\{h\}\ \geq\
 \frac{\sum_i\ln h_i-\ln n+7\ln(2\pi)}{2}
   +\sum_i\frac{1}{12h_i+1}-\frac{1}{12n}>54.13777 .
\]
Since $n\ln m\le 0.5511021$, we obtain
\[
 -\ln \PP_P\{h\}\ >\ 54.13777+21.292645-0.5511021>74.8793>\ln H .
\]
For a target table specified in advance, the function therefore has coverage at least $1-1/H$ throughout this narrower model. In M3 the local model instead changes its responses as counts accumulate. The multinomial argument then no longer applies.

\lead{Numerical checks.} From the original detector sequence we reconstructed the cell frequencies and compared the two estimates of $\widehat S$ as exact fractions. We decoded the joint photon record, checked the factor inequalities by integer arithmetic and verified the probability bounds for independent trials (Data S1).

\begin{table}[!ht]
\caption{\small\textbf{The same Bell estimate can support different conclusions.}
Two stations each choose between settings 0 and 1 and return binary readings. A local model allows shared history but hides each current setting from the other station. Eight counts record agreement and disagreement for each setting pair. Seven counts pool trials of equal score across settings and distinguish, for example, two clicks from two silent detectors. The joint record preserves both sets of counts.}\label{tab:limits}
\medskip\centering\small
\renewcommand{\arraystretch}{1.24}
\begin{tabular*}{\linewidth}{@{\extracolsep{\fill}}lrr@{}}
\toprule
\multicolumn{3}{@{}l}{\textbf{A\quad Estimate and lower bound for NIST photons, set 5}}\\[3pt]
Record & Observed Bell statistic & Lower confidence bound\\
\midrule
Individual readings & 2.000831382 & 2.00007596\\
Eight counts & 2.000831382 & $\leq 2$ for every deterministic method\\
Joint record (30 bytes) & 2.000831382 & 2.00000022\\
\bottomrule
\end{tabular*}
\par\smallskip\raggedright
For each setting pair, subtract the fraction of disagreements from the fraction of agreements. Add the differences for $00,01,10$ and subtract the one for $11$. A lower confidence bound above 2 rules out locality. The entry $\leq 2$ limits every valid deterministic bound based on the eight counts. We bound the average of the trials' expected contrasts at error probability $1/H$, where $H=1.5\times10^{32}$. Settings are fair and independent. Given the past, neither station's outcome probabilities depend on the distant setting.
\par\medskip\centering
\begin{tabular*}{\linewidth}{@{\extracolsep{\fill}}lcc@{}}
\toprule
\multicolumn{3}{@{}l}{\textbf{B\quad Can these records rule out a local explanation?}}\\[3pt]
Record & NIST photons, set 5 & ETH circuits\\
\midrule
Trials & 55,110,210 & 1,048,576\\
False-positive limit & $1/H$ & $10^{-108}$\\
\midrule
Eight counts & \textbf{No} & \textbf{Yes}\\
 & $r$ $\leq 2.10\times10^{-5}$ & $p<3.64\times10^{-109}$\\[3pt]
Seven counts & \textbf{Yes} & \textbf{No}\\
 & $E>3.19\times10^{32}$ & $r$ $\leq 7.6\times10^{-8}$\\[3pt]
Joint record & \textbf{Yes} (30 bytes) & \textbf{Yes} (32 bytes)\\
 & $E>2H$ & $p<10^{-108}/2$\\
\bottomrule
\end{tabular*}
\par\smallskip\raggedright
\textbf{Yes} means a deterministic test can reject on this record at the stated limit $\alpha$. In B, a win requires disagreement at $01$ and agreement elsewhere in both experiments. The win test uses an upper bound $p$ on the local probability of at least as many wins. The score test uses an evidence product $E$ adjusted for score selection. Reject if $p\leq\alpha$ or $E\geq1/\alpha$ for the respective test. With both, give each test half the limit.\par
\textbf{No} rules out every valid deterministic rejection. The bound on $r$ limits the chance that a randomized test rejects if we hold this record fixed and repeat only the test's coin tosses. For ETH Zurich circuits we allow each setting pair conditional probability up to $(1+5.243\times10^{-6})^2/4$. The negative result for seven counts covers all 64 fixed relabelings of the settings and readings.
\end{table}

\hd{M14}{Which stellar oscillations could a later observer recover?}

\lead{Question.} An oscillating star can have several frequencies. We asked whether a search of later observations would pick out the strongest frequency in an earlier catalog. We compared the frequency returned by each search with the catalog entry only after the search had ended. For a second question we gave the search a narrow interval around the catalog entry in advance (M16). We used the same observations for the two questions.

\lead{Choosing the stars.} We used catalogs of rapidly pulsating hot subdwarf stars observed by the Transiting Exoplanet Survey Satellite (TESS). A sector number identifies an interval of observations of one region of the sky. The southern and northern surveys~\cite{south,north} supplied the first list. For each identifier in the TESS Input Catalog (TIC), we selected the frequency with the largest listed amplitude between 1500 and $24{,}500\,\mu\mathrm{Hz}$, breaking ties in table order. We used the earliest sector from 61 to 97 with a listed 20-second record. This gave 56 stars.

Before retrieving observations for the second sample we applied the same selection to a subsequent survey~\cite{extension}. We excluded every identifier on the earlier list and took the earliest available sector from 98 to 109. This gave 24 new stars. We recorded the comparisons before retrieving the corresponding measurements. Data S2 includes the dated plans. Both the catalogs and the measurements were public. The recovery rates apply to stars with known oscillations.

With uniformly spaced observations 120 seconds apart, two samples per cycle correspond to $10^6/240\,\mu\mathrm{Hz}$. Our primary samples comprised the 36 and 16 stars above that frequency. We retained the 20 and 8 stars at lower frequencies as controls. We kept each star in its group even if its strongest oscillation changed between the catalog observations and our search. Additional sectors from the same stars appear separately in Data S2.

\lead{Matching times.} We read the corrected brightness from aperture photometry from TESS light curves at both sampling rates~\cite{spoc,tessdata}. For a two-minute record with cadence number $c$, we required the short records numbered $6c$ to $6c+5$. All seven readings had to have finite brightness and time and a zero quality flag. Every method received exactly the same surviving intervals.

For each matched interval we used its two-minute time corrected to the solar system barycenter. The six short times were offsets of $-50,-30,-10,10,30,50$ seconds about this time. The offsets differed from the recorded short times by less than 0.006 seconds. We required at least 3000 intervals spanning at least 10 days, with time errors at most 0.1 seconds. All selected observations qualified. For TIC~26291471 we retained 10,742 intervals in sector 91. Its catalog frequency was $7186.374\,\mu\mathrm{Hz}$.

Data S2 identifies the source catalog entry and observing sector for each frequency in both samples.

\hd{M15}{What each stellar record preserves}

\lead{Two ways to store one value per interval.} TESS supplies a two-minute brightness measurement. We also calculated a separate arithmetic mean of the six short readings. The two can differ because TESS processes the measurements differently~\cite{spoc,cosmic}. Comparing each mean to that same mean with added ranks holds the input readings fixed.

\lead{Storage limit.} For $n$ matched intervals we allowed a 32-byte header, eight bytes per time and four bytes per interval for brightness. The original two-minute values occupy the entire brightness allowance without compression. We compressed them losslessly by grouping corresponding bytes of their floating-point representations before applying gzip. The saved space can hold partial rankings. The complete short record keeps six four-byte readings per interval and serves as a reference outside this budget.

\lead{Storing ranks.} Seven bits identify the positions of the faintest, brightest and second brightest readings among the six. Ties follow the order of observation. There are $6\cdot5\cdot4=120$ possible triples. We used seven bits per interval whenever the record fit the storage limit. Otherwise we used five bits for the positions of the faintest and brightest readings or three bits for the brightest alone. We used the same width throughout a star's record.

All 56 stars in the first sample used seven bits. In the new sample, one high-frequency star (TIC~1695999069) and one lower-frequency star used five bits. Another lower-frequency star used three bits. The remaining 21 stars used seven bits.

\lead{Estimating a brightness scale before writing.} Within each interval we took the five differences between successive short readings. We pooled these differences and divided their median absolute deviation about the median by $0.67448975\sqrt{2}$. We multiplied this estimate by the ratio of the two-minute and short-record medians when the ratio lay between $1/4$ and 4. We wrote the resulting scale once in the header.

\lead{Reconstructing brightness from ranks.} We assigned the six ranks the expected ordered values of six independent standard normal variables. For ranks that share a code we used the average of these scores. The reader multiplies the scores by the stored scale and adds them to the stored brightness. As a control, we randomly permuted the six deviations within each interval before adding them.

We verified that decoding recovers every two-minute value and time exactly. Any analysis of those matched values remains available, since a reader can ignore the ranks. The same property holds for the separate record that stores each arithmetic mean as a single-precision number and adds the ranks.

\lead{An alternative use of the space.} We also quantized each short reading to one of 32 levels. We centered the levels on the median with a step of $6/15.5$ times the median absolute deviation divided by 0.67448975, then clipped to the nearest end level. This uses five bits per short reading. It preserves no separate copy of the two-minute values. For TIC~26291471 the record sizes in bytes were 343,776 for the complete readings, 125,840 for the two-minute readings with ranks and 126,251 for the five-bit readings. The two smaller records both fitted the allowance of 128,936 bytes.

\hd{M15 continued}{What averaging removes}

\lead{Effect of one oscillation on the mean.} Consider a sinusoid with frequency $f$ in hertz. At the six offsets $d_j$ given in M14, the ratio of the average complex amplitude to the amplitude at the center is
\[
  D(f)=\frac{1}{6}\sum_{j=1}^6 \exp(2\pi i f d_j)
       =\frac{\sin(120\pi f)}{6\sin(20\pi f)} .
\]
The second expression follows by summing a geometric series. The first defines the ratio when the second has a removable singularity. For a period of 120 seconds the six terms sum to zero. A real sinusoid of this period contributes zero to every six-reading mean, whatever its phase. In a model with additive noise of the same law with and without that sinusoid, the means then have identical distributions. No test of the means can have power above its false-positive rate against that signal.

\lead{Other frequencies.} For a quantitative comparison, suppose all short readings have independent Gaussian noise of unit variance. Let $v_k$ be the six-dimensional difference of two specified mean signals in interval $k$. Projecting onto the constant vectors in each interval gives $Pv_k$ with $P=\mathbf 1\mathbf 1^{\mathsf T}/6$. The optimal powers at false-positive rate $\alpha$ from the full readings and the interval averages, respectively, are
\[
 \Phi\!\left(\Phi^{-1}(\alpha)+\sqrt{\sum_k\|v_k\|^2}\right)
 \quad\text{and}\quad
 \Phi\!\left(\Phi^{-1}(\alpha)+\sqrt{\sum_k\|Pv_k\|^2}\right),
\]
where $\Phi$ is the standard normal distribution function. In each case projection onto the unit vector in the direction of the mean difference gives a normal variable of unit variance. Its shift is the corresponding square root. The likelihood ratio is increasing in that variable. At zero shift the two laws coincide.

\lead{Checking the averaging prediction on TESS measurements.} We evaluated $D$ at each catalog frequency before the later search. We used the complete 20-second records that recovered the catalog oscillation in the original comparison with random sign changes (Table~\ref{tab:stars}). We subtracted the same trend (M16) from both series. At the frequency returned by the full search, we divided the complex Fourier coefficient of the arithmetic means by that of the short readings, normalizing each by its number of readings. We used no clipping for this calculation.

Across the 38 recoveries in the first sample, including the low-frequency controls, the median absolute difference between this complex ratio and $D$ was 0.041. Predicting an unchanged coefficient gave 0.572. The corresponding values for 15 recoveries in the new sample were 0.059 and 0.588. For every one of these recoveries, $D$ was closer to the measured ratio than an unchanged response of one. This check measures attenuation and phase, conditional on recovery. Other modes and noise influence which peak wins. The exact zero above concerns equally spaced readings within an arithmetic mean. It does not describe the separate two-minute product or a record with ranks.

\hd{M16}{Which peak passes the statistical test?}

\lead{Processing the series.} For each record we averaged the available brightness readings within each interval. We subtracted the centered running median of 31 such averages from all readings in the interval, reflecting the series at its ends. We limited the absolute deviations to eight times the median absolute deviation divided by 0.67448975. After subtracting the overall mean we divided the resulting series by its Euclidean norm. Let $z_j$ denote these values and $t_j$ the corresponding times in seconds relative to the first two-minute time.

\lead{Full search.} For a frequency $f$ in hertz let
\[
 P(f)=\left|\sum_j z_j\exp(-2\pi i f t_j)\right|^2,\qquad
 M=\max_{f\in G}P(f).
\]
Here $P(f)$ denotes Fourier power. The grid $G$ contains all integer multiples of $1/(10\cdot2^{20})$ Hz between 1500 and $24{,}500\,\mu\mathrm{Hz}$. The irregular observation times enter the sum for every record, including the two-minute record. We searched the entire band for each star. The search returned the frequency at the maximum even when the peak failed the test. We used a fast Fourier calculation for the irregular times and checked the peak by direct summation in double precision.

\lead{Reference for the planned search.} We grouped intervals into 30-minute segments by their center times. In each draw we multiplied every value in a segment by the same random sign, independently across segments. We used the same signs for all records of a given star. For $B$ draws with maxima $M_b$, we reported the fraction
\[
 q=\frac{1+\sum_{b=1}^{B}\mathbf 1\{M_b\ge M\}}{B+1}.
\]
With $B=999$, $q\le0.01$ requires the observed peak to exceed the tenth largest randomized maximum. For TIC~26291471, one randomized maximum equaled or exceeded the full peak, compared with 371 for the two-minute record with ranks and five for the five-bit record.

These fractions measure how often randomized peaks rival the observed peak. Centering forces the full series to sum to zero. Reversing the sign of one segment can change that sum. For the centered series to have an invariant distribution, each segment would have to sum to zero almost surely. We therefore interpret the cutoff as a nominal reference. Below we test a symmetry that preserves the structure of the decoded readings.

\lead{Search near a known frequency.} We also searched within $2\,\mu\mathrm{Hz}$ of the catalog value at steps of $0.1\,\mu\mathrm{Hz}$. We recomputed all maxima in this window with 9999 random sign patterns. The window asks about a specified oscillation. The full search allows the highest peak anywhere in the band.

\hd{M16 continued}{A test based on the time order of the readings}

\lead{What can be reversed?} A row contains either one two-minute brightness value or the six short readings for that interval. Hold the observation times fixed. Within each 30-minute segment, either keep the rows in order or reverse them. In either case keep the readings inside a row in their original order. Thus the test preserves every combination of ranks. A reversal changes which readings belong to which times.

\lead{Null hypothesis.} Conditional on the matched times, assume that the joint distribution of the decoded rows is invariant under reversal in any subset of segments. Independent segments with a time-reversible sequence of rows in each segment satisfy this assumption. For a segment with gaps, reversal acts on the observed rows. The assumption permits dependence within a row and within a segment. It concerns the decoded observations. The choice of rank width can depend on the compressed length, which itself can depend on order. Symmetry of the detector noise alone would not ensure the required invariance.

\lead{Removing the local mean.} Within each 30-minute segment we subtracted the mean of its readings. We clipped the residuals symmetrically at eight times the median of their absolute values over the whole record, divided by 0.67448975. We divided the resulting series by its Euclidean norm. Reversing the rows before or after this processing gives the same series. The frequency grid and definition of the maximum were unchanged.

\lead{Validity.} We chose independently for each segment whether to reverse its rows, with equal probabilities. We use $p$ for the fraction of peaks at least as high as the observed peak, including the original search. Under the stated null, conditional on the set of all transformed records, the observed record is uniform on that set. Each random transformation draws uniformly from the same set, independently of the observed record. This holds even with tied rows because the number of transformations giving each record is the same. The resulting maxima are exchangeable. Including the observation and counting ties against rejection gives $\Pr\{p\le\alpha\}\le\alpha$ for one specified star, record and search~\cite{signflip}.

\lead{TIC~26291471.} We developed the reversal test after inspecting the planned search. With 999 draws over the full band, the $p$ values for the complete readings, the record with ranks and the five-bit record were 0.009, 0.355 and 0.017, respectively. With 9999 draws in the catalog window they were 0.0051, 0.0234 and 0.0103. Some values were near 0.01. We repeated all six comparisons with 99,999 new draws, using the same random choices across records and searches. Figure~\ref{fig:stars}B gives these results. In the full band, 644, 34,566 and 1226 draws reached the observed maxima. In the window, 509, 2310 and 987 did. The five-bit result for the window moved from just above 0.01 to just below it. The comparison for this star illustrates the two tests after selection. The single-star error bound does not cover selecting a star after comparing recoveries.

\hd{M17}{Which stars did the records recover?}

We counted a recovery when the planned search gave $q\le0.01$ and its highest peak lay within $2\,\mu\mathrm{Hz}$ of the reference. Each star contributes once per record type. The reference applies to one star at a time. Table~\ref{tab:stars} gives recovery counts among known stars.

\begin{table}[!ht]
\caption{\small\textbf{Timing within two minutes improves recovery in the planned search.}
Fractions count recoveries among the same stars in each column. The TESS satellite samples share no stars. High and low refer to catalog periods under and over four minutes. The strongest peak from 1500 to $24{,}500\,\mu\mathrm{Hz}$ must lie within $2\,\mu\mathrm{Hz}$ of the catalog value and pass a nominal 1\% cutoff per star. We centered each whole series and set cutoffs from 999 draws that randomly flipped the sign of each half-hour segment.
TESS supplies two-minute values. We separately average six 20-second readings. Ranks locate the brightest, faintest and second brightest readings. In the new sample, space allowed only the brightest and faintest for two stars and the brightest alone for one. Shuffling permutes the inferred brightness deviations within each interval. Five bits round each short reading to one of 32 levels.}\label{tab:stars}
\smallskip\centering\footnotesize
\renewcommand{\arraystretch}{1.11}
\begin{tabular*}{\linewidth}{@{\extracolsep{\fill}}lrrrr@{}}
\toprule
&\multicolumn{2}{c}{First sample}&\multicolumn{2}{c}{New sample}\\[2pt]
\cline{2-3}\cline{4-5}\noalign{\vskip 3pt}
Record & High freq. & Low freq. & High freq. & Low freq.\\
\midrule
TESS 2 min & 3/36 & 6/20 & 0/16 & 0/8\\
TESS 2 min + ranks & 21/36 & 17/20 & 11/16 & 4/8\\
TESS 2 min + shuffled ranks & 1/36 & 15/20 & 0/16 & 4/8\\
Full 20 s & 21/36 & 17/20 & 11/16 & 4/8\\
5 bits per 20 s & 21/36 & 17/20 & 11/16 & 4/8\\
Mean of six & 5/36 & 7/20 & 1/16 & 0/8\\
Mean of six + ranks & 20/36 & 17/20 & 10/16 & 4/8\\
\bottomrule
\end{tabular*}
\end{table}

\lead{Paired comparisons.} In each high-frequency sample we compared two-minute readings plus ranks with each of two records, the original two-minute readings and the six-reading mean. The plan required a gain in both comparisons with two-sided exact paired $p<0.025$ in each. We assumed independent, equally likely directions among discordant pairs under equality. In the first sample, ranks gained 19 recoveries and lost one against the original readings, and gained 17 and lost one against the means. The respective $p$ values were 0.000040 and 0.000145. In the new sample they gained 11 and 10 with no losses, giving 0.000977 and 0.001953. These comparisons across stars use a different null from the test within a star in M16.

\lead{Different stars recovered.} We chose the star in Fig.~\ref{fig:stars}A after comparing recovery lists in the planned search. For TIC~26291471 the complete record and the one with ranks selected the same grid point, at $7186.508\,\mu\mathrm{Hz}$ to three decimals. Of these two, only the complete record passed the full search. With 9999 random sign patterns the reference fraction for the full readings was 0.0014, compared with 0.3627 for the record with ranks. The same decisions held with 10-minute and two-hour segments. For TIC~322009509 the full record instead selected a different peak and missed the catalog frequency. The ranks recovered it. All 11 high-frequency recoveries in the new sample coincided.

\lead{Independent checks.} We reconstructed the planned search for TIC~26291471 from its recorded measurements (Data S2). Repeating the planned searches on another graphics processor reproduced all peak frequencies and decisions. For TIC~6116091 one additional random maximum reached the observed value, changing $q$ from 0.801 to 0.802.

\hd{M17 continued}{Do the gains persist when we reverse the order of the rows?}

\lead{Follow-up across both samples.} We repeated all seven searches on 80 stars with the centering and clipping of the reversal test. Keeping the original sign changes gave fractions of 0.002, 0.349 and 0.006 for complete readings, ranks and five bits on TIC~26291471. Flipping signs can still produce impossible ranks. Seven bits distinguish the second brightest reading but pool the second faintest with two others.

\begin{table}[!ht]
\caption{\small\textbf{The gain from ranks persists when the follow-up reverses time order.}
Each entry counts known oscillations recovered out of the stars searched in that column. The two TESS satellite samples share no stars. High and low refer to catalog periods under and over four minutes. The strongest peak from 1500 to $24{,}500\,\mu\mathrm{Hz}$ must lie within $2\,\mu\mathrm{Hz}$ of the catalog value and pass a nominal 1\% cutoff per star.
Here we subtract each half-hour mean instead of the full-series mean. For each cutoff, 999 draws randomly flip the sign of whole half-hours or reverse the order of two-minute rows within them. Reversals keep the times and the order inside each row fixed.
The satellite supplies the two-minute value. The separate mean uses six 20-second readings. Ranks locate the brightest, faintest and second brightest readings. In the new sample, space allowed only the brightest and faintest for two stars and the brightest alone for one. Shuffling reassigns their inferred deviations within each interval. Five bits round each short reading to one of 32 levels.}\label{tab:order}
\smallskip\centering\footnotesize
\renewcommand{\arraystretch}{1.055}
\begin{tabular*}{\linewidth}{@{\extracolsep{\fill}}llrrrr@{}}
\toprule
&&\multicolumn{2}{c}{First sample}&\multicolumn{2}{c}{New sample}\\[2pt]
\cline{3-4}\cline{5-6}\noalign{\vskip 3pt}
Record & Cutoff from & High freq. & Low freq. & High freq. & Low freq.\\
\midrule
TESS 2 min & Sign changes & 4/36 & 7/20 & 1/16 & 0/8\\
 & Reversals & 4/36 & 7/20 & 1/16 & 0/8\\
\midrule
TESS 2 min + ranks & Sign changes & 20/36 & 17/20 & 11/16 & 4/8\\
 & Reversals & 20/36 & 16/20 & 11/16 & 4/8\\
\midrule
TESS 2 min + shuffled ranks & Sign changes & 1/36 & 15/20 & 0/16 & 4/8\\
 & Reversals & 1/36 & 15/20 & 0/16 & 4/8\\
\midrule
Full 20 s & Sign changes & 20/36 & 17/20 & 11/16 & 4/8\\
 & Reversals & 19/36 & 17/20 & 11/16 & 4/8\\
\midrule
5 bits per 20 s & Sign changes & 20/36 & 17/20 & 11/16 & 4/8\\
 & Reversals & 18/36 & 17/20 & 11/16 & 4/8\\
\midrule
Mean of six & Sign changes & 5/36 & 8/20 & 1/16 & 0/8\\
 & Reversals & 5/36 & 8/20 & 1/16 & 0/8\\
\midrule
Mean of six + ranks & Sign changes & 19/36 & 17/20 & 10/16 & 4/8\\
 & Reversals & 19/36 & 17/20 & 10/16 & 4/8\\
\bottomrule
\end{tabular*}
\end{table}

\lead{Effect of reversing rows.} Under the reversal test, adding ranks to the two-minute record increased high-frequency recovery from 4 to 20 of 36 and from 1 to 11 of 16. Full readings recovered 19 and 11. The rank and full records shared 18 recoveries in the first sample. The full record recovered TIC~26291471, which the record with ranks missed. For TIC~322009509 and TIC~335635628 the reverse held. In the new sample the rank and full records recovered the same 11 stars (Fig.~\ref{fig:stars}C). Among the lower-frequency controls the two records differed only for TIC~441725813, which the full readings recovered.

\lead{Reconstruction.} Data S2 gives the analysis plans, both transformations and three series for independent checks. The larger randomization study in Fig.~\ref{fig:stars}A uses the thousandth largest randomized maximum in the full band as its threshold.

\hd{S1}{What a surviving record can tell us}
Preprocessing can restrict later statistical inference~\cite{blocker,dyck}. For a completed experiment, we can ask which rejections of a given test survive in the record. This requires comparing decisions on individual inputs. Section G1 compares power across repetitions.

Fix the measurement design and the information available to the reader. Suppose both the original record and the stored report take values in finite sets.

\lead{Exact reading.} Let $W(y\mid r)$ be the probability of producing report $y$ from record $r$. A requested answer $f(r)$ can be recovered without error on every input precisely when $W(y\mid r)W(y\mid r')>0$ implies $f(r)=f(r')$. If the condition fails, one report would require the reader to give two different answers with certainty. If it holds, the reader can give the unique answer for that report. The same proof applies to a vector of questions. Suppose the writer still has the original record and both parties know the fields stored literally. For each value of those fields, count the distinct answer vectors compatible with that value. If the largest count is $m$, a fixed-length supplement needs $\lceil\log_2 m\rceil$ bits. The writer attains this minimum by indexing the compatible answers. All readers must have the same access to lengths, public codebooks and side information.

\lead{Preserving affirmative decisions.} The classical comparison of experiments concerns the risks attainable from different observations~\cite{blackwell}. Here we fix a family $\LL$ of null distributions and a test of size at most $\alpha$ for this family. We require the reader to preserve every rejection on every record. Let $R$ be the complete data, $Y$ the report and $D$ the rejection set of the complete-data test. Put
\[
  U(D)=\{y:\ W(y\mid r)>0\text{ for some }r\in D\}.
\]
A level-$\alpha$ reader retaining every rejection exists if and only if
\[
 \sup_{Q\in\LL}\PP_{Q,W}\{Y\in U(D)\}\le\alpha .
\]
Necessity follows because the reader must reject with certainty throughout $U(D)$. Sufficiency follows by rejecting precisely there. The reader may then reject on some records outside $D$. Requiring the decisions to agree in both directions also requires that no such record can produce a report in $U(D)$. Bounds on individual reports need not control a union of reports. Conversely, one report of null probability greater than $\alpha$ in this union rules out every reader of the required kind.

\lead{Preserving lower limits.} More generally, suppose $l(r)$ is a lower confidence bound for a parameter $\theta_Q$ under laws $Q$ in a specified model. The target may be a function $\theta_Q(r)$ of the history, as in M13. To retain at least this large a lower limit on every input, the smallest possible reported value at $y$ is
\[
  l^*(y)=\max_{r:W(y\mid r)>0} l(r).
\]
Ignore unreachable reports. Any reader meeting the requirement must return at least $l^*(y)$, and this value suffices. Hence a reader meeting this requirement with coverage at least $1-\alpha$ for every $Q$ exists if and only if $\sup_Q\PP_{Q,W}\{l^*(Y)>\theta_Q(R)\}\le\alpha$. Neither argument requires an ordering of the reports.

\hd{S1 continued}{Performance over repetitions}
\lead{Two totals from paired measurements.} Consider a mathematical example with 25 independent, identically distributed binary pairs $(A,B)$. Ten pairs are both positive, ten both negative and five positive only for $A$. The totals $(15,10)$ give both sample proportions and their difference exactly. Test $\PP(A=1)\le\PP(B=1)$ at one-sided level $0.05$. Given the number of discordant pairs, their directions are independent and the conditional probability of an $A$-only outcome is at most $1/2$ under the null. The exact conditional binomial test rejects because all five favor $A$ and $2^{-5}=0.03125$.

One null law assigns probability $1/2$ to each of $(1,0)$ and $(0,1)$. It gives the same two totals probability $\binom{25}{15}2^{-25}>0.097$. Thus no valid deterministic test of those totals can reject on this observation at $0.05$.

\lead{Testing.} Let $\LL$ denote a null family and $P$ a fixed alternative. Write $PW$ for the distribution of the report under $P$ and $LW$ for its distribution under $L\in\LL$. A randomized test $\phi$ assigns each report a rejection probability in $[0,1]$. At size $\alpha$ it must satisfy $\sup_{L\in\LL}\E_{LW}\phi\leq\alpha$. If $PW=LW$ for some $L\in\LL$, its power is at most $\alpha$, attainable by ignoring the report. The matching null can vary with $P$. Equality here concerns the distribution of all reports. The probabilities of specific records producing one report can still differ.

For a finite alphabet and compact convex $\LL$, the largest possible difference between power and worst null rejection probability, with the size free to vary, equals
\[
  \max_{0\leq\phi\leq1}\ \min_{L\in\LL} (PW-LW)\phi
  =\min_{L\in\LL}\TV(PW,LW).
\]
Here $\TV(p,q)=\frac12\sum_j|p_j-q_j|$. The equality follows from the finite-dimensional minimax theorem and maximizing coordinate by coordinate. A positive distance gives a separating statistic. Independent repetitions of a fixed alternative can distinguish it consistently by thresholding averages. The null may even vary with the past if the same expectation bound holds conditionally. The power at a given sample size requires a separate calculation.

\lead{Scope.} Section S2 establishes exact power curves and order sufficiency for isotropic CHSH games. Sections S3 to S9 prove finite-sample and asymptotic alphabet lower bounds for a single recorder serving all nonlocal quantum sources. Sections S10 to S12 treat a single known quantum source, sections S13 to S15 treat paired comparisons with ties, and sections S16 to S18 identify the optimal binary Bell rule and its first loss of power.

\hd{S2}{Power curves, message order and sufficient counts}
Let $a,b\in\{0,1\}$ be the settings at the two stations and $X,Y\in\{-1,+1\}$ the corresponding outcomes. Call each setting pair $e=(a,b)$ an edge. A CHSH game specifies a vector $s$ of four signs $s_e=s_{ab}$ whose product is $-1$. A win occurs if $XY=s_{ab}$. With fair fresh settings and local memory the conditional win probability is at most $q=3/4$. For an isotropic alternative, draw fresh fair settings and assign each sign pair probability $p/2$ if it wins and $(1-p)/2$ otherwise, independently over trials. Take $3/4<p<1$. This model is quantum for $p\le(2+\sqrt 2)/4$ by mixing the optimal qubit implementation with white noise. The corresponding isotropic model at $q$ is local. It chooses the single losing setting pair uniformly and applies a shared fair flip.

\lead{All sizes.} The likelihood ratio of the two complete records is
$(p/q)^K((1-p)/(1-q))^{n-K}$, strictly increasing in the total wins $K$. Write $B_u\sim{\rm Bin}(n,u)$. Choose $j$ so that $\Pr(B_q>j)\le\alpha\le\Pr(B_q\ge j)$ and let
$\gamma=(\alpha-\Pr(B_q>j))/\Pr(B_q=j)$. The largest possible power against this alternative is
\[
       \Pr(B_p>j)+\gamma\Pr(B_p=j).
\]
The Neyman--Pearson lemma gives the upper bound against the local witness. The same test has size at most $\alpha$ against every allowed local strategy by binomial domination. At each step a fresh uniform variable couples the actual win to a Bernoulli variable of probability $q$ above it. Reversing this coupling gives the corresponding minimax result against conditional win probabilities at least $p$. A record containing the total win count $K$ attains the complete power curve.

\lead{Necessity for all sizes.} At each level $\alpha=\Pr(B_q\ge k)$ the unique complete-data optimizer rejects exactly for $K\ge k$. All records have positive probability under the local witness. Any randomized compression attaining the same power must keep the supports of records on opposite sides disjoint. Varying $k$ forces identification of $K$. Thus there are exactly $n+1$ required messages. With all eight orientations available for separate use the vector of their counts must be recoverable.

For each edge $e$, let $v_e$ be the sum of the products $XY$ on its trials. The win count for orientation $s$ is $(n+s^\mathrm{T}v)/2$, and the orientations span the four coordinates. The attainable vectors have $\|v\|_1\le n$ and $\|v\|_1\equiv n\bmod 2$. Place $|v_e|$ signs at each edge and add cancelling pairs. Their ordinary generating function and number are
\[
 \left(\frac{1+z}{1-z}\right)^4\frac1{1-z^2}=\frac{(1+z)^3}{(1-z)^5},\qquad
 M_n=\sum_{i=0}^3\binom{3}{i}\binom{n+4-i}{4}
\]
with a zero coefficient for $i>n$. At $n=245$ this gives 1,220,769,096 messages or 31 bits instead of 8 for one orientation. A fixed per-trial channel needs eight different symbols $(a,b,XY)$ for all orientations, by fixing all other trials. Each test uses the orientation and error limit fixed before observing the data.

\hd{S3}{Five symbols can detect, but sixteen can be necessary}
\lead{Theorem 1.} Take the binary, fair, independent $2\times2$ setting design. The null permits arbitrary local memory. Draw a new report independently from the same finite channel $W$ at each trial. The reader knows the alternative, number of trials $n$ and level $\alpha$, and may randomize. Let $V$ and $V_W$ be the best powers with complete or reported data under the same composite size constraint.

For any fixed $0<\alpha<1$, equality for every $n$ and every independent, identically distributed nonlocal quantum alternative requires the report to identify the full trial $(i,j,X,Y)$ with zero error. Thus the minimum is 16 symbols. Moreover, whenever two full trial symbols share a possible report, there exists a single nonlocal quantum alternative $P$ and a sequence $\alpha_n\downarrow0$ for which $V(n,\alpha_n,P)\to1$ and $V_W(n,\alpha_n,P)\to0$. This second conclusion varies the testing standard. The fixed-$\alpha$ conclusion concerns exact equality and need not entail a large absolute gap as $n$ grows.

\lead{A local law with a separating score.} Use $i,j\in\{0,1\}$, $X,Y\in\{-1,1\}$ and $s_{ij}=(-1)^{ij}$. For a small number $b$ take a base law $R$ with conditional means $\mu_i=\E_R[X\mid i]$, $\nu_j=\E_R[Y\mid j]$ and products $r_{ij}=\E_R[XY\mid i,j]$. Define these moments and the score $g$ on full symbols by
\[
  \mu=(0,b/2),\qquad \nu=(-b,b),\qquad r_{ij}=s_{ij}/2,\qquad
  g=s_{ij}XY-\tfrac12+b\,\mathbf 1\{i=0\}(-1)^jX .
\]
Here and below use the ordinary fair input mass $1/4$. The CHSH inequality and no signaling give $\E_L g\le0$ for every local $L$. Under $R$ the conditional expectation of $g$ vanishes separately at every edge. Moreover
\[
    \E_R[Xg\mid i,j]=(0,-5b/4)_i,\qquad
    \E_R[Yg\mid i,j]=(b,-b)_j .
\]
Consequently $P_\tau=R(1+\tau g)$ stays normalized at every edge and obeys no signaling. It violates the local inequality since $\E_{P_\tau}g=\tau\E_Rg^2>0$ for small positive $\tau$.

At $b=0$, $R$ is the equal mixture of the eight deterministic assignments that saturate the CHSH facet. For small $b$ it stays in its relative interior. It is also interior to the quantum set relative to no signaling. Indeed the unbiased correlation $s/2$ is a strict mixture of the quantum point $s/\sqrt{2}$ and white noise. The latter is interior to the local set. Hence $P_\tau$ remains quantum for small $b,\tau$. These points have full support.

If the merged symbols differ in setting pair or product, choose an odd sign orientation at $b=0$ giving different $g$ values. Otherwise they have opposite individual signs on the same edge. Relabel the settings to put that edge in row zero and take $b\ne0$. Thus $g$ separates any prescribed pair. The perturbation of a marginal is essential for the last eight pairs.

\hd{S4}{What is lost at a fixed false-positive rate}
\lead{Proof of Theorem 1, continued.} Write $h(Z)=\E_R[g\mid Z]$ for the conditional mean given the report. The chosen symbols both have positive probability and share a report, so $\E_R h^2<\E_Rg^2$. The alternative report law is $(RW)(1+\tau h)$. Take $G=\max|g|$ and $c_\alpha=G\sqrt{2\log(1/\alpha)}$. The complete test rejects when the sum of $n$ scores exceeds $c_\alpha\sqrt{n}$. The conditional mean under any local null is nonpositive. Conditional Hoeffding bounds its size by $\alpha$ even with memory. Its miss probability under $P_\tau$ is at most
\[
 \exp(\tau c_\alpha\sqrt n)\big(\E_R[(1+\tau g)\exp(-\tau g)]\big)^n
\]
by the exponential Markov inequality. The optimal miss exponent is $-\log(1-V)/n$. Its lower limit as $n\to\infty$ is at least $F(\tau)=-\log\E_R[(1+\tau g)\exp(-\tau g)]$.

For every archive test of size at most $\alpha$, its probability of acceptance under the independent local law $(RW)^n$ is at least $1-\alpha$. Under this law the normalized log likelihood ratio of $(RW)^n$ to $(P_\tau W)^n$ converges in probability to
\[
      H(\tau)=D(RW\Vert P_\tau W)=-\E_R\log(1+\tau h).
\]
Intersect acceptance with the event on which the log ratio is at most $n(H(\tau)+\epsilon)$. Under the alternative the resulting probability is at least $(1-\alpha-o(1))\exp[-n(H(\tau)+\epsilon)]$, uniformly over tests. The upper limit of $-\log(1-V_W)/n$ as $n\to\infty$ is therefore at most $H(\tau)$.

At zero both functions and their first derivatives vanish. Their second derivatives are respectively $\E_R g^2$ and $\E_R h^2$. Choose a fixed small $\tau>0$ with $F(\tau)>H(\tau)$. Then $V>V_W$ for all sufficiently large $n$. Disjoint report supports suffice by decoding. This proves the statement for fixed $\alpha$.

\lead{When the level can decrease.} Strict convexity of $u\log u$ gives
\[
   D(P_\tau W\Vert RW)<D(P_\tau\Vert R).
\]
Take $c$ strictly between them. The product $\prod_{i=1}^n(1+\tau g_i)$ has null expectation at most one by successive conditioning \cite{pbr}. Rejecting above $\exp(nc)$ has size at most $\alpha_n=\exp(-nc)$ and power tending to one by the law of large numbers. Pick $c'$ between the archived divergence and $c$. The power of any archive reader is bounded by the probability under the alternative that the archive log likelihood ratio against $RW$ exceeds $nc'$, plus $\exp[-n(c-c')]$. Both terms vanish. This proof specializes likelihood-ratio methods for local realism to the pair-dependent alternatives in S3.

\hd{S5}{Quantitative checks of the gap between five and sixteen}
\lead{Checking all pairs.} We examined all 120 unordered pairs of distinct trial symbols. We used $b=1/16$ for the eight pairs agreeing in edge and product, and $b=0$ otherwise. In each case we expressed $R$ as a mixture of the eight local saturators. The smallest weight was $13/128$. We verified the conditional means and strict score separation by rational arithmetic (Data S1).

For an additional quantum check set $\tau=1/32$. The largest sum of absolute changes in the eight moment coordinates relative to the unbiased $s/2$ point is $997/4096<1-1/\sqrt2$. Each signed unit coordinate vector is local, obtained by imposing just one mean or one correlation and choosing the remaining signs fairly. The unbiased point uses weight $1/\sqrt2$ on the optimal quantum point and the rest on white noise. The change fits inside the remaining local cross-polytope. This finite check confirms a quantum alternative for each merger. The exponent argument itself chooses $\tau$ small enough for the given reporting probabilities.

\lead{A finite-sample example.} Consider the five-symbol code that preserves population detectability. Keep the setting pair on agreement, and otherwise store one common symbol. This distinguishes every nonlocal quantum behavior in the population. In the symmetric model of S2, three of the four agreement labels are equally likely under both laws. We can therefore compute the likelihood ratio using three frequencies.
\begin{center}
\begin{minipage}{\linewidth}\small
\raggedright\textbf{What the five labels record in one Bell trial.} If the two readings agree, keep the setting pair. Use one label for all disagreements. With four equally likely pairs, a win requires agreement at $00,01,10$ and disagreement at $11$. The first probability sums three agreement labels. The other two give one label each. The signal wins with probability $p$ at each setting, the local comparison with $3/4$.\par\smallskip
\centering
\begin{tabular}{lccc}
\toprule
Law & Agree at $00,01,10$ & Agree at $11$ & Disagree anywhere\\
\midrule
Signal & $3p/4$ & $(1-p)/4$ & $(3-2p)/4$\\
Local comparison & $9/16$ & $1/16$ & $3/8$\\
\bottomrule
\end{tabular}
\end{minipage}
\end{center}
Enumerate all multinomial counts for $n=245$ and sort them by the exact likelihood ratio. At the final tie allow fractional rejection. This gives an upper bound on power against the composite null, since the reader must control size for this witness in particular.
\begin{center}
\begin{minipage}{\linewidth}\small
\raggedright\textbf{Power lost by pooling all disagreements in 245 independent Bell trials.} The full record keeps the two settings and both readings. Five labels keep the settings only on agreement. Agreement wins at three setting pairs and disagreement at the fourth. All pairs are equally likely. The source wins with probability 0.7875 at each pair. Power is the chance of ruling out local responses based only on shared history and each station's own setting. Subtract the five-label ceiling from full power before rounding.\par\smallskip
\centering
\begin{tabular}{crrr}
\toprule
False-positive limit & Full power & Five-label ceiling & Loss bound (percentage points)\\
\midrule
0.001&0.04017&0.01596&2.42\\
0.010&0.16651&0.08487&8.16\\
0.050&0.39299&0.24682&14.62\\
0.100&0.54002&0.37549&16.45\\
0.500&0.91992&0.83575&8.42\\
\bottomrule
\end{tabular}
\end{minipage}
\end{center}
Data S1 gives the values before rounding. The bound uses the specified five-symbol code, the planning alternative and the actual sample length. It holds for every observed win count. Eight symbols suffice for all isotropic CHSH orientations by S2. Theorem 1 concerns one reporting rule for all alternatives. Theorem 3 in S10 allows a separate choice for each source.

\hd{S6}{The transition from one trial to two}
\lead{Theorem 2.} In the setting of S3, a single trial requires and admits eight report symbols to retain optimal power at any fixed $0<\alpha<1$ for every nonlocal quantum alternative. At two trials and $\alpha=3/4$, sixteen symbols are already necessary even if only the first trial is compressed. This level allows a short exact example. Theorem 1 covers conventional levels without fixing the length.

\lead{One trial.} For a fixed orientation let $U$ be the isotropic local law at win probability $q=3/4$, and $J$ the perfect no-signaling law. Since $U$ assigns $q$ times the mass of $J$ to each winning cell, any size-$t$ test has $J$-power at most $\min(t/q,1)$. Write a nonlocal $P$ as $(1-\rho)L+\rho J$ with $L$ on the corresponding local facet, by \cite{bier}. Hence one-trial optimal power is
\[
        v(t)=(1-\rho)t+\rho\min(t/q,1).
\]
Reject first on wins, randomizing as necessary. This attains the bound. The eight values of (edge, product) recover every orientation. To see the lower bound for a single fixed size, take isotropic alternatives with $3/4<p<1$ below the quantum maximum. Relative to $U$, every winning cell has strictly greater likelihood ratio than any losing cell. For $t\le q$ optimality forces zero rejection on every loss. For $t\ge q$ it forces rejection on every win. In addition every saturation strategy must have rejection probability $t$, since $U$ gives each positive mixture weight.

\lead{Single-size qualification.} For $t<q$ the last requirement fixes rejection probabilities on all winning cells. Indeed, the incidence matrix of the eight deterministic saturators restricted to the eight winning cells has determinant of absolute value three (Data S1). For $t>q$ each losing cell belongs to exactly one saturator, so the probabilities there are also fixed. Take one raw row for each of the eight (edge, product) pairs. In a matrix with eight orientation columns put the required probability of rejection if $t\le q$ and of acceptance otherwise. The positive entries occupy 32 positions. Each report contributes a nonnegative outer product, hence a rectangle inside this support. If a rectangle touches $k$ rows, their edges must be different and they fix $k$ signs of the orientation. For $k=1,2,3,4$ at most $4,2,1,1$ columns remain, respectively. A rectangle covers at most four positions. Eight reports are necessary. At a single level this argument permits partially overlapping message laws.

\lead{Two trials.} Write $a,b$ for the two settings and $x,y$ for the outcome bits, with $X=(-1)^x$ and $Y=(-1)^y$. Here $j=8a+4b+2x+y$ indexes the entire cell. Let $D$ always output $x=y=0$ and take $P$ to be an equal mixture of $D$ and the isotropic quantum law at $p=17/20$. Draw from $P$ independently on both trials. Its win probability is $4/5$, so $\rho=1/5$. For any test let $\phi_j$ denote its second-trial test conditional on the first raw cell, integrating independent reader and writer randomness. Let $u_j$ be its maximum conditional rejection probability among local laws. A local strategy may choose a second strategy after seeing the first history. Hence size at most $q$ is exactly the constraint $\E_L u\le q$ for every first-trial local law $L$. Consequently full optimal power is
\[
          \max_{0\le u\le1,\;\sup_L\E_L u\le q}\ \sum_j P_j v(u_j).
\]
The bound follows by conditioning. It is attained by choosing a one-trial optimizer for each history.

\hd{S7}{A two-trial witness for every randomized merger}
\lead{Attainment.} Use the one-trial test of S6 on the second trial at the indicated level.
\begin{center}
\begin{minipage}{\linewidth}\small
\raggedright\textbf{How the first trial sets the second cutoff in a two-trial Bell test.} On each trial the two stations choose their settings independently by fresh fair coin tosses. A local station can use past data and its own current setting. Look up the first settings (row) and the two binary readings (column). Divide the entry $4u^*$ by four to obtain the allowed false-positive probability on the second trial. A zero means never reject and a four means always reject. The probability of wrongly rejecting a local model over both trials is at most $3/4$.\par\smallskip
\centering
\begin{tabular}{crrrr}
\toprule
First settings & First readings $00$ & $01$ & $10$ & $11$\\
\midrule
00&3&1&1&4\\
01&3&2&0&4\\
10&3&0&2&4\\
11&3&4&4&0\\
\bottomrule
\end{tabular}
\end{minipage}
\end{center}
Averaging over the four equally likely settings for each deterministic strategy gives size at most $3/4$, with equality on each of the eight saturators. Substitution gives $\sum_j P_j v(u^*_j)=261/320$.

\lead{A local comparison with memory.} Since $P=J/5+3U/10+D/2$, define a measure of mass $41/50$ by
\[
  d=D/2+8U/25,\qquad
  M_{jk}=(d_j-P_j/2)U_k+(P_j/2)D_k.
\]
Both coefficients are nonnegative in every cell. Dividing by the total mass gives a local process. The first draw is a mixture of local laws and the second uses a mixture conditional on the first. For $\lambda_j=d_j-4P_j/5$ one has
\[
          P_jP_k-M_{jk}=P_j J_k/5-\lambda_j U_k .
\]
Put $H=\{3,7,11,13,14\}$. In units of $1/400$, $\lambda_j$ equals $-5$ on $H$, $5$ at $0,4,8$, $11$ at 12 and $1$ elsewhere. Summing the positive parts on the right gives $321/1600$. Thus the power of any size-$3/4$ test is at most $(41/50)(3/4)+321/1600=261/320$. Two independent calculations give the same bound (Data S1).

\lead{Why any overlap matters.} For each of the eight losing second cells $k$ the difference is $-\lambda_j/32$. It is strictly positive on $H$, strictly negative elsewhere, with absolute value at least $1/12800$. Write $r_j$ for rejection probability averaged over these eight equally weighted second cells given row $j$. A test falls short of optimal power by at least
\[
      \frac{1}{1600}\left\{\sum_{j\in H}(1-r_j)+\sum_{i\notin H}r_i\right\}.
\]
Given any distinct pair of first cells, relabel settings and local outcomes so one becomes $0011$ and the other lies outside $H$. For each unused setting occurring in the second cell, choose its outcome label to be zero. The laws stay physical under these changes. Overlap of first-message laws forces a positive deficit, since each $r_j$ averages the same function of the message. This proves necessity even if the second raw record remains available in full.

\hd{S8}{A finite bound for all smaller alphabets}
\lead{Corollary.} With $M\le16$ symbols and two trials, some independent nonlocal quantum alternative has power loss at least $3(16-M)/25600$ at size $3/4$. The bound allows the reader to see the second trial in full.

For any output symbol $z$ of the first channel, let $a_z$ and $b_z$ be the sums of $W(z\mid j)$ over $j\in H$ and $j\notin H$, respectively. Omit columns with $a_z+b_z=0$. Because we average over the same uniform losing law to form each $r_j$, the expression in S7 is a binary classification risk, multiplied by a constant. For a common randomized response $t(z)$ against the losing law, its contribution in the numerator is
\[
       a_z(1-t(z))+b_z t(z)\ \ge\ \min(a_z,b_z)
       \ \ge\ \frac{a_z b_z}{a_z+b_z}.
\]
The encoder cannot save raw data from one trial to transmit on the next.

Average over the 64 local relabelings obtained by independent setting flips and a separate output flip at each local setting. These operations preserve the quantum and local model classes and the input law. The preimage of $H$ separates every unordered pair with probability at least $3/8$. We enumerated the permutations, verified that they preserve the set of local vertices and computed the separation fractions for all 120 pairs (Data S1). Equivalently, on the same setting pair the preimage contains one of the four outputs on three of the edges and two on the fourth. For different edges one can count the free independent output flips at the unshared settings. The finite enumeration is sufficient for the inequality here.

Write $w_j=W(z\mid j)$ and $c_z=\sum_j w_j$. The denominator $a_z+b_z=c_z$ is unchanged. The mean numerator is at least $(3/8)\sum_{j<k}w_j w_k$, so the mean contribution in the preceding display is at least
\[
     \frac{3}{16}\left(c_z-\frac{\sum_j w_j^2}{c_z}\right)
                \ \ge\ \frac{3}{16}(c_z-\max_j w_j).
\]
Since $\sum_z c_z=16$ and $\sum_z\max_j w_j\le M$, division by 1,600 gives the claimed lower bound for at least one relabeling. The proof bounds even the best reader that knows the alternative. The settings and outcomes in this proof are mathematical trial categories. No historical trial was used to choose the alternative.
\hd{S9}{Same correlations, different power at the Delft length}
The eight-symbol record identifying edge and product has the entire optimal power curve for every isotropic CHSH alternative at fair settings. Changing individual outcome means while keeping the correlations fixed leaves the power of this record unchanged. It can change the gain in power from observing both outcomes. Both sources have CHSH contrast $S=2.30$. The first Delft experiment~\cite{delft} supplies the sample length alone.

\lead{State.} Put $s=S/4=23/40$. In the span of $|00\rangle,|11\rangle$ take the density matrix with diagonal $(17/20,3/20)$ and real off-diagonal $s/(2\sqrt{1-s^2})$. Its determinant is $1721/428400>0$. Using Pauli matrices $\sigma_z,\sigma_x$, take
\[
  A_i=s\sigma_z+(-1)^i\sqrt{1-s^2}\,\sigma_x,\qquad
  B_0=\sigma_z,\quad B_1=\sigma_x .
\]
The two equal-axis products have means $1$ and $s/\sqrt{1-s^2}$ and both mixed products have mean zero. Hence the conditional mean product is $(-1)^{ij}s$ as in the isotropic model. The law of (edge, product) is identical in both cases. At size 0.05 and length 245, the optimal power based on these fields rounds to 0.39299478 by S2. The win probability is $(1+s)/2=0.7875$. By Theorem 5 (S16) this power is also the maximum over all binary reports, including randomized rules tailored separately to each source.

\lead{Using one extra feature.} Define the win indicator $W$ and $T=(-1)^jX$, where $X$ is Alice's sign and $j$ is Bob's setting. In the order $(W,T)=(1,+),(1,-),(0,+),(0,-)$ the resulting probabilities are $(77,49,3,31)/160$. Under any permitted local strategy the conditional expectation of $4W-3$ is nonpositive and that of $T$ is zero. Start an integer $i$ at 20. Before each trial choose an increment of the form
\[
         k(4W-3)\quad\text{or}\quad k(4W-3-T)/2
\]
with a nonnegative integer $k$ small enough to keep $i$ between 0 and 400 for every outcome. At the end reject with probability $i/400$. The resulting conditional supermartingale controls size at $20/400$ even when the null has memory. This uses the known role of marginal fluctuations in Bell statistics \cite{renou,gill,pbr}.

For each remaining length and each integer state, maximize the expected next value over these moves with value $i/400$ at zero length. Exact integer recursion gives attainable power 0.44410264 (Data S1). The four possible values of $(W,T)$ therefore improve on every binary rule and on the specified eight-symbol representation by at least 5.11 percentage points. This recurrence optimizes over the stated moves and gives a lower bound on the unrestricted optimum.

\lead{Necessity at this length and size.} Consider a fixed channel used independently on every row. Under an isotropic alternative the size-$0.05$ most powerful test against the isotropic local witness rejects above 195 wins and accepts below 195. It randomizes at the boundary. It is valid against local memory (S2). Two cells differing in edge or product admit an orientation where one wins and the other loses. Use one of them twice, followed by the same 243 cells giving 194 further wins. Optimality forces rejection with probability one on the 196-win history and zero on the 194-win history. A shared report across the two cells makes this impossible. Hence preserving all eight isotropic optima already at this length forces the eight classes apart. Every eight-symbol code doing so is a relabeling and suffers the gap above.

\hd{S10}{Optimal power for one known source}

\lead{Theorem 3.} In the binary design of S3 let $P$ be a nonlocal quantum law for a trial $z=(i,j,x,y)$, where $i,j$ are the fair independent settings and $x,y$ the outcome bits. The alternative repeats $P$ independently. Under the null, the law conditional on any past may be any member of the local polytope $\LL$. Write $V_n(P,\alpha)$ for optimal power against $P$ at size $\alpha$ and $V_n^W(P,\alpha)$ for the corresponding optimum using only the ordered reports. Both tests can randomize. The instrument may choose a reporting channel $W$ knowing $P,n,\alpha$. It applies $W$ independently on each trial.

At any fixed $0<\alpha<1$, two symbols are necessary and sufficient on one trial. For the single source in S11 and almost every positive nonlocal quantum law in the eight no-signaling coordinates, there exists $N(P,\alpha)$ such that
\[
 n\ge N(P,\alpha)\quad\Longrightarrow\quad
 V_n(P,\alpha)>\sup_{W:\,|\mathcal{Y}_W|\le15} V_n^W(P,\alpha).
\]
Here $\mathcal{Y}_W$ denotes the set of possible output symbols. Sending $z$ uses 16 symbols and suffices. For one trial relabel so that a win means $x\oplus y=ij$. Let $p$ be the win probability under $P$. The perfect winning law in the mixture of S6 has weight $\rho=(p-3/4)/(1-3/4)$. The win bit attains $(1-\rho)\alpha+\rho\min(4\alpha/3,1)>\alpha$, whereas a constant report gives at most $\alpha$.

\lead{A uniform bound.} Take any positive $R\in\LL$ and positive $P$. Let $C_{uv}$ merge only cells $u,v$, and use natural logarithms. Define
\[
 f=\log(R/P),\quad d=\max f-\min f,\quad
 B=\min_{L\in\LL}\E_L f,\quad
 H_R=\max_{u<v}D(RC_{uv}\Vert PC_{uv}).
\]
We show that $B>H_R$ suffices. Every deterministic map to at most 15 symbols factors through some $C_{uv}$. A randomized channel is a mixture of such maps, obtained by drawing each input's image from its row of $W$. Data processing and joint convexity give $D(RW\Vert PW)\le H_R$.

With complete data reject if $\sum_{t=1}^n f(z_t)\le nB-d\sqrt{n\log(1/\alpha)/2}$. The conditional mean under locality is at least $B$. The conditional Hoeffding bound controls size even with memory. Since $\E_P e^f=1$, Markov's inequality bounds the miss probability by $\exp[-nB+d\sqrt{n\log(1/\alpha)/2}]$.

The independent law $R$ is an allowed null. On each possible report, $RW/PW$ is a weighted mean of the cell ratios $R_z/P_z$. Under $(RW)^n$, the sum of the report log ratios has mean at most $nH_R$ and variance at most $nd^2/4$. By Chebyshev's inequality it exceeds $n(H_R+\eta)$ with probability at most $d^2/(4n\eta^2)$ for $\eta>0$. Restrict acceptance to the complementary event and change measure to obtain
\[
  1-V_n^W(P,\alpha)\ge e^{-n(H_R+\eta)}
  \left(1-\alpha-\frac{d^2}{4n\eta^2}\right).
\]
For $0<\eta<B-H_R$ this exceeds the complete-data upper bound on misses for all sufficiently large $n$, uniformly in $W$. The argument gives the required uniformity directly in the setting of adversarial hypothesis testing~\cite{adversarial}.

\hd{S11}{One source that rules out every smaller reporting alphabet}

List the eight binary assignments $(a_0,a_1,b_0,b_1)$ winning at three setting pairs in lexicographic order, zero first. They give outcomes $x=a_i,y=b_j$. Write $L(w)$ for their mixture with weights proportional to $w$, $U$ for the equal mixture, and $J$ for the uniform distribution on the eight winning cells. Set
\[
 Q=(2U+J)/3,\qquad P=(1-\lambda)L(6,1,9,1,21,19,4,13)+\lambda Q,\qquad
 \lambda=138003/10^6 .
\]
Each winning cell of $Q$ has mass $5/48$ and each losing cell $1/48$. Its outputs are unbiased and its correlations are $(-1)^{ij}2/3$. To realize $Q$, measure the Pauli observables $Z,X$ on one half of $|\Phi^+\rangle$ and $(Z+X)/\sqrt2,(Z-X)/\sqrt2$ on the other. Use this experiment with probability $2\sqrt2/3$ and white noise otherwise. Shared randomness then realizes $P$ with CHSH contrast $2+2\lambda/3=2.092002$. This construction gives a mathematical example independent of the photon measurements.

\begin{center}
\begin{minipage}{\linewidth}\small
\raggedright\textbf{Two local models for comparison with the known Bell source.} Each four-digit string lists the first station's readings at settings 0 and 1, then the second station's readings in that order. Both halves of the table belong to each model. Divide each weight by the sum of all eight for that model to get the probability of this assignment. We use $R$ for a fixed false-positive limit and $S$ for decreasing limits.\par\smallskip
\centering
\setlength{\tabcolsep}{6pt}
\begin{tabular}{crr@{\quad\quad}crr}
\toprule
Outputs & Weight in $R$ & Weight in $S$ & Outputs & Weight in $R$ & Weight in $S$\\
\midrule
0000 & 871422985 & 871677314 & 1001 & 2649414233 & 2648740038\\
0001 & 245450327 & 245562532 & 1011 & 2388325685 & 2387026148\\
0100 & 1260516159 & 1261199544 & 1110 & 626467496 & 627133002\\
0110 & 252721593 & 253113330 & 1111 & 1705681522 & 1705548091\\
\bottomrule
\end{tabular}
\end{minipage}
\end{center}
Using $R$ in S10 gives $B\ge0.000454991979814$ and $H_R\le0.000454890877416$. The strict gap excludes all channels with fewer than 16 symbols, including those tailored to this $P$.

\lead{Decreasing error limits.} For this same $P$ put
\[
 C=\max_{L\in\LL}\E_L(P/S),\qquad A=\E_P\log\frac{P}{CS},\qquad
 G=\max_{u<v}D(PC_{uv}\Vert SC_{uv}).
\]
We obtain $A\ge0.000449070680625$ and $G\le0.000448984320744$. Choose $G<c'<c<A$. The product of $P_z/(C S_z)$ has null expectation at most one by conditioning~\cite{pbr}. Rejecting at $e^{nc}$ gives size at most $e^{-nc}$ and power tending to one. For at most 15 symbols, $D(PW\Vert SW)\le G$ as in S10. The log ratio per report is uniformly bounded. Under $(PW)^n$ its empirical mean exceeds $c'$ with probability $o(1)$ uniformly by Chebyshev's inequality. On the remaining event rejection has probability at most $e^{nc'}e^{-nc}$ by the size constraint under $(SW)^n$. Thus the best reported power tends to zero at these decreasing levels.

\lead{Verification.} We checked the 16 local vertices and all 120 mergers with rational arithmetic and rounded the bounds outwards (Data S1). For $r>0$ and $z=(r-1)/(r+1)$ we bound the absolute error of $2\sum_{k=0}^9 z^{2k+1}/(2k+1)$ for $\log r$ by $2|z|^{21}/[21(1-z^2)]$ from the geometric tail.

\hd{S12}{Which distinctions matter for a known source?}

\lead{The closest local law.} Fix one CHSH orientation. Work on the open convex region of positive no-signaling laws violating it, in the coordinates given by four single-station means and four correlations. Let $R_*(P)$ minimize $D(L\Vert P)$ over $L\in\LL$. Strict convexity gives uniqueness. Mixing a law with a zero cell toward the uniform law has directional derivative $-\infty$ in the divergence, so $R_*$ is positive.

Within the no-signaling space, positivity and the CHSH inequalities characterize locality~\cite{fine,bier}. A positive law cannot reach or exceed two different CHSH upper bounds. Opposite orientations exclude one another. Otherwise adding the inequalities leaves twice the sum of two signed correlations, each strictly below one. Thus $P$ satisfies every other upper bound strictly. If the violated constraint were slack at $R_*$, moving a short distance toward $P$ would remain local and strictly reduce the divergence. Hence $R_*$ lies in the relative interior of the same facet throughout the region.

On this facet the Hessian is the restriction of $\operatorname{diag}(1/R_{*,z})$ and is positive definite in affine coordinates. The analytic implicit function theorem applied to the first-order equations gives real analytic $R_*(P)$. Let $f_*=\log(R_*/P)$ and $b_*=D(R_*\Vert P)$. First-order optimality gives $\E_L f_*\ge b_*$ for all local $L$, with equality at $R_*$.

\lead{Why the sixteen values generally differ.} At the source in S11, equality of $f_*$ on two cells would make $f_*$ a function $h$ of their merged report. Since $\E_{PC_{uv}} e^h=1$, the entropy inequality gives
\[
  D(RC_{uv}\Vert PC_{uv})\ge\E_R f_*\ge b_*\ge B.
\]
The last step uses $b_*=D(R_*\Vert R)+\E_{R_*}\log(R/P)$. This contradicts $H_R<B$ in S11. None of the 120 analytic differences $f_*(u)-f_*(v)$ vanishes identically. Their zero sets have Lebesgue measure zero~\cite{mityagin}. Elsewhere strict log-sum inequality gives $D(R_* C_{uv}\Vert P C_{uv})< b_*$ for every pair. Apply S10 with $R=R_*$, relabel to cover the eight orientations and restrict to the quantum subset. This proves Theorem 3. Volume in these coordinates gives no frequency estimate for laboratory sources.

\lead{Exact criterion for the decay rate.} At fixed level the optimal limit of $-n^{-1}\log(1-V_n)$ is $b_*$. The complete-data bound of S10 gives one direction. For the other use the same change of measure with the identity channel and mean $nb_*$. A fixed channel preserves the rate exactly when its output determines $f_*$ almost surely. Recovery implements the complete-data bound. Any overlap between different ratios yields $D(R_*W\Vert PW)<b_*$, which bounds the upper limiting rate by the same change of measure. Rate equality alone does not establish exact finite-sample optimality. For an isotropic source the win count gives the entire likelihood ratio against $U$, and the randomized binomial cutoff remains valid with memory (S2). The win bit then suffices at every length.

\hd{S13}{How much can one bit report about a pair?}

\lead{Theorem 4.} Each comparison gives a win $(+)$, a loss $(-)$ or a tie $(0)$. Under the null, comparisons are independent. Their distributions may differ, but in each the probability of a win is at most that of a loss. Under the alternative the comparisons are independent with common probabilities $(a,b,c)$ in that order, where $a>b>0$, $c>0$ and $a+b+c=1$.

The instrument sends one symbol per comparison. It can choose its mapping knowing the alternative, the length $n\ge1$ and the one-sided level $0<\alpha\le1/2$. It uses the same mapping with fresh private randomness each time. The reader knows the design, sees only the ordered symbols and can randomize independently. The smallest alphabet that attains the best power of the complete sequence of wins, losses and ties has size
\[
  \begin{cases}
    2 & \text{if }\alpha\le 2^{-n},\\
    3 & \text{if }\alpha>2^{-n}.
  \end{cases}
\]
The same boundary holds if null outcomes are independent and identically distributed, or if the null allows dependence on the past as in S14.

\lead{Relation to sign tests.} Earlier work compared treatments of ties~\cite{hemelrijk,putter,oosterhoff}. At fixed $d=a-b$, Oosterhoff proved that the randomized conditional sign test has power constant in $a+b$ for $\alpha\le2^{-n}$ and strictly decreasing otherwise in our range of levels. Fair coin tosses on ties give the endpoint $a+b=1$ at the same $d$. This gives the boundary for that comparison. We bound all binary reports by simulating each competing pair of bit distributions from a single pair of sign distributions~\cite{blackwell}.

\lead{An optimal bit.} Let $B_j(p)$ be the power against $j$ independent signs with win probability $p>1/2$ of the upper-tail test calibrated at a fair sign probability. Reject above a win count cutoff and randomize at equality to attain size $\alpha$ exactly. Put $B_0(p)=\alpha$. The likelihood ratio increases with the count, so this test is optimal against $p$ under the fair null.

Report a win as 1, a loss as 0 and a tie as a fresh fair bit. This randomization gives independent fair bits under conditional sign symmetry~\cite{brown}. The alternative gives a 1 with probability $(1+d)/2$. Under the null this probability never exceeds $1/2$, even given the past in the dependent version. Using a fresh uniform draw at each step couples the count below a fair binomial count. The test thus attains $B_n((1+d)/2)$.

\lead{No other bit does better.} For any mapping let $w_+,w_-,t$ be the probabilities of sending 1 on a win, loss and tie. Set $m=(w_++w_-)/2$. Mixing fair signs with certain ties realizes every probability between $m$ and $t$ under the null. If the alternative output probability $u$ lies there, a common null distribution reproduces the bit sequence in law. Otherwise complement the bit if necessary so $u>q=\max(m,t)$. Since $w_+\le\min(1,2m)$,
\[
 u=2bm+ct+d w_+
 \le (1-d)q+d\min(1,2q)=q+d\min(q,1-q).
\]
From the proposed bit send 1 with probability $q+(u-q)/d$ on 1 and $q-(u-q)/d$ on 0. Both are in $[0,1]$. This reproduces the probabilities $q,u$ from $1/2,(1+d)/2$, respectively. Applying the simulation independently reproduces both ordered laws. The simulated test has size at most $\alpha$ against fair bits because $q$ is attainable under the null. Every valid test of the other mapping therefore has power at most $B_n((1+d)/2)$.

\hd{S14}{When do two symbols first lose power for a pair?}

\lead{Power with all three symbols.} For independent comparisons whose null distributions may differ, the optimal power is
\[
 \sum_{j=0}^n \binom{n}{j}(a+b)^j c^{n-j}
                 B_j\!\left(\frac{a}{a+b}\right).
\]
The null can force any specified positions to be ties and use independent fair signs elsewhere. Every test must therefore have size at most $\alpha$ for each such pattern. Given the pattern, the alternative has independent signs with win probability $a/(a+b)$. The upper-tail test of S13 attains the conditional bound. Under any allowed independent null the signs given the tie positions remain independent, each with win probability at most $1/2$. Thus the conditional test is valid. Averaging over the alternative gives the formula. If null outcomes are independent and identically distributed, this argument establishes attainability but leaves open optimality for that smaller null family.

\lead{Small levels.} The common null distribution $(a,a,c)/(1+d)$ bounds the likelihood ratio of any complete sequence by $(1+d)^n$. Thus power is at most $\alpha(1+d)^n$. For $\alpha\le2^{-n}$ the bit of S13 attains this bound by rejecting with probability $2^n\alpha$ when every bit is 1 and never otherwise. A constant report gives power at most $\alpha$. For every allowed $\alpha$ one bit already beats this by rejecting with probability $2\alpha$ on an initial 1.

\lead{Strict loss, even with dependence under the null.} Now allow any null for which the conditional win probability given the entire past never exceeds the conditional loss probability. We improve on the optimal bit for $\alpha>2^{-n}$ without conditioning on future ties.

Average the bit test over all coin tosses, including the reader's, to obtain a rejection probability for each complete sequence. If the first $n-1$ comparisons are ties, write $h_+,h_-,h_0$ for the probabilities according to the final outcome. Under fair bits the size is exactly $\alpha$, so
\[
 h_0=\alpha,\qquad h_++h_-=2\alpha .
\]
Also $h_->0$. The first $n-1$ coins can all give 1. With the last bit 0 this gives $n-1$ ones, where the test must reject with positive probability because the all-ones string has fair probability below $\alpha$.

Change only these three rejection probabilities to $2\alpha,0,\alpha$, respectively. These are valid probabilities. At this prefix the conditional change under any allowed null is $h_-(p_+-p_-)\le0$, where $p_+,p_-$ are the conditional probabilities of a win and a loss. Under the alternative the increase in power is $c^{n-1}d h_->0$. This proves Theorem 4 for all three null classes.

\lead{Why the conditional test can fail.} Take four independent fair signs. For the fifth comparison force a tie after four wins and use a fair sign otherwise. At 5\% the conditional test rejects with probability $0.8$ on four wins and a tie, and $0.12$ on four wins and a loss. Its null rejection probability is $(0.8+4\times0.12/2)/16=0.065$.

\hd{S15}{Paired comparisons of catalog recoveries}

\lead{Two records for each star.} We used the high-frequency stars in the row reversal analysis of Table~\ref{tab:order}. Each star contributes its first eligible sector (M14). The two records have the same limit of $32+12m$ bytes for $m$ matched two-minute intervals. One stores the native two-minute measurements. The other preserves those measurements exactly and adds brightness ranks from the short readings (M15). The byte limit applies to the stellar measurements. The symbols in Theorem 4 describe the outcome of comparing the two searches.

For each record we counted a recovery if the strongest peak in the full band lay within $2\,\mu\mathrm{Hz}$ of the catalog frequency and passed the 1\% reversal test with 999 draws (M16). A win means only the record with ranks recovered the peak. A loss means only the native record did. A tie means both succeeded or both failed.

\lead{Observed pairs.} The first sample gave 17 wins, one loss and 18 ties, including three joint recoveries. The new sample gave ten wins, no losses and six ties, including one joint recovery. The samples share no star identifiers. Under the independent null of S13 the one-sided sign test conditions on the discordant stars~\cite{paired}. The upper tails under fair signs are $19/262144$ and $1/1024$, respectively. These compare recovery chances across stars. The reversal test within a star concerns a separate symmetry. The planned two-sided comparisons in M17 used the original sign changes.

\lead{Shared observing conditions.} Keep the marginal null for each star and allow arbitrary dependence within each observing sector. Assume sectors are independent. Score wins, losses and ties as $1,-1,0$ and let $\bar D_s$ be their mean in sector $s$. For fixed groups of stars each $1+\bar D_s$ is nonnegative with expectation at most one. By independence the product $\prod_s(1+\bar D_s)$ is an e-value. Its values were 1008 across 20 sectors in the first sample and 28 across eight in the second. By Markov's inequality, under this null the probability that the second product reaches at least 28 at the endpoint is at most $1/28$. The guarantee applies to this fixed statistic. Both the one-sided and sector analyses are retrospective, without adjustment for selection.

\lead{A restriction on final counts.} Suppose a fixed deterministic mapping sends one bit per star and a deterministic test uses only the final count. Each nonconstant mapping singles out wins, losses or ties up to exchanging labels. For the ten wins in the new sample, fair signs alone give this count probability $\binom{16}{10}/2^{16}$. For the six ties, null probabilities $(1/4,1/4,1/2)$ give $\binom{16}{6}/2^{16}$. Both equal $8008/65536$. Certain ties give the observed zero losses with probability one. No such test of size 5\% can reject on these counts. The restriction to counts matters. Requiring wins at ten positions fixed in advance has null probability at most $2^{-10}$ under independence.

\lead{Illustrative power.} Set $(a,b,c)=(17,1,18)/36$ from the first sample. For the independent null of S13 at 5\%, optimal powers at $n=16$ are 56.4318\% with two symbols and 89.7282\% with three. Reaching 90\% first takes 41 and 17 comparisons, respectively. These powers follow from exact calculations under the fitted model (Data S2).

\hd{S16}{The best binary report at every run length}

Tsitsiklis~\cite{tsitsiklis} studied which binary messages minimize asymptotic error across independent sensors, and Gupta~\cite{gupta} showed that one-bit quantization can already lose Neyman--Pearson optimality at two trials in simple tests. For Bell tests with local memory, Elkouss and Wehner~\cite{elkouss} established sharp binomial bounds for win counts. Here we seek the best binary rule at each finite length and ask when full readings first surpass every binary rule.

\lead{Theorem 5.} Use the model of S10. The source $P$ is known, quantum and nonlocal. It repeats independently with fair independent settings. Local devices can use the entire past. The reader knows the design and sees only the ordered bits. Both reader and recorder can randomize privately. The recorder can choose its rule knowing $P,n,\alpha$ and applies it independently on each trial.

Choose the CHSH inequality violated by $P$ and label the settings and signs so that a win means $XY=(-1)^{ij}$. Write $p$ for the win probability and $q=3/4$ for the local maximum. At every length $n$ and level $0<\alpha<1$, the optimal power over all binary rules equals the power of the randomized upper-tail test of $\mathrm{Bin}(n,p)$ against $\mathrm{Bin}(n,q)$ in S2.

Call $P$ isotropic if its eight winning cells have equal probabilities and its eight losing cells have equal probabilities. For an isotropic source this bit matches optimal power with the full readings at every length. For a non-isotropic source take $0<\alpha\le 1/2$ other than a dyadic rational (a number $m/2^j$ for integers $m,j\ge0$). A binary report matches optimal power with the full readings exactly when $\alpha\le q^n$. In particular, at 5\% the last such length is ten.

\lead{The pair of probabilities.} Let $u$ be the probability of sending a 1 under $P$. The corresponding probabilities under local models form a closed interval. If it contains $u$, a local law repeated independently reproduces the entire bit sequence in distribution, so power cannot exceed $\alpha$. Otherwise exchange the two output labels if needed so that $u$ exceeds the upper endpoint $r$.

By the decomposition in S6~\cite{bier}, $P=(1-\rho)L+\rho J$ with $L$ local on the violated facet, $J$ the perfect parity law, and $p=(1-\rho)q+\rho$. The equal mixture $U$ of the eight local assignments winning at three setting pairs dominates $qJ$ in every cell. Applying the recorder to $L$ and $U$ therefore gives
\[
 u\le v(r)=(1-\rho)r+\rho\min(r/q,1).
\]

\lead{Simulating the pair from wins and losses.} From a CHSH win or loss, send a 1 with respective probabilities
\[
 A=r+(1-q)\frac{u-r}{p-q},\qquad B=r-q\frac{u-r}{p-q}.
\]
The two linear bounds in $u\le v(r)$ give $0\le B\le A\le1$. This randomization takes win probabilities $q,p$ to $r,u$, respectively~\cite{blackwell}. Apply it independently. A test of the competing bit must control size under independent repetitions of the local law attaining $r$. Its simulation therefore has size at most $\alpha$ under independent wins of probability $q$, with its original power under independent wins of probability $p$. The likelihood ratio increases with the win count. The upper-tail test bounds that power and attains the bound even against local memory, by the conditional win limit $q$ (S2). This proves optimality among binary reports. Section S2 also proves full optimality for isotropic sources.

\hd{S17}{The first length at which every bit loses power}

\lead{The all-win event.} With the notation of S16, the local law
\[
 R=\{q(1-\rho)L+\rho U\}/p
\]
satisfies $P\le(p/q)R$ in every cell. Testing against independent draws from $R$ bounds the power of any full-data test by $\alpha(p/q)^n$. When $\alpha\le q^n$, reject with probability $\alpha/q^n$ on all wins and never otherwise. This attains the bound, including at equality. One constant symbol cannot attain it.

\lead{Redistributing the error allowance.} Now let $q^n<\alpha\le 1/2$ and assume that $\alpha$ is not a dyadic rational. The best binary test rejects above $k$ wins and with probability $\gamma$ at $k$. All binomial tails at $q$ have a power of two as denominator. Thus $0<\gamma<1$, and $q^n<\alpha<1-(1-q)^n$ gives $1\le k\le n-1$.

After exactly $k-1$ wins on the first $n-2$ trials, two final wins force rejection, one gives rejection probability $\gamma$, and none give zero. Given the penultimate cell $z$, the last trial therefore uses the win-first test of S6 at level
\[
 t_z=\begin{cases}
 t_+=q+(1-q)\gamma & \text{on a win},\\
 t_-=q\gamma & \text{on a loss}.
 \end{cases}
\]
These levels lie strictly on opposite sides of $q$. Choose a function $h$ with mean zero under every no-signaling law with fair independent settings. Replace $t_z$ by $t_z+\varepsilon h(z)$, choosing $\varepsilon>0$ small enough to stay inside $(0,1)$ and on the same side of $q$. Use the win-first test at the new level. Under locality the worst conditional size for the two trials remains $qt_++(1-q)t_-$, since $t_+>t_-$, $\E_L h=0$ for every local $L$, and a local strategy can attain $q$ at each step. For all other prefixes keep the original test. Conditioning backward preserves size even with memory.

The last trial has power $v(t)$ at level $t$. Its slope below $q$ exceeds the slope above $q$ by $\rho/q$. Since $\E_P h=0$, the conditional power gain is
\[
 \varepsilon(\rho/q)\E_P[h(z)\mathbf{1}\{z\text{ loses}\}].
\]
\lead{When is the gain positive?} We may reverse the sign of $h$. If the expectation were zero for every $h$, the loss distribution would have uniform settings by taking differences of setting-pair indicators. Taking $\mathbf{1}\{i=i_0\}(-1)^jX$ and $\mathbf{1}\{j=j_0\}(-1)^iY$ would give no signaling conditional on loss. Subtraction gives both properties conditional on a win. Fix a class $C$, wins or losses, and put $\sigma=+1$ for wins and $\sigma=-1$ for losses. Within $C$ the product is $\sigma(-1)^{ij}$. The conditional sign means $m_i=\mathbb E[X\mid i,C]$ and $n_j=\mathbb E[Y\mid j,C]$ then satisfy $m_i=\sigma(-1)^{ij}n_j$ for all four pairs, forcing them all to vanish. Each allowed sign pair is thus equally likely at each setting, which gives isotropy. For a non-isotropic $P$ the gain is positive for some $h$, and the prefix has positive probability since $q<p<1$. As $q^{11}<1/20<q^{10}$, this proves Theorem 5.

\lead{An observable that gives a strict gain.} For the biased source in S9 take $h=-T=-(-1)^jX$. It has mean zero by no signaling. The two losing classes in S9 give $\E_P[h\mathbf{1}\{\text{loss}\}]=(31-3)/160>0$. Thus the same sign that improves power at 245 trials already helps at eleven.

\hd{S18}{Which game accumulates evidence fastest under detector loss?}

Calleja Rodríguez, Bocanegra-Garay and Araújo~\cite{postgames} ask whether changing the game can beat CHSH when every trial must be scored as a win or loss. Their measure $W_G$ is a rate in bits per trial. For win probability $u$ and local maximum $r$, it is the binary relative entropy $D_2(u\Vert r)$ with base-two logarithms when $u\ge r$ (their Eqs.~27 and 31). We assign zero to $u<r$ in this one-sided comparison. Theorem 5 concerns power at fixed size. Its simulation also compares these rates.

\lead{Corollary to Theorem 5.} Consider two stations, each with two settings and two outputs. Each detector independently registers with probability $\eta$ and reports output 1 on a miss. Let $E_\eta(Q)$ denote the resulting law given ideal quantum behavior $Q$ (Eq.~39 of~\cite{postgames}). For every $0\le\eta\le1$,
\[
  \sup_{Q,G} W_G(E_\eta(Q))=\sup_Q W_{\rm CHSH}(E_\eta(Q)),
\]
where $G$ ranges over all joint setting distributions and randomized win rules with no trials discarded. CHSH uses uniform settings and wins on $x\oplus y=ij$. This proves the conjecture in Eq.~57 of~\cite{postgames} in the model of their section 4.2.

\lead{Arbitrary games.} A local behavior yields zero. For a nonlocal $P=E_\eta(Q)$ choose its violated CHSH orientation and let $p$ be its win probability under uniform settings. The decomposition in S16 holds conditional on each setting pair, as does $U\ge qJ$. Averaging with the game's own setting probabilities therefore still gives $u\le v(r)$. When $u>r$, the same randomization sends $p,q$ to $u,r$. Data processing gives $D_2(u\Vert r)\le D_2(p\Vert q)$.

\lead{Which orientation wins?} Give output 1 sign $+1$. Reversing an observed sign changes the assignment of misses. Gigena et al.~\cite{gigena} identified the constant $+1$ assignment as optimal for CHSH. We give a direct comparison for equal efficiencies. If $a_i,b_j,c_{ij}$ are the ideal sign means and correlations, the observed correlation is $\eta^2 c_{ij}+\eta(1-\eta)(a_i+b_j)+(1-\eta)^2$. Write $S=c_{00}+c_{01}+c_{10}-c_{11}$, $a=a_0$, $b=b_0$, and $s=2(1-\eta)/\eta$ for $\eta>0$. Setting permutations reduce the orientations to $S$ and $-S$. Reversing Alice's \emph{ideal} signs in the second optimization yields the two maximal observed contrasts divided by $\eta^2$,
\[
 F_+(s)+s^2/2,\qquad F_-(s)-s^2/2,\qquad F_\pm(s)=\sup_Q\{S+s(a\pm b)\}.
\]
For $0\le s\le1$, average $S+2sa$ and $S-2sb$. The tilted CHSH bound~\cite{bamps}, with station exchange and simultaneous sign reversal, gives $F_-(s)\le\sqrt{8+8s^2}$. The maximizer of $S+(3s/2)a$ in~\cite{bamps} has $a=\cos(2\theta)\ge0$ and $b=a\cos\mu\ge a/2$ since $\tan\mu=\sin(2\theta)$ with $0\le\theta,\mu\le\pi/4$. Thus $F_+(s)\ge\sqrt{8+9s^2/2}$ and $F_-(s)-F_+(s)\le 7s^2/(4\sqrt{8})\le s^2$.

For $s\ge1$, the same average with either sign at tilt 2 gives by continuity $F_\pm(1)\le4$. Hence $F_\pm(s)\le4+2(s-1)$ and even the larger offset gives at most $\eta^2(2+2s+s^2/2)=2$. At $\eta=0$ the outcomes are constant. The CHSH win probability is $1/2$ plus the observed contrast divided by eight. Monotonicity of $D_2(p\Vert q)$ above $q$ and inclusion of CHSH prove equality. By Eq.~42 and the limit proved in section 4.2 of~\cite{postgames}, the ratio of the Hardy rate to the optimal rate among all these regular games can therefore grow without bound as $\eta$ approaches $2/3$ from above.

\clearpage
\begin{figure}[!ht]
\centering
\includegraphics[width=\linewidth]{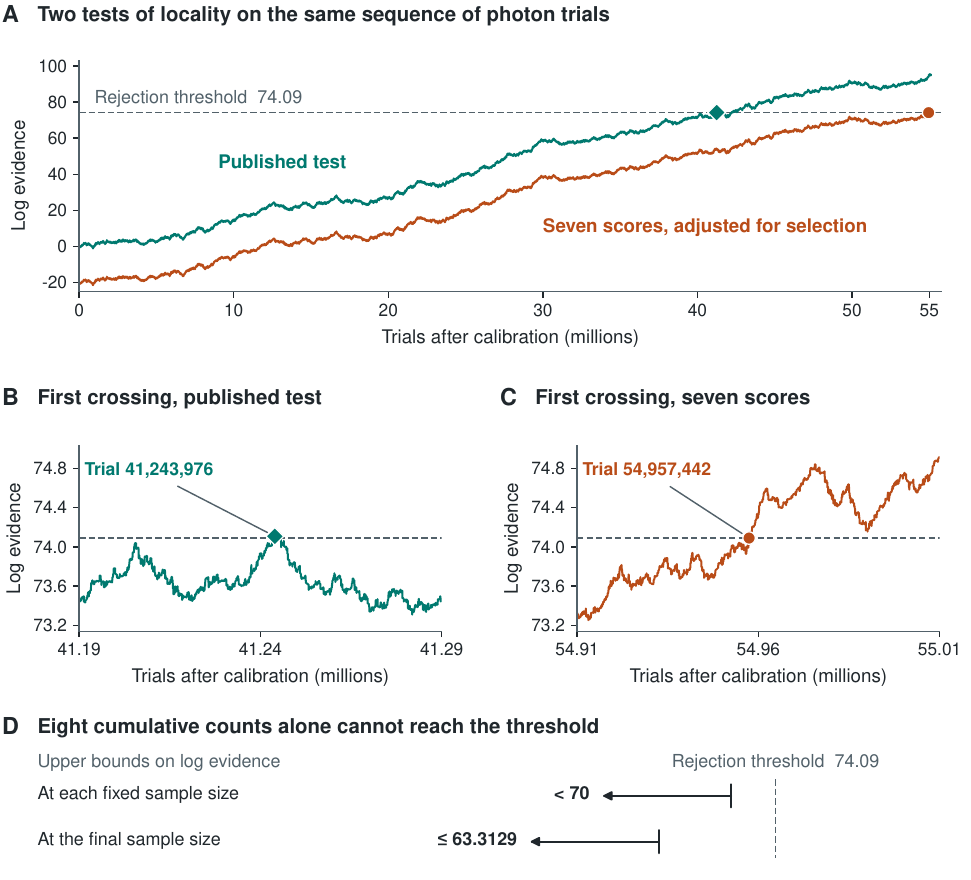}
\caption{\textbf{Two tests reject locality where eight counts fall short.}
\textbf{(A)} We replayed photon set 5 from the US National Institute of Standards and Technology. Each trial gives two settings and two detector readings. A local detector can use only shared history and its own current setting. For each test, independent fair settings limit the chance of ever crossing the dashed line $\ln H$ under locality to $1/H$, where $H=1.5\times10^{32}$.
\textbf{(B)} The published test assigns a factor to each combination of settings and readings. We plot the natural log of the cumulative product. The diamond marks its first crossing.
\textbf{(C)} The circle marks the first crossing using factors $1+s/250$, where each setting and reading combination gives one of seven scores $s$. To allow retrospective selection we divided the product by $623{,}441{,}280$, an upper bound on the number of tests. The adjusted curve starts below zero.
\textbf{(D)} Arrows bound log evidence from cumulative counts of agreements and disagreements per setting pair. They cover every nonnegative statistic with mean at most one under all local models. The first bound applies separately at each fixed length through 55,110,210 trials. The second uses the final counts.}
\label{fig:path}
\end{figure}

\clearpage
\begin{figure}[!ht]
\centering
\includegraphics[width=\linewidth]{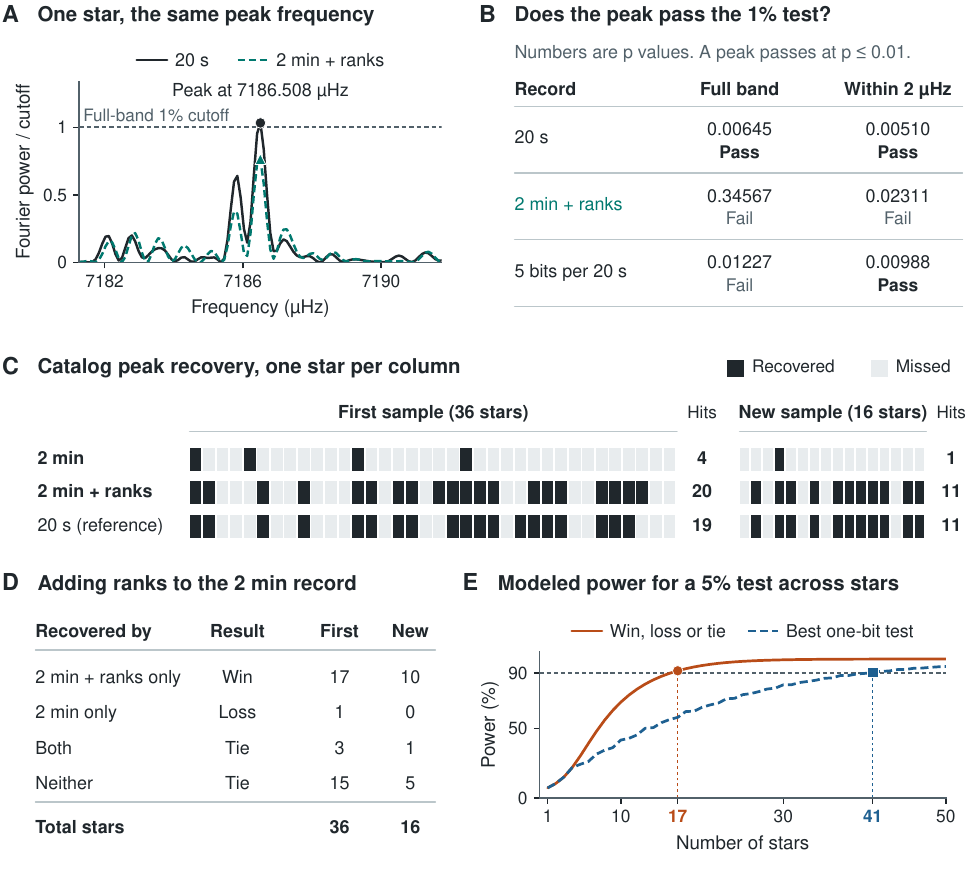}
\caption{\textbf{Detecting one oscillation and comparing records across stars.}
\textbf{(A)} After the search we chose star 26291471 from the TESS Input Catalog. Each brightness spectrum uses its own full-band cutoff. Ranks locate the faintest and brightest of six readings per two minutes and, except for one new star, the second brightest.
\textbf{(B)} We searched 1500 to $24{,}500\,\mu\mathrm{Hz}$ and within $2\,\mu\mathrm{Hz}$ of the catalog frequency. To compute each $p$ value we randomly reversed the order of two-minute intervals within half-hour segments in 99,999 draws. The five-bit record rounds readings to 32 levels.
\textbf{(C)} Stars with periods under four minutes appear in order of increasing catalog frequency. Recovery requires the strongest full-band peak within $2\,\mu\mathrm{Hz}$ of the catalog frequency and $p\le0.01$ with 999 draws.
\textbf{(D)} We retrospectively compared native two-minute readings with and without ranks under equal byte limits.
\textbf{(E)} A separate 5\% test asks whether ranks improve recovery across independent stars. Under the null, wins are no likelier than losses for each star regardless of its tie rate. Curves predict detection probability from the first sample's outcome rates. Markers show when power first reaches 90\%. The best bit breaks ties with a fair coin.}
\label{fig:stars}
\end{figure}

\end{document}